\documentclass{article}
\pdfoutput=1
\usepackage{bbm}

\usepackage{graphicx}
\usepackage{float}
\usepackage[pdftex,colorlinks,urlcolor=darkcyan,citecolor=blue,linkcolor=blue]{hyperref}
    \hypersetup{
        colorlinks,
        linkcolor={red!50!black},
        citecolor={blue!50!black},
        urlcolor={blue!80!black}
    }
\usepackage{mathrsfs,amsfonts,amsmath,amssymb}
\usepackage{upgreek}
\newcommand{\psigma}{\upsigma}
\newcommand{\ptau}{\uptau}
\usepackage{tikz}
    \usetikzlibrary{arrows.meta}
    \usetikzlibrary{cd}
\usepackage{xcolor}
\usepackage{comment}

\graphicspath{{./Figures/}}

\definecolor{RoyalBlue}{rgb}{0.255, 0.412, 0.882}
\definecolor{DeepSkyBlue}{rgb}{0.0, 0.749, 1.0}
\definecolor{Crimson}{rgb}{0.862, 0.078, 0.235}
\definecolor{ForestGreen}{rgb}{0.133, 0.545, 0.133}
\definecolor{OrangeRed}{rgb}{1.0, 0.271, 0.0}
\definecolor{Orchid}{rgb}{0.855, 0.439, 0.839}
\definecolor{Sienna}{rgb}{0.627, 0.322, 0.176} 
\definecolor{Goldenrod}{rgb}{0.855, 0.647, 0.125}
\definecolor{CadetBlue}{rgb}{0.372, 0.619, 0.627}
\definecolor{CornflowerBlue}{rgb}{0.392, 0.584, 0.929}
\definecolor{RebeccaPurple}{rgb}{0.4, 0.2, 0.6}
\definecolor{Salmon}{rgb}{0.980, 0.502, 0.447}
\definecolor{HotPink}{rgb}{1.0, 0.412, 0.706}
\definecolor{Chocolate}{rgb}{0.824, 0.412, 0.118}
\definecolor{SteelBlue}{rgb}{0.275, 0.510, 0.706}
\definecolor{FireBrick}{rgb}{0.698, 0.133, 0.133}
\definecolor{bondiblue}{rgb}{0.0, 0.58, 0.71}
\definecolor{celestialblue}{rgb}{0.29, 0.59, 0.82}
\definecolor{coolblack}{rgb}{0.0, 0.18, 0.39}
\definecolor{frenchblue}{rgb}{0.0, 0.45, 0.73}
\definecolor{lapislazuli}{rgb}{0.15, 0.38, 0.61}
\definecolor{mediumpersianblue}{rgb}{0.0, 0.4, 0.65}
\definecolor{darkpowderblue}{rgb}{0.0, 0.2, 0.6}
\definecolor{darkcandyapplered}{rgb}{0.64, 0.0, 0.0}
\definecolor{darkscarlet}{rgb}{0.34, 0.01, 0.1}
\definecolor{falured}{rgb}{0.5, 0.09, 0.09}
\definecolor{darkcyan}{rgb}{0.0, 0.55, 0.55}
\definecolor{modulepurple}{HTML}{5D55C5}
\tikzset{
  module strand/.style={
    draw=modulepurple,
    line width=1.05pt,
    line cap=round,
    line join=round
  },
  V leg/.style={
    draw=black,
    line width=.75pt,
    -{Stealth[length=2.1mm,width=1.55mm]}
  },
  local coupon/.style={fill=gray!25,draw=none}
}

\newcommand{\chainstate}{%
\begin{tikzpicture}[baseline=(current bounding  box.center),scale=0.8]
    \draw[line width=1,-stealth] (0,0) -- (0,1.15);
    \draw[line width=1,-stealth] (2,0) -- (2,1.15);
    \draw[line width=1,-stealth] (4,0) -- (4,1.15);
    \draw[line width=1,color=blue] (-0.5,1.5)--(-0.5,0.5);
    \draw[line width=1,color=blue] (0.5,1.5)--(0.5,0.5);
    \draw[line width=1,color=blue] (1.5,1.5)--(1.5,0.5);
    \draw[line width=1,color=blue] (2.5,1.5)--(2.5,0.5);
    \draw[line width=1,color=blue] (3.5,1.5)--(3.5,0.5);
    \draw[line width=1,color=blue] (4.5,1.5)--(4.5,0.5);
    \draw[line width=1,color=blue] (0.5,0.5) arc(180:360:0.5 and 0.15);
    \draw[line width=1,color=blue] (2.5,0.5) arc(180:360:0.5 and 0.15);
    \draw[line width=1,color=blue] (-0.5,0.5) arc(360:270:0.5 and 0.15);
    \draw[line width=1,color=blue] (4.5,0.5) arc(180:270:0.5 and 0.15);
    \fill[gray!20] (-0.5,1.5) arc(180:360:0.5 and 0.35) -- cycle;
    \fill[gray!20] (1.5,1.5) arc(180:360:0.5 and 0.35) -- cycle;
    \fill[gray!20] (3.5,1.5) arc(180:360:0.5 and 0.35) -- cycle;
    \node at (-1.3,0.35){$\cdots$};
    \node at (5.3,0.35){$\cdots$};
    \node at (0,-0.2){$X$};
    \node at (2,-0.2){$X$};
    \node at (4,-0.2){$X$};
    \node at (0,1.4){$\mathsf{k}_{j-1}$};
    \node at (2,1.4){$\mathsf{k}_j$};
    \node at (4,1.4){$\mathsf{k}_{j+1}$};
    \node at (-1,0.8){$\mathfrak{m}_{j-\frac{3}{2}}$};
    \node at (1,0.8){$\mathfrak{m}_{j-\frac{1}{2}}$};
    \node at (3,0.8){$\mathfrak{m}_{j+\frac{1}{2}}$};
    \node at (5,0.8){$\mathfrak{m}_{j+\frac{3}{2}}$};
\end{tikzpicture}}
\newcommand{\projdiagram}[1][]{%
\begin{tikzpicture}[baseline=(current  bounding  box.center),scale=0.8]
    \draw[line width=1,-stealth] (0,-1) -- (0,-0.3);
    \draw[line width=1,-stealth] (0,0) -- (-0.75,0.75);
    \draw[line width=1,-stealth] (0,0) -- (0.75,0.75);
    \draw[line width=1,-stealth] (-0.75,-1.75) -- (-0.21,-1.21);
    \draw[line width=1,-stealth] (0.75,-1.75) -- (0.21,-1.21);
    \draw[line width=1,color=blue,rounded corners=5pt] (-1.35,0.65) -- (-0.5,-0.3) -- (-0.5,-0.5);
    \draw[line width=1,color=blue,rounded corners=5pt] (1.35,0.65) -- (0.5,-0.3) -- (0.5,-0.5);
    \draw[line width=1,color=blue,rounded corners=10pt] (-0.65,1.35) -- (0,0.7) -- (0.65,1.35);
    \draw[line width=1,color=blue,rounded corners=5pt] (-1.35,-1.65) -- (-0.5,-0.7) -- (-0.5,-0.5);
    \draw[line width=1,color=blue,rounded corners=5pt] (1.35,-1.65) -- (0.5,-0.7) -- (0.5,-0.5);
    \draw[line width=1,color=blue,rounded corners=10pt] (-0.65,-2.35) -- (0,-1.7) -- (0.65,-2.35);
    \draw[draw=none,fill=gray!20] (0,0) circle (0.3); \node at (0,0){$\mathsf{p}$};
    \draw[draw=none,fill=gray!20] (0,-1) circle (0.3); \node at (0,-1){$\mathsf{p}$};
    \fill[gray!20,rotate=45] (-0.5,1.414) arc(180:360:0.5 and 0.35) -- cycle;
    \fill[gray!20,rotate=315](-0.5,1.414) arc(180:360:0.5 and 0.35) -- cycle;
    \fill[gray!20,rotate=45] (-1.207,-2.121) arc(180:0:0.5 and 0.35) -- cycle;
    \fill[gray!20,rotate=315](0.207,-2.121) arc(180:0:0.5 and 0.35) -- cycle;
    \node at (0.2,-0.5){$a$};
    \node at (-0.6,0.25){$X$};
    \node at (0.6,0.25){$X$};
    \node at (-0.6,-1.3){$X$};
    \node at (0.6,-1.3){$X$};
    #1
\end{tikzpicture}}
\newcommand{\projlabels}{%
    \node at (0,1.5){$\mathfrak{m}'_{j + \frac{1}{2}}$};
    \node at (0,-2.5){$\mathfrak{m}_{j + \frac{1}{2}}$};
    \node at (-1.2,-0.5){$\mathfrak{m}_{j - \frac{1}{2}}$};
    \node at (1.2,-0.5){$\mathfrak{m}_{j + \frac{3}{2}}$};
    \node at (-0.95,0.95){$\mathsf{k}'_{j}$};
    \node at (1,1){$\mathsf{k}'_{j + 1}$};
    \node at (-0.95,-1.95){$\mathsf{k}_j$};
    \node at (1,-2){$\mathsf{k}_{j + 1}$};}
\newcommand{\twosites}[3]{%
\begin{tikzpicture}[baseline=(current bounding  box.center),scale=0.8]
    \draw[line width=1,-stealth] (2,0) -- (2,1.15);
    \draw[line width=1,-stealth] (4,0) -- (4,1.15);
    \draw[line width=1,color=blue] (1.5,1.5)--(1.5,0.5);
    \draw[line width=1,color=blue] (2.5,1.5)--(2.5,0.5);
    \draw[line width=1,color=blue] (3.5,1.5)--(3.5,0.5);
    \draw[line width=1,color=blue] (4.5,1.5)--(4.5,0.5);
    \draw[line width=1,color=blue] (1.5,0.5) arc(360:270:0.5 and 0.15);
    \draw[line width=1,color=blue] (2.5,0.5) arc(180:360:0.5 and 0.15);
    \draw[line width=1,color=blue] (4.5,0.5) arc(180:270:0.5 and 0.15);
    \fill[gray!20] (1.5,1.5) arc(180:360:0.5 and 0.35) -- cycle;
    \fill[gray!20] (3.5,1.5) arc(180:360:0.5 and 0.35) -- cycle;
    \node at (0.7,0.35){$\cdots$};
    \node at (5.3,0.35){$\cdots$};
    \node at (2,-0.2){$X$};
    \node at (4,-0.2){$X$};
    \node at (2,1.4){$#1$};
    \node at (4,1.4){$#2$};
    \node at (1,0.8){$\mathfrak{m}_{j - \frac{1}{2}}$};
    \node at (3,0.8){$#3$};
    \node at (5,0.8){$\mathfrak{m}_{j + \frac{3}{2}}$};
\end{tikzpicture}}
\newcommand{\mpoblock}[1][]{%
\begin{tikzpicture}[baseline=(current bounding box.center),scale=0.8]
    \draw[line width=1] (0,-1) -- (0,-0.1);
    \draw[line width=1,-stealth] (0,0.1) -- (0,1);
    \draw[line width=1,color=red,-stealth] (1,0) -- (-1,0);
    \draw[line width=1,color=blue,rounded corners=5pt] (-1.35,0.5) -- (-0.5,0.5) -- (-0.5,1.35);
    \draw[line width=1,color=blue,rounded corners=5pt] (1.35,0.5) -- (0.5,0.5) -- (0.5,1.35);
    \draw[line width=1,color=blue,rounded corners=5pt] (-1.35,-0.5) -- (-0.5,-0.5) -- (-0.5,-1.35);
    \draw[line width=1,color=blue,rounded corners=5pt] (1.35,-0.5) -- (0.5,-0.5) -- (0.5,-1.35);
    \fill[gray!20] (-1.35,-0.5) arc (-90:90:0.35 and 0.5) -- cycle;
    \fill[gray!20] (1.35,-0.5) arc (270:90:0.35 and 0.5) -- cycle;
    \fill[gray!20] (0.5,-1.35) arc (0:180:0.5 and 0.35) -- cycle;
    \fill[gray!20] (0.5,1.35) arc (0:-180:0.5 and 0.35) -- cycle;
    \node at (-0.5,0.2){$\alpha$};
    \node at (0.25,0.5){$X$};
    #1
\end{tikzpicture}}
\newcommand{\mpolabels}{%
    \node at (0,1.2){$\mathsf{k}'_j$};
    \node at (-1.2,0){$\mathsf{l}'$};
    \node at (1.2,0){$\mathsf{l}$};
    \node at (0,-1.2){$\mathsf{k}_j$};
    \node at (1.2,1){$\mathfrak{m}'_{j + \frac{1}{2}}$};
    \node at (-1.2,-1){$\mathfrak{m}_{j - \frac{1}{2}}$};
    \node at (-1.2,1){$\mathfrak{m}'_{j - \frac{1}{2}}$};
    \node at (1.2,-1){$\mathfrak{m}_{j + \frac{1}{2}}$};}

\begin{document}

\hypersetup{pageanchor=false}
\begin{titlepage}

\begin{flushright}
RIKEN-iTHEMS-Report-26
\end{flushright}

\vskip 2cm

\begin{center}
    {\Large \bfseries Elliptic Integrable Models from Fusion Categories }
    \vskip 1cm
    Yuan Miao$^{a}$, Yanming Su$^{b,c}$,
    Masahito Yamazaki$^{d,c,e,b,f}$, Xingyang Yu$^{g,h}$,
    and Yi Zhang$^{b,i}$
     \vskip 1cm

 \def\arraystretch{1}

    \begin{center}
        $^a$Laboratoire de Physique de l'\'Ecole Normale Supérieure, ENS, Université PSL, \\
        CNRS, Sorbonne Université, Université Paris Cité, Paris, France\\
        $^b$Kavli Institute for the Physics and Mathematics of the Universe (IPMU), UTIAS, \\
        University of Tokyo, Kashiwa, Chiba 277-8583, Japan\\
        $^c$Department of Physics, Graduate School of Science,
        University of Tokyo, Tokyo 113-0033, Japan\\
        $^d$RIKEN Center for Interdisciplinary Theoretical and Mathematical Sciences (iTHEMS), \\
        RIKEN, Wako 351-0198, Japan\\
        $^e$Trans-Scale Quantum Science Institute, University of Tokyo, Hongo 7-3-1, Tokyo 113-0033, Japan\\
        $^f$Center for Data-Driven Discovery (CD3), Kavli IPMU, UTIAS, University of Tokyo, \\
        Kashiwa, Chiba 277-8583, Japan\\
        $^g$FirstPrinciples, Toronto, Ontario, Canada \\
        $^h$Department of Physics, Virginia Tech, Blacksburg, Virginia 24061, USA\\
        $^i$Instituto de F\'isica Te\'orica UAM-CSIC, C/ Nicol\'as Cabrera 13--15, \\
        Campus de Cantoblanco, 28049 Madrid, Spain
    \end{center}
    
    \vskip 1cm
	
\end{center} 

\noindent
\begin{abstract}

We construct elliptic integrable lattice models from fusion-categorical data. Starting from the fusion category $\mathrm{Rep}(D_8)\simeq\mathrm{TY}(\mathbb{Z}_2\times\mathbb{Z}_2,\chi_a,+1)$ and its eleven indecomposable module categories, we build quantum chains whose local operators commute with the matrix product operators implementing the dual category. The module categories fall into five classes, distinguished by the fusion graph of the non-invertible simple object, and give rise to five families of lattice models. For every module category, the fusion-channel projectors are shown to furnish a representation of the coupled Temperley--Lieb algebra associated with the group $\mathbb{Z}_2\times\mathbb{Z}_2$ and the bicharacter $\chi_a$; more generally, we prove that the projectors of $\mathrm{TY}(G,\chi,+1)$ furnish a representation of the coupled Temperley--Lieb algebra associated with $(G,\chi)$, up to a reflection of the chain, for any finite Abelian group $G$. We then establish an elliptic Baxterisation of the $\mathbb{Z}_2\times\mathbb{Z}_2$ coupled Temperley--Lieb algebra, whose weights are those of Baxter's eight-vertex model. Applied to the five classes, it produces five elliptic integrable spin chains, among them the spin-$\frac12$ XYZ chain, the Ising zig-zag chain and the fully anisotropic Ashkin--Teller model, which are related to one another by a change of module category. Finally, we identify explicitly the fully anisotropic Ashkin--Teller model at $\mu=\frac{3\pi}{4}$ with the four-state Kashiwara--Miwa model.

\end{abstract}

\end{titlepage}
\hypersetup{pageanchor=true}

\setcounter{tocdepth}{3}
\tableofcontents

\section{Introduction}
\label{sec:intro}

Over the past decade, the very notion of a global symmetry has been substantially generalised~\cite{Gaiotto:2014kfa}: symmetries are identified with topological operators, which may be supported on sub-manifolds of any co-dimension and need not be invertible (see~\cite{McGreevy:2022oyu, Cordova:2022ruw, Luo:2023ive, Schafer-Nameki:2023jdn, Bhardwaj:2023kri, Shao:2023gho} for reviews). In $(1+1)$ dimensions, finite symmetries, invertible or not, are described by fusion categories~\cite{Bhardwaj:2017xup, Chang:2018iay, Thorngren:2019iar, Thorngren:2021yso}. The prototypical non-invertible example is the Kramers--Wannier duality defect of the Ising model~\cite{Kramers1941, Frohlich:2004ef} and, more generally, the Verlinde lines of rational conformal field theories~\cite{Verlinde:1988sn, Petkova:2000ip}. Like ordinary symmetries, non-invertible symmetries constrain renormalisation group flows, protect degeneracies and organise gapped phases~\cite{Chang:2018iay, Thorngren:2019iar, Bhardwaj:2023idu}.

Meanwhile, non-invertible symmetries arise naturally in quantum lattice models. For instance, in the critical transverse-field Ising chain, Kramers--Wannier duality is realised as a non-invertible lattice symmetry that mixes with translation~\cite{Aasen:2016dop, Seiberg:2023cdc, Seiberg:2024gek, Cao:2024gen}. A general construction of $(1+1)$-dimensional lattice models with fusion-category symmetry is the anyon chain~\cite{Feiguin:2006ydp}: its Hilbert space is spanned by fusion trees, and Hamiltonians built from the $F$-symbols commute with topological symmetry operators~\cite{Buican:2017rxc, Aasen2020}. More generally, a fusion category $\mathcal{C}$ together with a module category $\mathcal{M}$~\cite{Ostrik2003, EGNO2015} defines lattice models whose symmetry operators form the dual category $ \mathcal{C}^{\ast}_{\mathcal{M}}$.\footnote{The dual category is defined as the category of $\mathcal{C}$-module functors, $\mathcal{C}^{\ast}_{\mathcal{M}}=\mathrm{Fun}_{\mathcal{C}}(\mathcal{M},\mathcal{M})$, i.e.\ additive endofunctors of $\mathcal{M}$ equipped with natural isomorphisms $F(a\rhd\mathfrak{m})\simeq a\rhd F(\mathfrak{m})$ compatible with the module associativity~\cite[Sec.~7.12]{EGNO2015}. Informally, it consists of the endofunctors of $\mathcal{M}$ that commute with the action of $\mathcal{C}$. \label{footnote1}} Different choices of $\mathcal{M}$ furnish different representations of the same \emph{bond algebra}~\cite{Cobanera2010, Cobanera2011} of symmetric local operators, and the resulting models are related by dualities implemented by matrix product operators~\cite{Lootens:2021tet, Lootens:2022avn}; closely related viewpoints are offered by topological holography and the symmetry topological field theory (SymTFT)~\cite{Ji:2019jhk, Kong:2020cie, Chatterjee:2022kxb, Freed2022, Inamura:2021szw, Bhardwaj:2024kvy}. A particularly instructive example is $\mathrm{Rep}(D_8)$, the simplest anomaly-free non-invertible symmetry of a qubit chain~\cite{Seifnashri:2025fgd},\footnote{In this article, we construct lattice models systematically from the categorical data of $\mathrm{Rep}(D_8)$ and its module categories, rather than starting from a given qubit chain. For one class of module categories, our construction reproduces a qubit chain with the $\mathrm{Rep}(D_8)$ symmetry of~\cite{Seifnashri:2024dsd, Seifnashri:2025fgd}; see Sec.~\ref{subsec:symmetries}.} which protects the cluster state as a non-invertible SPT phase~\cite{Seifnashri:2024dsd} and appears in critical lattice models and conformal field theories~\cite{Thorngren:2021yso, Li:2024gwx}.

Remarkably, exactly solvable models also emerge naturally from these constructions. For example, the nearest-neighbour golden chain~\cite{Feiguin:2006ydp} is a sum of Temperley--Lieb (TL) generators~\cite{Temperley1971}, and is therefore integrable and equivalent to a restricted solid-on-solid (RSOS) model~\cite{Feiguin:2006ydp,  Andrews1984, Pasquier:1986jc}. This mechanism can be generalised: projecting the fusion of any self-dual non-invertible object onto the identity channel yields TL generators~\cite{Blakeney:2025ext}. Moreover, integrability can be understood in terms of braided tensor categories~\cite{Fendley:2020fxv}, and integrable anyon chains are known for a growing list of fusion categories~\cite{Corcoran2024, Blakeney2026b}. Such integrable points provide exact, non-perturbative benchmarks for numerical and field-theoretic studies, and give analytical insight into lattice realisations of topological defects and dualities~\cite{Aasen:2016dop, Aasen2020, Sinha:2023hum, Miao:2026pdo, VMY2026}. A key tool is Baxterisation~\cite{Jones1990}, which turns a representation of an algebra such as TL into a solution of the Yang--Baxter equation with spectral parameter; for TL, the solutions are trigonometric. Elliptic integrable models, whose archetype is Baxter's eight-vertex model together with the XYZ spin chain~\cite{Sutherland1970, Baxter1972a, Baxter1972b, Baxter1982}, and whose $R$-matrices also arise from four-dimensional Chern--Simons theory~\cite{Costello:2017dso, Costello:2018gyb}, lie beyond this framework, and whether they can be obtained systematically from fusion-categorical data has, to our knowledge, remained open. Closely related in spirit, integrable chains built from the chromatic algebra and the $so(3)_2$ fusion category, including an Ising zig-zag ladder and an integrable Rydberg ladder, were related to the XXZ chain by non-invertible maps in~\cite{Eck:2023gic}; these models are of trigonometric type.

In this paper, we address this question for the fusion category $\mathcal{C}=\mathrm{Rep}(D_8)$. By choosing different module categories $\mathcal{M}$, we obtain five classes of quantum lattice models, distinguished by the fusion graph of the non-invertible simple object of $\mathcal{C}$ acting on $\mathcal{M}$. We prove that the fusion-channel projectors, which commute with the matrix product operators implementing the dual category $\mathcal{C}^{\ast}_{\mathcal{M}}$ and generate the bond algebra of the model, satisfy the defining relations of the coupled TL algebra~\cite{Fjelstad:2011gy, Adderton:2020mfl, adderton2026planar} (see also~\cite{Fendley:2008fj} for Potts models coupled through their Temperley--Lieb generators) associated with the Abelian group $G=\mathbb{Z}_2\times\mathbb{Z}_2$ and its bicharacter $\chi_a$, so that every such model furnishes a representation of this algebra, reflecting the Tambara--Yamagami structure of $\mathrm{Rep}(D_8)$~\cite{Tambara1998}. We then prove an elliptic Baxterisation of this algebra; applied to the five classes of models, it yields five integrable spin chains, interpretable as vertex or interaction-round-a-face models. They include the celebrated spin-$\frac{1}{2}$ XYZ chain (or eight-vertex model)~\cite{Baxter1972a, Baxter1972b} and the fully anisotropic integrable Ashkin--Teller~(AT) model~\cite{Ashkin1943}, whose duality, which on the lattice goes back to~\cite{Wegner1972, Kohmoto1981} and in integrable field theory is known as the non-critical orbifold~\cite{Fendley:1989vt}, arises here from a change of module category.

Elliptic weights have appeared in a fusion-categorical setting before. In~\cite[Sec.~7.4]{Aasen2020}, the eight-vertex model is obtained from the three fusion-channel projectors of the $A_5$ category, and a non-invertible topological defect is shown to commute with its transfer matrix. Since the Boltzmann weights are expressed through three channel amplitudes, they obey the constraint $a-b=c-d$~\cite[Eq.~(7.13)]{Aasen2020}, i.e.~they lie on the self-dual subfamily of the eight-vertex model. In contrast, our Baxterisation is carried out at the level of the coupled TL algebra, whose four fusion channels accommodate the general eight-vertex weights, with arbitrary crossing parameter $\mu$ and elliptic nome $q$. Since the Yang--Baxter equation holds as an identity in the algebra, the construction applies uniformly to all eleven module categories of $\mathrm{Rep}(D_8)$. To the best of our knowledge, this is the first algebra-level elliptic Baxterisation of this kind. Elliptic face models on fusion graphs, such as the restricted solid-on-solid models~\cite{Andrews1984} and their generalisations~\cite{Pasquier:1986jc}, are of course classical; however, their elliptic Boltzmann weights cannot be written in terms of fusion-category data, at least not in any known fashion~\cite{Aasen2020}, so that the topological symmetry operators constructed from the fusion category are not available along the elliptic family. In our construction, the $\check{R}$-matrix lies in the bond algebra for every value of the spectral parameter, so that the full symmetry $\mathcal{C}^{\ast}_{\mathcal{M}}$ is preserved along the whole elliptic family. We stress that the individual models obtained in this way, namely the XYZ chain, the Ashkin--Teller model and the Ising zig-zag chain, are  known in the literatures, 
as are the dualities between them~\cite{Baxter1972a, Baxter1972b, Fendley:1989vt}. In addition, Baxterisations of braid group representations~\cite{Jones1990, Cheng:1991} lead to solutions of trigonometric or rational type, which includes braid group representations of eight-vertex form, such as the Bell matrix, whose Baxterisation is rational in the spectral parameter~\cite{Zhang:2005}.  
The novelty of the present work lies in the uniform categorical origin of these models and in an elliptic family of $\check{R}$-matrices that lies in the bond algebra.

We also present a proof that, for the fusion category $\mathrm{TY}(G,\chi, +1)$ with an arbitrary finite Abelian group $G$ and nondegenerate bicharacter $\chi$, the projectors furnish a representation of the coupled TL algebra associated with $G$ and $\chi$ (up to a reflection of the chain). This result can be viewed as a generalisation of the $\mathrm{Rep}(D_8)$ case. Furthermore, we establish an explicit equivalence between the fully anisotropic AT model at the root of unity $\mu = \frac{3\pi}{4}$ and the four-state Kashiwara--Miwa model, making precise an observation of~\cite{AnglesdAuriac:2002}.

The article is organised as follows. In Sec.~\ref{sec:buildingmodels} we review the construction of quantum lattice models from a fusion category $\mathcal{C}$ and a module category $\mathcal{M}$: the Hilbert space, the projectors generating the bond algebra, and the matrix product operators implementing the dual category. In Sec.~\ref{sec:coupledTL} we define the coupled TL algebra and show that the projectors of the Tambara--Yamagami categories furnish representations of it. Sec.~\ref{sec:RepD8} summarises the categorical data of $\mathrm{Rep}(D_8)$ and the classification of its eleven module categories into five classes; the explicit module-category data are collected in App.~\ref{app:modulecats}. In Sec.~\ref{sec:baxterization} we prove the elliptic Baxterisation of the coupled TL algebra, and in Sec.~\ref{sec:5models} we apply it to the five classes of lattice models. In Sec.~\ref{sec:universal-symtft} we recover the five classes by varying the symmetry boundary of a common SymTFT construction. We conclude in Sec.~\ref{sec:conclusion}. Our conventions for the Jacobi theta-functions are given in App.~\ref{app:theta}, App.~\ref{app:TYandcTL} contains the proof that the projectors of $\mathrm{TY}(G,\chi,+1)$ satisfy the coupled TL relations, and App.~\ref{app:KMmodel} establishes the relation to the Kashiwara--Miwa model.

\section{Building quantum lattice models from fusion categories}
\label{sec:buildingmodels}

\subsection{The module category of a fusion category}

Let $\mathcal{C}$ be a fusion category. A left $\mathcal{C}$-module category $\mathcal{M}$ is equipped with an action $\rhd : \mathcal{C} \times \mathcal{M} \rightarrow \mathcal{M}$ and natural associativity isomorphisms
\begin{equation} \label{leftmoduleassociator}
    m_{X_1 , X_2 , M} : (X_1 \otimes X_2) \rhd M \xrightarrow{\sim} X_1 \rhd (X_2 \rhd M) \, , \qquad X_1 , X_2 \in \mathcal{C} \, , \quad M \in \mathcal{M} \; ,
\end{equation}
together with a natural unit isomorphism $\mathbbm{1} \rhd M \cong M$. These satisfy the module pentagon and unit compatibility conditions~\cite[Definition~7.1.2]{EGNO2015}.
We restrict to finite semisimple, indecomposable module categories: every object is a finite direct sum of simple objects, and $\mathcal{M}$ cannot be decomposed into a direct sum of two nonzero $\mathcal{C}$-module categories.

We label the isomorphism classes of simple objects of $\mathcal{C}$ with lowercase Latin letters $a , b , \cdots$, and those of $\mathcal{M}$ with lowercase Fraktur Latin letters $\mathfrak{m} , \mathfrak{n} , \cdots$. On simple objects, the action decomposes as
\begin{equation} \label{leftaction}
    a \rhd \mathfrak{m} = \bigoplus_{\mathfrak{n}} N_{a \mathfrak{m}}^\mathfrak{n} \, \mathfrak{n} \, , \quad N_{a \mathfrak{m}}^\mathfrak{n} \in \mathbb{N} \; .
\end{equation}
The fusion and splitting spaces ${^\rhd V}_{a\mathfrak{m}}^{\mathfrak{n}}=\mathrm{Hom}_{\mathcal{M}}(a\rhd\mathfrak{m},\mathfrak{n})$ and ${^\rhd V}_{\mathfrak{n}}^{a\mathfrak{m}}=\mathrm{Hom}_{\mathcal{M}}(\mathfrak{n},a\rhd\mathfrak{m})$ both have dimension $N_{a\mathfrak{m}}^{\mathfrak{n}}$.
Choose dual bases $\{{^\rhd\mu}_{a\mathfrak{m}}^{\mathfrak{n},\mathsf{i}}\}$ and $\{{^\rhd\mu}_{\mathfrak{n}}^{a\mathfrak{m},\mathsf{i}}\}$, with $\mathsf{i}=1,\ldots,N_{a\mathfrak{m}}^{\mathfrak{n}}$, normalised by ${^\rhd\mu}_{a\mathfrak{m}}^{\mathfrak{n},\mathsf{i}}\circ{^\rhd\mu}_{\mathfrak{n}}^{a\mathfrak{m},\mathsf{j}}=\delta_{\mathsf{i}\mathsf{j}}\mathrm{id}_{\mathfrak{n}}$.
These maps are the projections onto and inclusions of the simple summands in \eqref{leftaction}.
For fusion in $\mathcal{C}$, we similarly write $V_{ab}^{c}=\mathrm{Hom}_{\mathcal{C}}(a\otimes b,c)$, with dimension $N_{ab}^{c}$ and basis $\{\mu_{ab}^{c,\mathsf{i}}\}$, $\mathsf{i}=1,\ldots,N_{ab}^{c}$.
The module fusion and splitting maps are represented graphically as
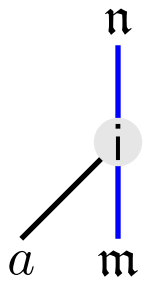
\begin{equation}
    {^\rhd \mu}_{a \mathfrak{m}}^{\mathfrak{n} , \mathsf{i}} \, = \, 
    \begin{tikzpicture}[baseline=(current  bounding  box.center),scale=0.8]
        \draw[line width=1] (0,0) -- (0.8,0.8);
        \draw[line width=1,color=blue] (0.8,0) -- (0.8,1.6);
        \draw[draw=none,fill=gray!20] (0.8,0.8) circle (0.2); \node at (0.8,0.8){$\mathsf{i}$};
        \node at (0,-0.2){$a$};
        \node at (0.8,-0.2){$\mathfrak{m}$};
        \node at (0.8,1.8){$\mathfrak{n}$};
    \end{tikzpicture} \, , \qquad {^\rhd \mu}_{\mathfrak{n}}^{a \mathfrak{m} , \mathsf{i}} \, = \,
    
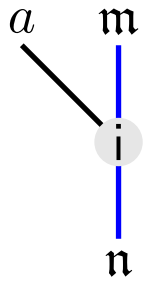
\begin{tikzpicture}[baseline=(current  bounding  box.center),scale=0.8]
        \draw[line width=1] (0,0) -- (0.8,-0.8);
        \draw[line width=1,color=blue] (0.8,0) -- (0.8,-1.6);
        \draw[draw=none,fill=gray!20] (0.8,-0.8) circle (0.2); \node at (0.8,-0.8){$\mathsf{i}$};
        \node at (0,0.2){$a$};
        \node at (0.8,0.2){$\mathfrak{m}$};
        \node at (0.8,-1.8){$\mathfrak{n}$};
    \end{tikzpicture} \; .
\end{equation}
The associator \eqref{leftmoduleassociator} is encoded by the left module $F$-symbol,
\begin{equation}
    {^\rhd F}_{a b \mathfrak{m}}^{\mathfrak{n}} : \bigoplus_c V_{a b}^c \otimes {^\rhd V}_{c \mathfrak{m}}^\mathfrak{n} \rightarrow \bigoplus_\mathfrak{o} {^\rhd V}_{a \mathfrak{o}}^\mathfrak{n} \otimes {^\rhd V}_{b \mathfrak{m}}^\mathfrak{o} \; .
\end{equation}
In the basis that we fixed above, the $F$-symbols are matrices whose elements read
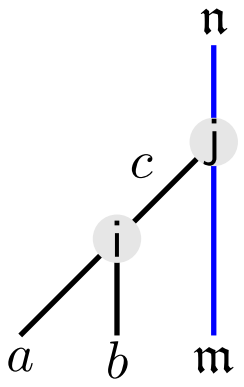
\begin{equation} \label{leftmoduleFsymbol}
    \mu_{a b}^{c , \mathsf{i}} \otimes {^\rhd \mu}_{c \mathfrak{m}}^{\mathfrak{n} , \mathsf{j}} = \sum_{\mathfrak{o} , \mathsf{k} , \mathsf{l}} \left({^\rhd F}_{a b \mathfrak{m}}^\mathfrak{n}\right)_{c , \mathsf{i} , \mathsf{j}}^{\mathfrak{o} , \mathsf{k} , \mathsf{l}} \, {^\rhd \mu}_{a \mathfrak{o}}^{\mathfrak{n} , \mathsf{l}} \otimes {^\rhd \mu}_{b \mathfrak{m}}^{\mathfrak{o} , \mathsf{k}} \, , \quad \text{i.e.} \quad 
    \begin{tikzpicture}[baseline=(current  bounding  box.center),scale=0.8]
        \draw[line width=1, color=blue] (1.6,0) -- (1.6,2.4);
        \draw[line width=1] (0,0) -- (1.6,1.6);
        \draw[line width=1] (0.8,0) -- (0.8,0.8);
        \draw[draw=none,fill=gray!20] (0.8,0.8) circle (0.2); \node at (0.8,0.8){$\mathsf{i}$};
        \draw[draw=none,fill=gray!20] (1.6,1.6) circle (0.2); \node at (1.6,1.6){$\mathsf{j}$};
        \node at (0,-0.2) {$a$};
        \node at (0.8,-0.2) {$b$};
        \node at (1.6,-0.2) {$\mathfrak{m}$};
        \node at (1.6,2.6){$\mathfrak{n}$};
        \node at (1,1.4){$c$};
    \end{tikzpicture} \, = \, \sum_{\mathfrak{o} , \mathsf{k} , \mathsf{l}} \left(^\rhd F_{a b \mathfrak{m}}^\mathfrak{n} \right)_{c , \mathsf{i} , \mathsf{j}}^{\mathfrak{o} , \mathsf{k} , \mathsf{l}} \, 
    
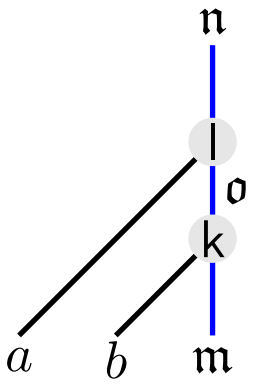
\begin{tikzpicture}[baseline=(current  bounding  box.center),scale=0.8]
        \draw[line width=1, color=blue] (1.6,0) -- (1.6,2.4);
        \draw[line width=1] (0,0) -- (1.6,1.6);
        \draw[line width=1] (0.8,0) -- (1.6,0.8);
        \draw[draw=none,fill=gray!20] (1.6,0.8) circle (0.2); \node at (1.6,0.8){$\mathsf{k}$};
        \draw[draw=none,fill=gray!20] (1.6,1.6) circle (0.2); \node at (1.6,1.6){$\mathsf{l}$};
        \node at (0,-0.2) {$a$};
        \node at (0.8,-0.2) {$b$};
        \node at (1.6,-0.2) {$\mathfrak{m}$};
        \node at (1.6,2.6){$\mathfrak{n}$};
        \node at (1.8,1.2){$\mathfrak{o}$};        
    \end{tikzpicture} \; .
\end{equation}
Extending by additivity defines ${^\rhd F}_{X_1X_2\mathfrak{m}}^{\mathfrak{n}}$ for general objects $X_1,X_2\in\mathcal{C}$. Its inverse, denoted as ${^\rhd F}_{\mathfrak{n}}^{X_1X_2\mathfrak{m}}$, describes recoupling of the splitting bases and satisfies
\begin{equation}
    \sum_{\mathfrak{o} , \mathsf{k} , \mathsf{l}} \left({^\rhd F}_\mathfrak{n}^{X_1 X_2 \mathfrak{m}}\right)_{c' , \mathsf{i}' , \mathsf{j}'}^{\mathfrak{o} , \mathsf{k} , \mathsf{l}} \left({^\rhd F_{X_1 X_2 \mathfrak{m}}^\mathfrak{n}}\right)_{c , \mathsf{i} , \mathsf{j}}^{\mathfrak{o} , \mathsf{k} , \mathsf{l}} = \delta_{c' c} \delta_{\mathsf{i}' \mathsf{i}} \delta_{\mathsf{j}' \mathsf{j}} \; .
\end{equation}
Throughout, we use unitary fusion and module data with orthonormal fusion and splitting bases, so that the inverse $F$-matrix is the adjoint of the forward one.

\paragraph{Classification of module categories.} An algebra object $A\in\mathcal{C}$ is equipped with multiplication $A\otimes A\to A$ and a unit $\mathbbm{1}\to A$, satisfying associativity and unit conditions. A right $A$-module is an object $M\in\mathcal{C}$ with an action $M\otimes A\to M$ satisfying the usual module axioms. These conditions are understood with the associativity and unit constraints of $\mathcal{C}$ \cite[Sec.~7.8]{EGNO2015}.
The right $A$-modules and their $A$-linear morphisms form the category $\mathcal{C}_A$, with $\mathcal{C}$ acting by tensoring from the left.

By Ostrik's theorem, every finite semisimple indecomposable $\mathcal{C}$-module category $\mathcal{M}$ is equivalent to $\mathcal{C}_A$ as a $\mathcal{C}$-module category for some semisimple indecomposable algebra object $A\in\mathcal{C}$ \cite[Theorem~1]{Ostrik2003}.
Two algebra objects $A$ and $B$ are called Morita equivalent if $\mathcal{C}_A$ and $\mathcal{C}_B$ are equivalent as $\mathcal{C}$-module categories. Thus $\mathcal{M}$ determines $A$ only up to Morita equivalence.

\paragraph{Dual category.} An $(A,A)$-bimodule is an object of $\mathcal{C}$ with compatible left and right $A$-actions. These bimodules form the fusion category $\mathcal{D}={}_A\mathcal{C}_A$, with tensor product over $A$, denoted by $\otimes_A$, and unit object $A$. The right action $M\lhd B=M\otimes_A B$ makes $\mathcal{C}_A$ a $(\mathcal{C},\mathcal{D})$-bimodule category. Under $\mathcal{M}=\mathcal{C}_A$, we can identify $\mathcal{D}$ with $\mathcal{C}^{\ast}_{\mathcal{M}}$, the dual category that we introduced in the footnote~\ref{footnote1}. We use reverse composition as its tensor product, so that $\mathcal{D}$ acts from the right; this is our convention for the dual category~\cite[Secs.~7.11--7.12]{EGNO2015}.

The simple objects of $\mathcal{D}$ are labelled with lowercase Greek letters $\alpha , \beta , \cdots$. The right action $\mathcal{M} \lhd \mathcal{D}$ decomposes on simple objects as
\begin{equation}
    \mathfrak{m} \lhd \alpha = \bigoplus_\mathfrak{n} N_{\mathfrak{m} \alpha}^\mathfrak{n} \, \mathfrak{n} \, , \quad N_{\mathfrak{m} \alpha}^\mathfrak{n} \in \mathbb{N} \; .
\end{equation}
Choose paired right-module fusion and splitting bases as for the left action, with ${^\lhd\mu}_{\mathfrak{m}\alpha}^{\mathfrak{n},\mathsf{i}}$ a basis of $\mathrm{Hom}_{\mathcal{M}}(\mathfrak{m}\lhd\alpha,\mathfrak{n})$. The bimodule associator $(a\rhd\mathfrak{m})\lhd\alpha\cong a\rhd(\mathfrak{m}\lhd\alpha)$ is encoded in these bases by the bimodule $F$-matrix:
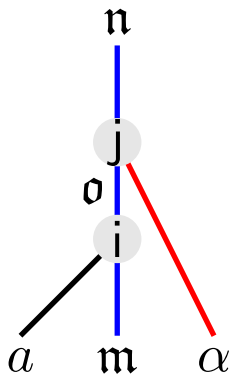
\begin{equation}\label{bimoduleFsymbol}
    {^\rhd \mu}_{a \mathfrak{m}}^{\mathfrak{o} , \mathsf{i}} \otimes {^\lhd \mu}_{\mathfrak{o} \alpha}^{\mathfrak{n} , \mathsf{j}} = \sum_{\mathfrak{p} , \mathsf{k}  , \mathsf{l}} \left({^{\bowtie} F}_{a \mathfrak{m} \alpha}^\mathfrak{n}\right)_{\mathfrak{o} , \mathsf{i} , \mathsf{j}}^{\mathfrak{p} , \mathsf{k} , \mathsf{l}} \, {^\rhd \mu}_{a \mathfrak{p}}^{\mathfrak{n} , \mathsf{l}} \otimes {^\lhd \mu}_{\mathfrak{m} \alpha}^{\mathfrak{p} , \mathsf{k}} \, , \quad \text{i.e.} \quad 
    \begin{tikzpicture}[baseline=(current  bounding  box.center),scale=0.8]
        \draw[line width=1,color=blue] (0,0) -- (0,2.4);
        \draw[line width=1] (-0.8,0) -- (0,0.8);
        \draw[line width=1,color=red] (0.8,0) -- (0,1.6);
        \draw[draw=none,fill=gray!20] (0,0.8) circle (0.2); \node at (0,0.8){$\mathsf{i}$};
        \draw[draw=none,fill=gray!20] (0,1.6) circle (0.2); \node at (0,1.6){$\mathsf{j}$};
        \node at (-0.8,-0.2){$a$};
        \node at (0,-0.2){$\mathfrak{m}$};
        \node at (0.8,-0.2){$\alpha$};
        \node at (0,2.6){$\mathfrak{n}$};
        \node at (-0.2,1.2){$\mathfrak{o}$};
    \end{tikzpicture} \, = \, \sum_{\mathfrak{p} , \mathsf{k}  , \mathsf{l}} \left({^{\bowtie} F}_{a \mathfrak{m} \alpha}^\mathfrak{n}\right)_{\mathfrak{o} , \mathsf{i} , \mathsf{j}}^{\mathfrak{p} , \mathsf{k} , \mathsf{l}} \, 
    
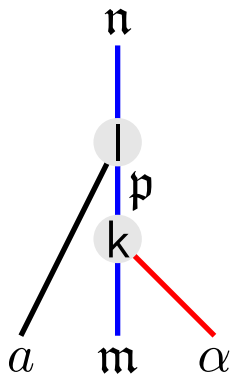
\begin{tikzpicture}[baseline=(current bounding  box.center),scale=0.8]
        \draw[line width=1,color=blue] (0,0) -- (0,2.4);
        \draw[line width=1] (-0.8,0) -- (0,1.6);
        \draw[line width=1,color=red] (0.8,0) -- (0,0.8);
        \draw[draw=none,fill=gray!20] (0,0.8) circle (0.2); \node at (0,0.8){$\mathsf{k}$};
        \draw[draw=none,fill=gray!20] (0,1.6) circle (0.2); \node at (0,1.6){$\mathsf{l}$};
        \node at (-0.8,-0.2){$a$};
        \node at (0,-0.2){$\mathfrak{m}$};
        \node at (0.8,-0.2){$\alpha$};
        \node at (0,2.6){$\mathfrak{n}$};
        \node at (0.2,1.2){$\mathfrak{p}$};
    \end{tikzpicture} \; .
\end{equation}
Extending by additivity defines these matrices for general objects $X\in\mathcal{C}$. Compatibility with the left-module associator gives the following pentagon relation:
\begin{equation}\label{bimodulepentagon}
    \sum_{\mathsf{i}_1} \left(^{\bowtie} F_{c \mathfrak{m} \alpha}^\mathfrak{n}\right)_{\mathfrak{o} , \mathsf{j} , \mathsf{k}}^{\mathfrak{p} , \mathsf{i}' , \mathsf{i}_1} \left( {^\rhd F}_{X_1 X_2 \mathfrak{p}}^\mathfrak{n}\right)_{c , \mathsf{i} , \mathsf{i}_1}^{\mathfrak{q} , \mathsf{j}' , \mathsf{k}'} = \sum_{\mathfrak{r} , \mathsf{i}_2 , \mathsf{j}_2 , \mathsf{i}_3} \left( {^\rhd F}_{X_1 X_2 \mathfrak{m}}^\mathfrak{o}\right)_{c , \mathsf{i} , \mathsf{j}}^{\mathfrak{r} , \mathsf{i}_2 , \mathsf{j}_2} \left({^{\bowtie} F}_{X_1 \mathfrak{r} \alpha}^\mathfrak{n} \right)_{\mathfrak{o} , \mathsf{j}_2 , \mathsf{k}}^{\mathfrak{q} , \mathsf{i}_3 , \mathsf{k}'} \left( {^{\bowtie} F}_{X_2 \mathfrak{m} \alpha}^\mathfrak{q}\right)_{\mathfrak{r} , \mathsf{i}_2 , \mathsf{i}_3}^{\mathfrak{p} , \mathsf{i}' , \mathsf{j}'} \; .
\end{equation}

\subsection{Hilbert space}

Choose an object $X\in\mathcal{C}$, not necessarily simple. The local Hilbert space is $\bigoplus_{\mathfrak{m},\mathfrak{n}}{^\rhd V}_{\mathfrak{n}}^{X\mathfrak{m}}$, with splitting basis ${^\rhd\mu}_{\mathfrak{n}}^{X\mathfrak{m},\mathsf{i}}$, $\mathsf{i}=1,\ldots,N_{X\mathfrak{m}}^{\mathfrak{n}}$.\footnote{For fixed simple labels $\mathfrak{m},\mathfrak{n}$, extend the dual bases introduced above by additivity in $X$, so that
\begin{equation*}
    {^\rhd\mu}_{X\mathfrak{m}}^{\mathfrak{n},\mathsf{i}}\circ{^\rhd\mu}_{\mathfrak{n}}^{X\mathfrak{m},\mathsf{i}'}=\delta_{\mathsf{i}\mathsf{i}'}\mathrm{id}_{\mathfrak{n}}\; .
\end{equation*}
Composition identifies the fusion and splitting spaces as dual vector spaces; pairings between different $(\mathfrak{m},\mathfrak{n})$ sectors vanish.}
We identify each splitting with a ket:
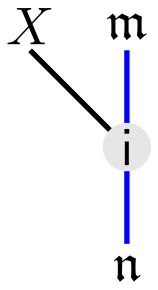
\begin{equation}
    {^\rhd \mu}_{\mathfrak{n}}^{X \mathfrak{m} , \mathsf{i}} \, = \,
    \begin{tikzpicture}[baseline=(current  bounding  box.center),scale=0.8]
        \draw[line width=1] (0,0) -- (0.8,-0.8);
        \draw[line width=1,color=blue] (0.8,0) -- (0.8,-1.6);
        \draw[draw=none,fill=gray!20] (0.8,-0.8) circle (0.2); \node at (0.8,-0.8){$\mathsf{i}$};
        \node at (0,0.2){$X$};
        \node at (0.8,0.2){$\mathfrak{m}$};
        \node at (0.8,-1.8){$\mathfrak{n}$};
    \end{tikzpicture} \qquad \Rightarrow \qquad | \mathfrak{n} X \mathfrak{m} , \mathsf{i} \rangle \, = \,
    
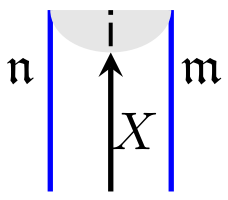
\begin{tikzpicture}[baseline=(current bounding  box.center),scale=0.8]
        \draw[line width=1,-stealth] (0,0) -- (0,1.15);
        \draw[line width=1,color=blue] (-0.5,0) -- (-0.5,1.5);
        \draw[line width=1,color=blue] (0.5,0) -- (0.5,1.5);
        \fill[gray!20] (0.5,1.5) arc(0:-180:0.5 and 0.35) -- cycle;
        \node at (0,1.35){$\mathsf{i}$};
        \node at (0.2,0.5){$X$};
        \node at (0.75,1){$\mathfrak{m}$};
        \node at (-0.75,1){$\mathfrak{n}$};
    \end{tikzpicture} \; .
\end{equation}
The corresponding fusion basis spans the dual space $\bigoplus_{\mathfrak{m},\mathfrak{n}}{^\rhd V}_{X\mathfrak{m}}^{\mathfrak{n}}$ and defines the bras:
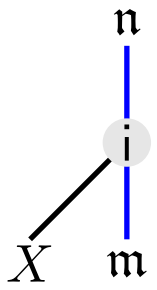
\begin{equation}
    {^\rhd \mu}_{X \mathfrak{m}}^{\mathfrak{n} , \mathsf{i}} \, = \, 
    \begin{tikzpicture}[baseline=(current  bounding  box.center),scale=0.8]
        \draw[line width=1] (0,0) -- (0.8,0.8);
        \draw[line width=1,color=blue] (0.8,0) -- (0.8,1.6);
        \draw[draw=none,fill=gray!20] (0.8,0.8) circle (0.2); \node at (0.8,0.8){$\mathsf{i}$};
        \node at (0,-0.2){$X$};
        \node at (0.8,-0.2){$\mathfrak{m}$};
        \node at (0.8,1.8){$\mathfrak{n}$};
    \end{tikzpicture} \qquad \Rightarrow \qquad 
    \langle \mathfrak{n} X \mathfrak{m} , \mathsf{i} | \, = \, 
    
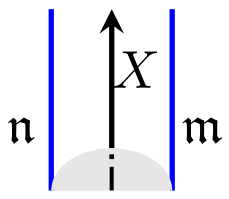
\begin{tikzpicture}[baseline=(current bounding  box.center),scale=0.8]
        \draw[line width=1,-stealth] (0,-1.15) -- (0,0);
        \draw[line width=1,color=blue] (-0.5,0) -- (-0.5,-1.5);
        \draw[line width=1,color=blue] (0.5,0) -- (0.5,-1.5);
        \fill[gray!20] (-0.5,-1.5) arc(180:0:0.5 and 0.35) -- cycle;
        \node at (0,-1.35){$\mathsf{i}$};
        \node at (0.2,-0.5){$X$};
        \node at (0.75,-1){$\mathfrak{m}$};
        \node at (-0.75,-1){$\mathfrak{n}$};
    \end{tikzpicture} \; .
\end{equation}
The local basis is orthonormal, i.e.
\begin{equation}
    \langle \mathfrak{n} X \mathfrak{m} , \mathsf{i} | \mathfrak{n}' X \mathfrak{m}' , \mathsf{i}' \rangle = \delta_{\mathfrak{n} \mathfrak{n}'} \delta_{\mathfrak{m} \mathfrak{m}'} \delta_{\mathsf{i} \mathsf{i}'} \; .
\end{equation}
Graphically, the inner product glues the bra and ket along their gray boundaries.

We consider a chain of length $L$ with periodic boundary conditions, $\mathsf{k}_{L+j} = \mathsf{k}_{j}$ and $\mathfrak{m}_{L+j-\frac12} = \mathfrak{m}_{j-\frac12}$. The link variables $\mathfrak{m}_{j-\frac12}$ are simple objects of $\mathcal{M}$, and we have a local basis consisting of states $|\mathfrak{m}_{j-\frac12}X\mathfrak{m}_{j+\frac12},\mathsf{k}_j\rangle$ for each $j = 1,\ldots,L$, where $\mathsf{k}_j=1,\ldots,N_{X\mathfrak{m}_{j+\frac12}}^{\mathfrak{m}_{j-\frac12}}$. With the local basis states, we write down the global basis state,
\begin{equation}\label{states}
    \bigotimes_j | \mathfrak{m}_{j - \frac{1}{2}} X  \mathfrak{m}_{j + \frac{1}{2}} , \mathsf{k}_j \rangle \, = \,
    \chainstate \; ;
\end{equation}
and the global Hilbert space is spanned by all admissible periodic paths of the link variables $\mathfrak{m}_{j-\frac12}$,
\begin{equation} \label{globalhilbertspace}
\begin{split}
    \mathcal{H} & = \bigoplus_{\{\mathfrak{m}_{j - \frac{1}{2}}\}} \bigoplus_{\{\mathsf{k}_j\}} \mathbb{C} \left[
    \chainstate \right] \\
    & = \bigoplus_{\{\mathfrak{m}_{j-\frac12}\}}\bigotimes_{j=1}^{L}{^\rhd V}_{\mathfrak{m}_{j-\frac12}}^{X\mathfrak{m}_{j+\frac12}} \; .
\end{split}
\end{equation}
We write $V_{\mathcal{M}}=\bigoplus_{\mathfrak{m}}\mathbb{C}|\mathfrak{m}\rangle$ for the link-label space. Neighboring sites share a link label, and the labels on the two sides of a site must be compatible with the action \eqref{leftaction}, i.e.~$N_{X\mathfrak{m}_{j+\frac12}}^{\mathfrak{m}_{j-\frac12}}\neq0$. In general, $\mathcal{H}$ is therefore a constrained subspace of the tensor product of the link-label spaces $V_{\mathcal{M}}$ and of the multiplicity spaces of the sites, rather than a tensor product of local Hilbert spaces. The constraint can however be vacuous: for instance, when $\mathcal{M}=\mathrm{Vec}$ has a single simple object, $\mathcal{H}$ is an ordinary tensor product of the multiplicity spaces, see Sec.~\ref{subsec:NR6}.

\subsection{Projectors}

For a simple object $a\in\mathcal{C}$ and $\mathsf{p}=1,\ldots,N_{XX}^{a}$, the projector $P_j^{(a,\mathsf{p})}$ selects the $\mathsf{p}$-th copy of $a$ in $X\otimes X$ at sites $j,j+1$, leaving the outer module labels unchanged.
For fixed $\mathfrak{m}_{j-\frac12},\mathfrak{m}_{j+\frac32}$, it acts on the constrained local space
\begin{equation*}
    \bigoplus_{\mathfrak{m}_{j+\frac12}}
    {^\rhd V}_{\mathfrak{m}_{j-\frac12}}^{X\mathfrak{m}_{j+\frac12}}
    \otimes
    {^\rhd V}_{\mathfrak{m}_{j+\frac12}}^{X\mathfrak{m}_{j+\frac32}}.
\end{equation*}
Its graphical definition is
\begin{equation}
    P_j^{(a , \mathsf{p} )} \, := \,
    \projdiagram \, = \, \sum_{\{\mathfrak{m}\} , \{\mathfrak{m}'\}} \sum_{\{\mathsf{k}\} , \{\mathsf{k}'\}} 
    \projdiagram[\projlabels]  \; .
\end{equation}
The labelled summand has the matrix-element expansion
\begin{equation}
\label{eq:projectormatrixelements}
    \projdiagram[\projlabels] \, = \, \begin{aligned}[c]
        & \sum_{\mathsf{p}'} \left( {^\rhd F}_{\mathfrak{m}_{j - 1/2}}^{X X \mathfrak{m}_{j + 3/2}}\right)_{a , \mathsf{p} , \mathsf{p}'}^{\mathfrak{m}'_{j + 1/2} , \mathsf{k}'_{j + 1} , \mathsf{k}'_j}  \left( {^\rhd F}_{X X \mathfrak{m}_{j + 3/2}}^{\mathfrak{m}_{j - 1/2}}\right)_{a , \mathsf{p} , \mathsf{p}'}^{\mathfrak{m}_{j + 1/2} , \mathsf{k}_{j + 1} , \mathsf{k}_j} \\ & \quad \times |\mathfrak{m}_{j - \frac{1}{2}} X \mathfrak{m}'_{j + \frac{1}{2}} , \mathsf{k}'_j \rangle | \mathfrak{m}'_{j + \frac{1}{2}} X \mathfrak{m}_{j + \frac{3}{2}} , \mathsf{k}'_{j + 1} \rangle \langle \mathfrak{m}_{j - \frac{1}{2}} X \mathfrak{m}_{j + \frac{1}{2}} , \mathsf{k}_j | \langle \mathfrak{m}_{j + \frac{1}{2}} X \mathfrak{m}_{j + \frac{3}{2}} , \mathsf{k}_{j + 1}| \; .
    \end{aligned}  
\end{equation}
Here $\mathsf{p}'=1,\ldots,N_{a\mathfrak{m}_{j+\frac32}}^{\mathfrak{m}_{j-\frac12}}$, and all sums run over admissible labels and multiplicities. The first factor is an element of the inverse $F$-matrix ${^\rhd F}_{\mathfrak{n}}^{XX\mathfrak{m}}$ defined below \eqref{leftmoduleFsymbol}. For unitary $F$-matrices, its elements are the complex conjugates of those of the forward $F$-matrix with the same index placement,
\begin{equation}
    \left({^\rhd F}_{\mathfrak{n}}^{X X \mathfrak{m}}\right)_{a , \mathsf{p} , \mathsf{p}'}^{\mathfrak{o} , \mathsf{k} , \mathsf{l}} = \overline{\left({^\rhd F}_{X X \mathfrak{m}}^{\mathfrak{n}}\right)_{a , \mathsf{p} , \mathsf{p}'}^{\mathfrak{o} , \mathsf{k} , \mathsf{l}}} \; ,
\label{eq:Finverseconj}
\end{equation}
so that the coefficient in \eqref{eq:projectormatrixelements} is $\sum_{\mathsf{p}'}\overline{F^{\,b'}_{a,\mathsf{p},\mathsf{p}'}}\,F^{\,b}_{a,\mathsf{p},\mathsf{p}'}$, with $b'$ and $b$ the output and input labels. This complex conjugation is essential for the positivity of the projectors whenever the $F$-matrices have complex entries, as for $\mathcal{M}=\langle r\rangle$ (App.~\ref{app:tencases}). The inverse $F$-matrix identity gives
\begin{equation}
    P_j^{(a , \mathsf{p})} \circ P_j^{(b , \mathsf{q})} = \delta_{a b} \delta_{\mathsf{p} \mathsf{q}} P_j^{(a , \mathsf{p})} \; .
\end{equation}

Unitarity also gives $\bigl(P_j^{(a,\mathsf{p})}\bigr)^\dagger=P_j^{(a,\mathsf{p})}$. For fixed input labels, the full local action is
\begin{equation}
\begin{split}
    & \sum_{\substack{\mathfrak{m}'_{j+\frac12}\\\mathsf{k}'_j,\mathsf{k}'_{j+1}}}
    \projdiagram[\projlabels] \circ 
    \twosites{\mathsf{k}_j}{\mathsf{k}_{j + 1}}{\mathfrak{m}_{j + \frac{1}{2}}} \\ 
    & \quad = \, \sum_{\substack{\mathfrak{m}'_{j+\frac12}\\\mathsf{k}'_j,\mathsf{k}'_{j+1},\mathsf{p}'}} \left( {^\rhd F}_{\mathfrak{m}_{j - 1/2}}^{X X \mathfrak{m}_{j + 3/2}}\right)_{a , \mathsf{p} , \mathsf{p}'}^{\mathfrak{m}'_{j + 1/2} , \mathsf{k}'_{j + 1} , \mathsf{k}'_j}  \left( {^\rhd F}_{X X \mathfrak{m}_{j + 3/2}}^{\mathfrak{m}_{j - 1/2}}\right)_{a , \mathsf{p} , \mathsf{p}'}^{\mathfrak{m}_{j + 1/2} , \mathsf{k}_{j + 1} , \mathsf{k}_j}
   \twosites{\mathsf{k}'_j}{\mathsf{k}'_{j + 1}}{\mathfrak{m}'_{j + \frac{1}{2}}} \; .
\end{split}
\end{equation}
Only the middle module label and the two adjacent vertex indices can change, so the projectors preserve the matching constraints and hence the global Hilbert space \eqref{globalhilbertspace}. For multiplicity-free $X\otimes X$, we suppress $\mathsf{p}$, as in App.~\ref{app:TYandcTL}.

\paragraph{Symmetry operators.}

Each simple object $\alpha$ of the dual category $\mathcal{C}^{\ast}_{\mathcal{M}}$ is represented on the lattice by an operator $O^{(\alpha)}$ that commutes with every projector $P_j^{(a,\mathsf{p})}$. This is a property of the local operators rather than of the Hilbert space: the operators $O^{(\alpha)}$ commute with every element of the bond algebra generated by the projectors, and in particular with any Hamiltonian of the form
\begin{equation}
    H = \sum_{j , a, \mathsf{p}} h(j , a , \mathsf{p}) P_j^{(a , \mathsf{p})} \; ,
\label{eq:generalH}
\end{equation}
where $h (j , a , \mathsf{p})$ are arbitrary coefficients. In this sense, such Hamiltonians have a $\mathcal{C}^{\ast}_{\mathcal{M}}$ symmetry. The symmetry operators are implemented as matrix product operators. The bond space of $O^{(\alpha)}$ is $\mathcal{H}_\alpha = \bigoplus_{\mathfrak{m} , \mathfrak{n}} {^\lhd V}_\mathfrak{n}^{\mathfrak{m} \alpha}$ with splitting basis ${^\lhd \mu}_\mathfrak{n}^{\mathfrak{m}  \alpha}$. The ket/bra states are graphically represented as
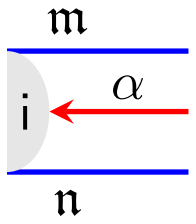
\begin{equation}
    | \mathfrak{m} \alpha \mathfrak{n} , \mathsf{i} \rangle \, = \, 
    \begin{tikzpicture}[baseline=(current bounding  box.center),scale=0.8]
        \draw[line width=1,color=red,-stealth] (0,0) -- (-1.15,0);
        \draw[line width=1,color=blue] (0,-0.5) -- (-1.5,-0.5);
        \draw[line width=1,color=blue] (0,0.5) -- (-1.5,0.5);
        \fill[gray!20] (-1.5,-0.5) arc(-90:90:0.35 and 0.5) -- cycle;
        \node at (-1.35,0){$\mathsf{i}$};
        \node at (-0.5,0.2){$\alpha$};
        \node at (-1,0.75){$\mathfrak{m}$};
        \node at (-1,-0.75){$\mathfrak{n}$};
    \end{tikzpicture} \, , \qquad \langle \mathfrak{m} \alpha \mathfrak{n} , \mathsf{i} | \, = \, 
    
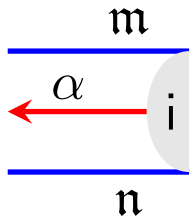
\begin{tikzpicture}[baseline=(current bounding  box.center),scale=0.8]
        \draw[line width=1,color=red,-stealth] (1.15,0) -- (0,0);
        \draw[line width=1,color=blue] (0,-0.5) -- (1.5,-0.5);
        \draw[line width=1,color=blue] (0,0.5) -- (1.5,0.5);
        \fill[gray!20] (1.5,-0.5) arc(270:90:0.35 and 0.5) -- cycle;
        \node at (1.35,0){$\mathsf{i}$};
        \node at (0.5,0.2){$\alpha$};
        \node at (1,0.75){$\mathfrak{m}$};
        \node at (1,-0.75){$\mathfrak{n}$};
    \end{tikzpicture} \; .
\end{equation}
The building blocks of the operator of $\alpha$ are in the form
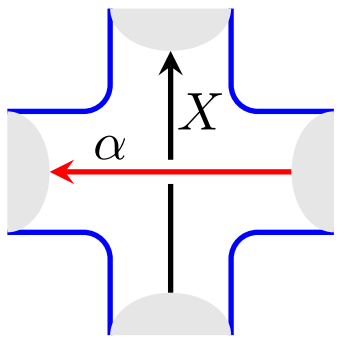
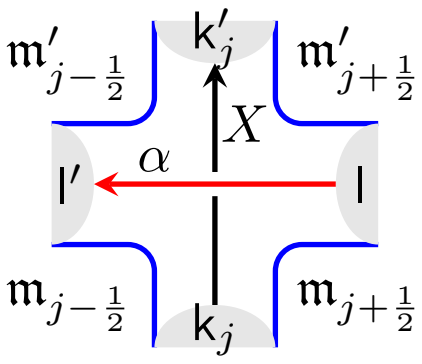
\begin{equation} \label{MPOblock}
    B^{(\alpha)}_j \, := \, 
    \mpoblock \, := \, \sum_{\{\mathfrak{m}\} , \{\mathfrak{m}'\}} \sum_{\substack{\mathsf{l} , \mathsf{l}' , \\ \mathsf{k}_j , \mathsf{k}_j'}} \,
    \mpoblock[\mpolabels] \; .
\end{equation}
The labelled summand has the matrix-element expansion
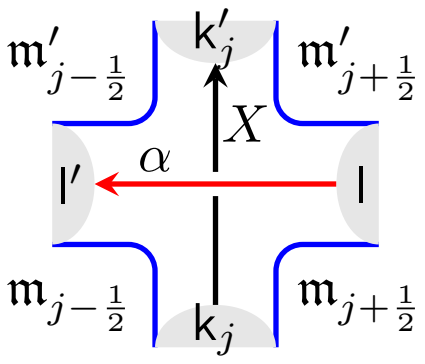
\begin{equation}
    \mpoblock[\mpolabels] \, = \, \begin{aligned}[c]
        & \left(^{\bowtie} F_{X \mathfrak{m}'_{j + 1/2} \alpha}^{\mathfrak{m}_{j - 1/2}}\right)_{\mathfrak{m}'_{j - 1/2} , \mathsf{k}'_j , \mathsf{l}'}^{\mathfrak{m}_{j + 1/2} , \mathsf{l} , \mathsf{k}_j} \\ & \quad \times | \mathfrak{m}'_{j - 1/2} X \mathfrak{m}'_{j + 1/2} , \mathsf{k}'_j \rangle | \mathfrak{m}'_{j - 1/2} \alpha \mathfrak{m}_{j - 1/2} , \mathsf{l}' \rangle \\ & \quad \times \langle \mathfrak{m}_{j - 1/2} X \mathfrak{m}_{j + 1/2} , \mathsf{k}_j| \langle \mathfrak{m}'_{j + 1/2} \alpha \mathfrak{m}_{j + 1/2} , \mathsf{l} | \; .
    \end{aligned}
\end{equation}
The operator of $\alpha$ is 
\begin{equation}
    O^{(\alpha)} = \mathrm{Tr}_{\mathcal{H}_\alpha} \left(\overset{\longleftarrow}{\prod_j} B_j^{(\alpha)}\right) \; .
\end{equation}

To show that $O^{(\alpha)}$ commutes with the projectors, we write $P_j^{(a,\mathsf{p})}=S_j^{(a,\mathsf{p})}\big(S_j^{(a,\mathsf{p})}\big)^\dagger$, where $S_j^{(a,\mathsf{p})}$ denotes the upper half of the diagram defining $P_j^{(a,\mathsf{p})}$, i.e.\ the isometric splitting map from the $\mathsf{p}$-th copy of $a$ into the two $X$'s at sites $j,j+1$, and $\big(S_j^{(a,\mathsf{p})}\big)^\dagger$ the lower half, i.e.\ the corresponding fusion map. The inverse $F$-matrix identity and the completeness of the splitting bases give
\begin{equation}
    \big(S_j^{(b,\mathsf{q})}\big)^\dagger S_j^{(a,\mathsf{p})}=\delta_{ab}\delta_{\mathsf{p}\mathsf{q}} \, , \qquad
    \sum_{a,\mathsf{p}} S_j^{(a,\mathsf{p})}\big(S_j^{(a,\mathsf{p})}\big)^\dagger = 1 \; .
\label{eq:Sorthocomplete}
\end{equation}
The key input is the bimodule pentagon \eqref{bimodulepentagon} with $X_1=X_2=X$ and $c=a$. Graphically, it states that
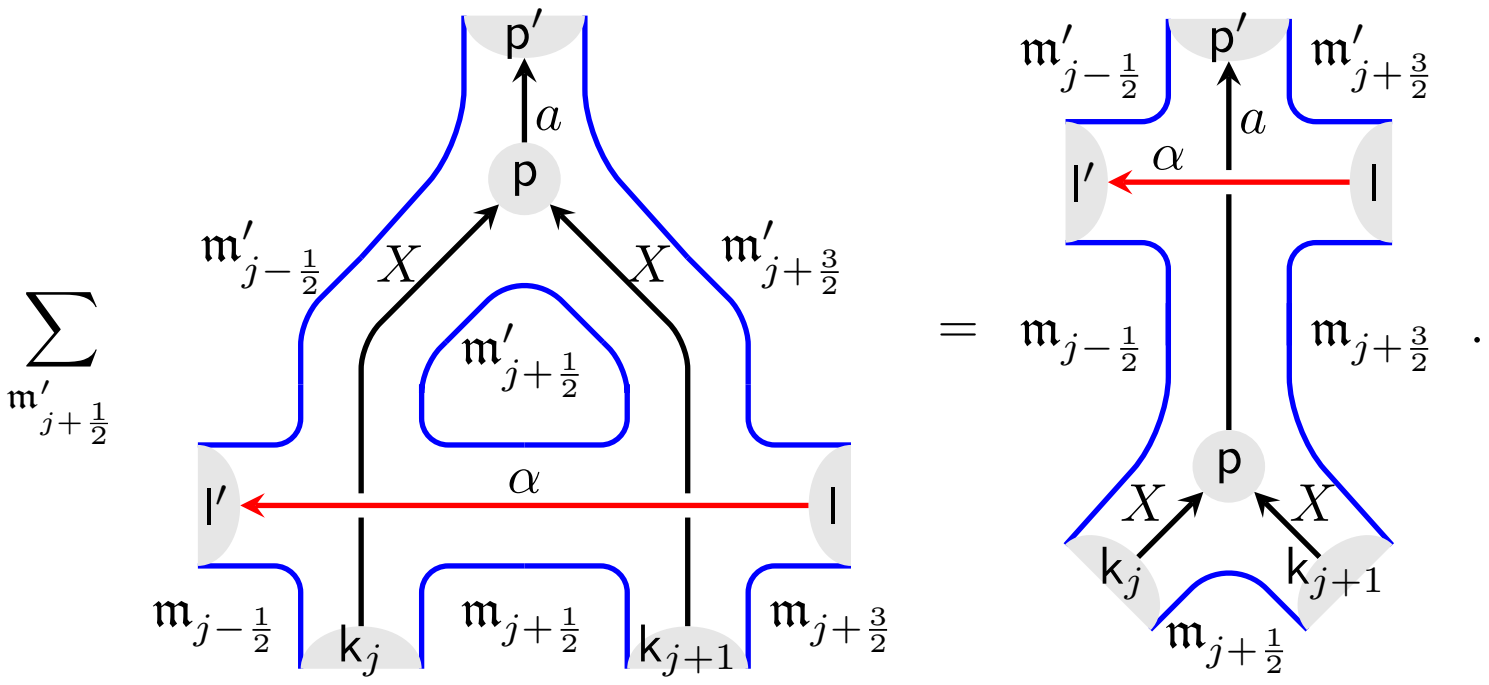
\begin{equation}
   \sum_{\mathfrak{m}'_{j + \frac{1}{2}}} \, \begin{tikzpicture}[baseline=(current bounding box.center),scale=0.8]
        \draw[line width=1] (0,-1) -- (0,-0.1);
        \draw[line width=1,-stealth] (1.35,3) -- (1.35,3.7);
        \draw[line width=1,-stealth,rounded corners=5pt] (0,0.1) -- (0,1.35) -- (1.14,2.49);
        \draw[line width=1] (2.7,-1) -- (2.7,-0.1);
        \draw[line width=1,-stealth,rounded corners=5pt] (2.7,0.1) -- (2.7,1.35) -- (1.56,2.49);
        \draw[line width=1,color=red,-stealth] (3.7,0) -- (-1,0);
        \draw[line width=1,color=blue,rounded corners=5pt] (-1.35,0.5) -- (-0.5,0.5) -- (-0.5,1);
        \draw[line width=1,color=blue,rounded corners=5pt] (1.35,0.5) -- (0.5,0.5) -- (0.5,1);
        \draw[line width=1,color=blue,rounded corners=5pt] (-1.35,-0.5) -- (-0.5,-0.5) -- (-0.5,-1.35);
        \draw[line width=1,color=blue,rounded corners=5pt] (1.35,-0.5) -- (0.5,-0.5) -- (0.5,-1.35);
        \draw[line width=1,color=blue,rounded corners=5pt] (1.35,0.5) -- (2.2,0.5) -- (2.2,1);
        \draw[line width=1,color=blue,rounded corners=5pt] (4.05,0.5) -- (3.2,0.5) -- (3.2,1);
        \draw[line width=1,color=blue,rounded corners=5pt] (1.35,-0.5) -- (2.2,-0.5) -- (2.2,-1.35);
        \draw[line width=1,color=blue,rounded corners=5pt] (4.05,-0.5) -- (3.2,-0.5) -- (3.2,-1.35);
        \draw[line width=1,color=blue,rounded corners=10pt] (0,2.05) -- (0.85,3) -- (0.85,4.05);
        \draw[line width=1,color=blue,rounded corners=10pt] (2.7,2.05) -- (1.85,3) -- (1.85,4.05);
        \draw[line width=1,color=blue,rounded corners=10pt] (0.7,1.35) -- (1.35,2) -- (2,1.35);
        \draw[line width=1,color=blue,rounded corners=5pt] (-0.5,1) -- (-0.5,1.55) -- (0,2.05);
        \draw[line width=1,color=blue,rounded corners=5pt] (3.2,1) -- (3.2,1.55) -- (2.7,2.05);
        \draw[line width=1,color=blue,rounded corners=5pt] (0.5,1) -- (0.5,1.15) -- (0.7,1.35);
        \draw[line width=1,color=blue,rounded corners=5pt] (2.2,1) -- (2.2,1.15) -- (2,1.35);
        \draw[draw=none,fill=gray!20] (1.35,2.7) circle (0.3); \node at (1.35,2.7){$\mathsf{p}$};
        \fill[gray!20] (0.85,4.05) arc(180:360:0.5 and 0.35) -- cycle; \node at (1.35,3.9){$\mathsf{p}'$};
        \fill[gray!20] (-1.35,-0.5) arc (-90:90:0.35 and 0.5) -- cycle;         \node at (-1.2,0){$\mathsf{l}'$};
        \fill[gray!20] (0.5,-1.35) arc (0:180:0.5 and 0.35) -- cycle; \node at (0,-1.2){$\mathsf{k}_j$};
        \fill[gray!20] (3.2,-1.35) arc (0:180:0.5 and 0.35) -- cycle; \node at (2.7,-1.2){$\mathsf{k}_{j + 1}$};
        \fill[gray!20] (4.05,-0.5) arc (270:90:0.35 and 0.5) -- cycle; \node at (3.9,0){$\mathsf{l}$};
        \node at (1.35,0.2){$\alpha$};
        \node at (0.32,2){$X$};
        \node at (2.38,2){$X$};
        \node at (1.55,3.2){$a$};
        \node at (-1.2,-1){$\mathfrak{m}_{j - \frac{1}{2}}$};
        \node at (-0.8,2.05){$\mathfrak{m}'_{j - \frac{1}{2}}$};
        \node at (3.5,2.05){$\mathfrak{m}'_{j + \frac{3}{2}}$};
        \node at (1.35,-1){$\mathfrak{m}_{j + \frac{1}{2}}$};
        \node at (3.9,-1){$\mathfrak{m}_{j + \frac{3}{2}}$};
        \node at (1.35,1.2){$\mathfrak{m}'_{j + \frac{1}{2}}$};
    \end{tikzpicture} \, = \, 
   \begin{tikzpicture}[baseline=(current bounding box.center),scale=0.8]
        \draw[line width=1] (0,0.3) -- (0,2.25);
        \draw[line width=1,-stealth] (0,2.45) -- (0,3.35);
        \draw[line width=1,-stealth] (-0.75,-0.75) -- (-0.21,-0.21);
        \draw[line width=1,-stealth] (0.75,-0.75) -- (0.21,-0.21);
        \draw[line width=1,color=red,-stealth] (1,2.35) -- (-1,2.35);
        \draw[line width=1,color=blue,rounded corners=5pt] (-1.35,2.85) -- (-0.5,2.85) -- (-0.5,3.7);
        \draw[line width=1,color=blue,rounded corners=5pt] (1.35,2.85) -- (0.5,2.85) -- (0.5,3.7);
        \draw[line width=1,color=blue,rounded corners=5pt] (-1.35,1.85) -- (-0.5,1.85) -- (-0.5,1);
        \draw[line width=1,color=blue,rounded corners=5pt] (1.35,1.85) -- (0.5,1.85) -- (0.5,1);
        \draw[line width=1,color=blue,rounded corners=10pt] (-1.35,-0.65) -- (-0.5,0.3) -- (-0.5,1.35);
        \draw[line width=1,color=blue,rounded corners=10pt] (1.35,-0.65) -- (0.5,0.3) -- (0.5,1.35);
        \draw[line width=1,color=blue,rounded corners=10pt] (-0.65,-1.35) -- (0,-0.7) -- (0.65,-1.35);
        \fill[gray!20] (-1.35,1.85) arc (-90:90:0.35 and 0.5) -- cycle; \node at (-1.2,2.35){$\mathsf{l}'$};
        \fill[gray!20] (1.35,1.85) arc (270:90:0.35 and 0.5) -- cycle; \node at (1.2,2.35){$\mathsf{l}$};
        \fill[gray!20] (0.5,3.7) arc (0:-180:0.5 and 0.35) -- cycle; \node at (0,3.55){$\mathsf{p}'$};
        \draw[draw=none,fill=gray!20] (0,0) circle (0.3); \node at (0,0){$\mathsf{p}$};
        \fill[gray!20,rotate=45] (-0.5,-1.414) arc(180:0:0.5 and 0.35) -- cycle; \node at (0.88,-0.88){$\mathsf{k}_{j + 1}$};
        \fill[gray!20,rotate=315](-0.5,-1.414) arc(180:0:0.5 and 0.35) -- cycle; \node at (-0.88,-0.88){$\mathsf{k}_j$};
        \node at (-0.5,2.55){$\alpha$};
        \node at (0.2,2.85){$a$};
        \node at (1.2,3.35){$\mathfrak{m}'_{j + \frac{3}{2}}$};
        \node at (-1.2,3.35){$\mathfrak{m}'_{j - \frac{1}{2}}$};
        \node at (-0.7,-0.3){$X$};
        \node at (0.7,-0.3){$X$};
        \node at (1.2,1){$\mathfrak{m}_{j + \frac{3}{2}}$};
        \node at (-1.2,1){$\mathfrak{m}_{j - \frac{1}{2}}$};
        \node at (0,-1.5){$\mathfrak{m}_{j + \frac{1}{2}}$};
    \end{tikzpicture} \; .
\end{equation}
The left-hand side is the product of two neighboring MPO tensors $B^{(\alpha)}_jB^{(\alpha)}_{j+1}$, contracted along the internal bond, acting on the fusion vertex $X\otimes X\to a$, while the right-hand side is the fusion vertex followed by a single MPO tensor $B^{(\alpha)}_{a}$, defined as in \eqref{MPOblock} with the physical leg $X$ replaced by $a$. In operator form,
\begin{equation}
    \big(S_j^{(a,\mathsf{p})}\big)^\dagger\, B^{(\alpha)}_jB^{(\alpha)}_{j+1} = B^{(\alpha)}_{a}\, \big(S_j^{(a,\mathsf{p})}\big)^\dagger \; .
\label{eq:pullthrough1}
\end{equation}
Combining \eqref{eq:pullthrough1} with \eqref{eq:Sorthocomplete}, we also obtain
\begin{equation}
    B^{(\alpha)}_jB^{(\alpha)}_{j+1}\, S_j^{(b,\mathsf{q})}
    = \sum_{a,\mathsf{p}} S_j^{(a,\mathsf{p})}\, B^{(\alpha)}_{a}\, \big(S_j^{(a,\mathsf{p})}\big)^\dagger S_j^{(b,\mathsf{q})}
    = S_j^{(b,\mathsf{q})}\, B^{(\alpha)}_{b} \; .
\label{eq:pullthrough2}
\end{equation}
Therefore,
\begin{equation}
    P_j^{(a,\mathsf{p})}\, B^{(\alpha)}_jB^{(\alpha)}_{j+1}
    = S_j^{(a,\mathsf{p})}\, B^{(\alpha)}_{a}\, \big(S_j^{(a,\mathsf{p})}\big)^\dagger
    = B^{(\alpha)}_jB^{(\alpha)}_{j+1}\, P_j^{(a,\mathsf{p})} \; .
\end{equation}
Since $P_j^{(a,\mathsf{p})}$ acts trivially on the other MPO tensors, and the trace over the bond space $\mathcal{H}_\alpha$ is cyclic, it follows that
\begin{equation}
    \big[\,O^{(\alpha)},P_j^{(a,\mathsf{p})}\big]=0 \qquad \text{for all } j,\ a,\ \mathsf{p},\ \alpha \; ,
\end{equation}
including the projector acting across the periodic boundary. Hence any Hamiltonian of the form \eqref{eq:generalH} has the symmetry $\mathcal{C}^{\ast}_{\mathcal{M}}$. That the operators $O^{(\alpha)}$ obey the fusion rules of $\mathcal{C}^{\ast}_{\mathcal{M}}$ follows from the general construction of~\cite{Lootens:2021tet}, which we do not repeat here.

\paragraph{Algebra of projectors.}

For fixed $\mathcal{C}$, $X$, and $\mathcal{M}$, the bond algebra generated by the projectors $P_n^{(a,\mathsf{p})}$ consists of finite complex linear combinations of the identity and finite products of these projectors. Since the Hilbert space is periodic, we take $n\in\mathbb{Z}_L$, i.e.\ site indices are understood modulo $L$, and $P_L^{(a,\mathsf{p})}$ acts on the sites $L$ and $1$.

The projectors satisfy completeness, orthogonality, and commutativity at nonadjacent sites:
\begin{equation}
\begin{aligned}
    \sum_{a,\mathsf{p}}P_n^{(a,\mathsf{p})}&=1,\\
    P_n^{(a,\mathsf{p})}P_n^{(b,\mathsf{q})}
    &=\delta_{a,b}\delta_{\mathsf{p},\mathsf{q}}P_n^{(a,\mathsf{p})},\\
    P_m^{(a,\mathsf{p})}P_n^{(b,\mathsf{q})}
    &=P_n^{(b,\mathsf{q})}P_m^{(a,\mathsf{p})},\qquad |m-n|\geq2.
\end{aligned}
\label{eq:projectorbasicrelations}
\end{equation}
Here $a,b$ run over the simple summands of $X\otimes X$, and $\mathsf{p}=1,\ldots,N_{XX}^{a}$, $\mathsf{q}=1,\ldots,N_{XX}^{b}$. Completeness and orthogonality follow from the inverse $F$-matrix identity. Nonadjacent projectors commute because they act on disjoint pairs of $X$'s and preserve the outer module labels.

Products of neighboring projectors require recoupling three copies of $X$. Their path-basis matrix elements involve the module $F$-symbols, whereas the change between the two orders of fusing the $X$'s is governed by the $F$-symbols of $\mathcal{C}$. The module pentagon ensures that local relations obtained by this recoupling hold for every $\mathcal{M}$, although the matrix elements depend on $\mathcal{M}$ \cite[Sec.~II.D, Eq.~(38)]{Lootens:2021tet}.

For the Tambara--Yamagami categories $\mathrm{TY}(G,\chi,+1)$, which include $\mathrm{Rep}(D_8)$, these local relations take the form of the coupled Temperley--Lieb algebra. We define this algebra in Sec.~\ref{sec:coupledTL} and show in Sec.~\ref{subsec:TYprojectors} that the projectors furnish a representation of it.

\section{The coupled Temperley--Lieb algebra}
\label{sec:coupledTL}

\subsection{General definition}

In this section, we give a general definition of the coupled Temperley--Lieb~(TL) algebra associated with a finite Abelian group $G$ and its nondegenerate and symmetric bicharacter $\chi$.

For a finite Abelian group $G$, a bicharacter $\chi$ is defined as a map
\begin{equation}
    \chi \; : \; G \times G \to U(1) \; ,
\end{equation}
satisfying the relations
\begin{equation}
    \chi (gh,k) = \chi (g,k) \chi(h,k) \; , \quad \chi (g,hk) = \chi(g,h) \chi (g,k) \; , \quad g,h,k \in G \; .
\end{equation}
It is called ``nondegenerate'' when
\begin{equation}
    \chi (g,h) = 1 \text{ for all } h\in G \; \; \Rightarrow \; \; g = 1 \; ,
\end{equation}
and ``symmetric'' when
\begin{equation}
    \chi (g,h) = \chi (h,g) \; .
\end{equation}

We define the coupled TL algebra $\mathrm{cTL} (L,G,\chi)$ in terms of a set of generators 
\begin{equation}
    \{e^{(g)}_n  \}_{g \in G, n =1,2, \dots, L-1} \; ,
\end{equation}
satisfying the following relations:
\begin{equation}
    \frac{1}{\sqrt{|G|}}\sum_{g\in G} e^{(g)}_n = 1 \; , \quad e^{(g)}_n e^{(h)}_n = \sqrt{|G|} \, \delta_{g,h} \, e^{(g)}_n \; ; 
    \label{eq:coupledTL1}
\end{equation}
\begin{equation}
\begin{split}
    e^{(g)}_n e^{(h)}_{n\pm1} e^{(k)}_n & = \frac{1}{\sqrt{|G|}}\sum_{l\in G} \chi (h^{-1} l , g^{-1} k)^{\pm 1} e^{(l)}_{n\pm1} e^{(k)}_n \\
    & = \frac{1}{\sqrt{|G|}}\sum_{l\in G} \chi (h^{-1} l , g^{-1} k)^{\pm 1} e^{(g)}_{n} e^{(l)}_{n\pm 1} \; ;
\end{split}
\label{eq:coupledTL2}
\end{equation}
\begin{equation}
    e^{(g)}_m e^{(h)}_n = e^{(h)}_n e^{(g)}_m \; , \quad |m-n| \geq 2 \; .
\label{eq:coupledTL3}
\end{equation}

\emph{Remark.} The coupled TL algebra for the cyclic group $G = \mathbb{Z}_N$ and bicharacter $\chi(g,h) = \omega^{\pm gh}$ with $N$-th root of unity $\omega = e^{2\mathrm{i} \pi / N}$ and group elements $g,h \in \{ 0,1, \dots, N-1\}$ was defined in \cite{adderton2026planar}. We generalise the construction for generic finite Abelian group $G$ and nondegenerate, symmetric bicharacter $\chi$. 

Setting $g=h$ in \eqref{eq:coupledTL1} and $g=k$ in \eqref{eq:coupledTL2}, we have
\begin{equation}
    e^{(g)}_n e^{(g)}_n = \sqrt{|G|} \, e^{(g)}_n \; , \quad e^{(g)}_n e^{(h)}_{n\pm1} e^{(g)}_n = e^{(g)}_n \; .
\end{equation}
Hence, for each $g\in G$, the generators $\{e^{(g)}_n\}_{n =1,2, \dots, L-1}$ satisfy the defining relations of the Temperley--Lieb algebra $\mathrm{TL}_L(\beta)$ with fugacity $\beta = \sqrt{|G|}$, and $e_n\mapsto e^{(g)}_n$ defines a surjective homomorphism from $\mathrm{TL}_L(\sqrt{|G|})$ onto the subalgebra of $\mathrm{cTL}(L,G,\chi)$ that they generate. This subalgebra is thus a quotient of $\mathrm{TL}_L(\sqrt{|G|})$, but in general not isomorphic to it. For instance, for $G=\mathbb{Z}_2$ and $L=4$, the Fourier-transformed generators $\varepsilon_n=\frac{1}{\sqrt2}\big(e^{(0)}_n-e^{(1)}_n\big)$, $n=1,2,3$, are involutions, which anticommute for $|m-n|=1$ and commute otherwise, so that $\dim\mathrm{cTL}(4,\mathbb{Z}_2,\chi)\leq2^3=8$, whereas $\dim\mathrm{TL}_4(\sqrt2)=14$. Only the relations of $\mathrm{TL}_L(\sqrt{|G|})$, and not its faithfulness, are used below.

\emph{Periodic and affine versions.} For a periodic chain, we also need the generators acting across the boundary. We define the periodic coupled TL algebra $\mathrm{cTL}^{\rm per}(L,G,\chi)$, $L\geq3$, as the algebra generated by $e^{(g)}_n$ with $g\in G$ and $n\in\mathbb{Z}_L$, subject to the relations \eqref{eq:coupledTL1}--\eqref{eq:coupledTL3} with all site indices understood modulo $L$ (in \eqref{eq:coupledTL3}, $|m-n|\geq2$ is understood as the cyclic distance). In analogy with the periodic and affine TL algebras, one may further adjoin an invertible translation generator $\mathsf{U}$ satisfying
\begin{equation}
    \mathsf{U}\, e^{(g)}_n\, \mathsf{U}^{-1} = e^{(g)}_{n+1} \; , \qquad n\in\mathbb{Z}_L \; ,
\end{equation}
so that $\mathsf{U}^L$ commutes with all generators; we refer to the resulting algebra as the affine coupled TL algebra. All the arguments in this paper involve at most three consecutive generators, and therefore apply equally to $\mathrm{cTL}(L,G,\chi)$ and $\mathrm{cTL}^{\rm per}(L,G,\chi)$. In the lattice models of Sec.~\ref{sec:buildingmodels} on a periodic chain, $\mathsf{U}$ is represented by the lattice translation by one site. When the fusion graph is bipartite, the Hilbert space splits into two sectors according to the parity of the link labels; the translation exchanges these sectors, but is well defined on their direct sum (see Sec.~\ref{sec:5models}).

\emph{Example.} Take $G = \mathbb{Z}_2 = \{0,1\}$ and $\chi(g,h) = (-1)^{gh}$. When $L$ is even, a representation of the coupled TL algebra $\mathrm{cTL}(L, \mathbb{Z}_2, (-1)^{gh})$ on an open chain, over the Hilbert space $(\mathbb{C}^2)^{\otimes L/2}$, is given by
\begin{equation}
\begin{split}
    & e^{(0)}_{2n-1} \mapsto \frac{1}{\sqrt{2}} \left( 1 + \psigma^z_n \right) \; , \quad e^{(1)}_{2n-1} \mapsto \frac{1}{\sqrt{2}} \left( 1 - \psigma^z_n \right) \; , \\
    & e^{(0)}_{2n} \mapsto \frac{1}{\sqrt{2}} \left( 1 + \psigma^x_n \psigma^x_{n+1} \right) \; , \quad e^{(1)}_{2n} \mapsto \frac{1}{\sqrt{2}} \left( 1 - \psigma^x_n \psigma^x_{n+1} \right) \; .
\end{split}
\end{equation}
These generators can be used to construct the transverse field Ising model with open boundaries, i.e.
\begin{equation}
    H_{\rm TFIM} = -\lambda \sum_{n=1}^{L/2}  e^{(0)}_{2n-1} - \sum_{n=1}^{L/2-1}  e^{(0)}_{2n} \; .
\end{equation}

\subsection{Projectors of Tambara--Yamagami categories}
\label{subsec:TYprojectors}

We now apply the construction of Sec.~\ref{sec:buildingmodels} to $\mathcal{C}=\mathrm{TY}(G,\chi,+1)$, where $G$ is a finite Abelian group and $\chi$ a nondegenerate symmetric bicharacter. The non-invertible simple object $X$ satisfies $X\otimes X=\bigoplus_{g\in G}g$, so we write the projectors as $P_n^{(g)}$, without a multiplicity index. For arbitrary $\mathcal{M}$, the neighboring relation is
\begin{equation}
\begin{aligned}
    |G|P_n^{(g)}P_{n+\epsilon}^{(h)}P_n^{(k)}
    &=\sum_{l\in G}\chi(h^{-1}l,g^{-1}k)^{-\epsilon}
    P_{n+\epsilon}^{(l)}P_n^{(k)}\\
    &=\sum_{l\in G}\chi(h^{-1}l,g^{-1}k)^{-\epsilon}
    P_n^{(g)}P_{n+\epsilon}^{(l)},\qquad \epsilon\in\{-1,+1\},
\end{aligned}
\label{eq:TYprojectorrelations}
\end{equation}
where all site indices are understood modulo $L$. With the normalisation
\begin{equation}
    e^{(g)}_n : = \sqrt{|G|} P^{(g)}_{n} \, ,
    \label{eq:TYprojectornormalization}
\end{equation}
these identities give the coupled TL relations \eqref{eq:coupledTL1}--\eqref{eq:coupledTL3} with bicharacter $\chi^{-1}$. Reversing the site order, $e_n^{(g)}\mapsto e_{-n}^{(g)}$, replaces $\chi^{-1}$ by $\chi$. For $\mathrm{Rep}(D_8)$, the bicharacter $\chi_a$ of Sec.~\ref{subsec:Z2Z2} satisfies $\chi_a^{-1}=\chi_a$.

Therefore, the projectors furnish a representation of the periodic coupled TL algebra $\mathrm{cTL}^{\rm per}(L,G,\chi^{-1})$ defined above. Since the reflection $e^{(g)}_n\mapsto e^{(g)}_{-n}$ is an isomorphism $\mathrm{cTL}^{\rm per}(L,G,\chi^{-1})\simeq\mathrm{cTL}^{\rm per}(L,G,\chi)$, the reflected projectors furnish a representation of $\mathrm{cTL}^{\rm per}(L,G,\chi)$; for $\mathrm{Rep}(D_8)$, where $\chi_a^{-1}=\chi_a$, no reflection is needed. In either case, the bond algebra is a quotient of this algebra; we do not address here whether this representation is faithful. App.~\ref{app:TYandcTL} gives the explicit calculations for $\mathcal{M}=\mathcal{C}$ and arbitrary $\mathcal{M}$.

\subsection{\texorpdfstring{$G=\mathbb{Z}_2 \times \mathbb{Z}_2$}{G=Z2xZ2}}
\label{subsec:Z2Z2}

We focus on $G=\mathbb{Z}_2\times\mathbb{Z}_2=\{\mathbbm{1},\eta,\eta',\eta\eta'\}$, with $\eta^2=\eta'^2=(\eta\eta')^2=\mathbbm{1}$. We label its elements by pairs $g=(g_1,g_2)$ with $g_1,g_2\in\{0,1\}$,
\begin{equation}
    \mathbbm{1} = (0,0) \, , \quad \eta = (1,0) \, , \quad \eta' = (0,1) \, , \quad \eta \eta' = (1,1) \; ,
\label{eq:Glabels}
\end{equation}
and consider the nondegenerate symmetric bicharacter
\begin{equation}
    \chi_a(g,h)=(-1)^{g_1h_2+g_2h_1} \; , \qquad g,h\in G \; .
\label{eq:chia}
\end{equation}
In other words, $\chi_a(g,h)=-1$ if $g$ and $h$ are distinct and both nontrivial, and $\chi_a(g,h)=+1$ otherwise.\footnote{Up to automorphisms of $G$, the only other nondegenerate symmetric bicharacter on $\mathbb{Z}_2\times\mathbb{Z}_2$ is $\chi_b(g,h)=(-1)^{g_1h_1+g_2h_2}$, for which $\mathrm{TY}(\mathbb{Z}_2\times\mathbb{Z}_2,\chi_b,+1)\simeq\mathrm{Rep}(H_8)$~\cite{Diatlyk:2023fwf}; it plays no role in our construction.}
Since $\mathrm{Rep}(D_8)\simeq\mathrm{TY}(\mathbb{Z}_2\times\mathbb{Z}_2,\chi_a,+1)$ (Sec.~\ref{sec:RepD8}), the projectors of the $\mathrm{Rep}(D_8)$ models furnish a representation of $\mathrm{cTL}(L,G,\chi_a)$.

\section{\texorpdfstring{$\mathrm{Rep}(D_8)$ and its module categories}{Rep(D8) and its module categories}}
\label{sec:RepD8}

In this section we specialise the construction of Sec.~\ref{sec:buildingmodels} to $\mathcal{C}=\mathrm{Rep}(D_8)$. We first recall its categorical data, and then summarise the classification of its indecomposable module categories, which is the input for the lattice models of Sec.~\ref{sec:5models}. The case-by-case constructions, module actions and $F$-matrices are collected in App.~\ref{app:modulecats}.

\subsection{Categorical data}
\label{subsec:RepD8data}

We present the dihedral group of order eight as $D_8=\langle r,s \,|\, r^4=s^2=e \, , \; s r s=r^{-1}\rangle$, where $e$ denotes the identity element (not to be confused with the generators $e^{(g)}_j$ of the coupled TL algebra). Its four one-dimensional irreducible representations are labelled by $\alpha\in\{\mathbbm{1},\eta,\eta',\eta\eta'\}$, each acting on $V_\alpha=\mathbb{C}v_\alpha$. The generators act as
\begin{equation}
\begin{aligned}
    r\cdot v_{\mathbbm{1}} &= v_{\mathbbm{1}} \, , &\qquad s\cdot v_{\mathbbm{1}} &= v_{\mathbbm{1}} \, , \\
    r\cdot v_\eta &= v_\eta \, , & s\cdot v_\eta &= -v_\eta \, , \\
    r\cdot v_{\eta'} &= -v_{\eta'} \, , & s\cdot v_{\eta'} &= v_{\eta'} \, , \\
    r\cdot v_{\eta\eta'} &= -v_{\eta\eta'} \, , & s\cdot v_{\eta\eta'} &= -v_{\eta\eta'} \; .
\end{aligned}
\label{eq:D8characters}
\end{equation}
Here $\mathbbm{1}$ is the trivial representation and $\eta\eta'$ denotes the tensor product of $\eta$ and $\eta'$. There is also one two-dimensional irreducible representation $X$ on $V_X=\mathbb{C}v_0\oplus\mathbb{C}v_1$, with generator matrices in the basis $(v_0,v_1)$ given by
\begin{equation}
    X(r)=\begin{pmatrix}0&-1\\1&0\end{pmatrix} \, , \qquad X(s)=\begin{pmatrix}1&0\\0&-1\end{pmatrix} \; .
\end{equation}
These are the simple objects of $\mathrm{Rep}(D_8)$. The invertible objects form the group $G=\{\mathbbm{1},\eta,\eta',\eta\eta'\}\simeq\mathbb{Z}_2\times\mathbb{Z}_2$, and the fusion rules are
\begin{equation}
    g\otimes h = gh \, , \qquad g\otimes X = X\otimes g = X \, , \qquad X\otimes X=\mathbbm{1}\oplus\eta\oplus\eta'\oplus\eta\eta' \, , \qquad g,h\in G \; .
\label{eq:RepD8fusion}
\end{equation}
The object $X$ is the only non-invertible simple object, and has quantum dimension $2$.

We label the elements of $G$ as in \eqref{eq:Glabels}. The category $\mathrm{Rep}(D_8)$ is a Tambara--Yamagami category~\cite{Tambara1998},
\begin{equation}
    \mathrm{Rep}(D_8) \simeq \mathrm{TY}(\mathbb{Z}_2 \times \mathbb{Z}_2 , \chi_{a} , +1) \; ,
\end{equation}
where $+1$ is the Frobenius--Schur indicator of $X$ and $\chi_a$ is the bicharacter \eqref{eq:chia}. In the conventions of App.~\ref{app:TYandcTL}, the nontrivial $F$-symbols are, see \eqref{eq:TYFsymbols},
\begin{equation}
    \big( F^{gXh}_X \big)_{XX} = \big( F^{XgX}_h \big)_{XX} = \chi_a (g,h) \, , \qquad \big( F^{XXX}_X \big)_{gh} = \frac{1}{2}\, \chi_a (g,h) \, , \qquad g,h\in G \; ,
\label{eq:RepD8Fsymbols}
\end{equation}
and all other admissible $F$-symbols are equal to $1$.

Two properties of $\chi_a$ are used repeatedly below. First, $\chi_a$ is real, $\chi_a^{-1}=\chi_a$. Second, $\chi_a$ is invariant under all permutations of the three nontrivial elements $\eta,\eta',\eta\eta'$, so that
\begin{equation}
    \mathrm{Aut}(G,\chi_a)\simeq S_3 \; .
\label{eq:S3}
\end{equation}
Here $\mathrm{Aut}(G,\chi_a)$ denotes the group of automorphisms $\pi$ of $G$ satisfying $\chi_a(\pi(g),\pi(h))=\chi_a(g,h)$ for all $g,h\in G$.
By the classification of~\cite{Tambara1998}, every $\pi\in S_3$ extends to a tensor autoequivalence of $\mathrm{Rep}(D_8)$ that fixes $X$ and permutes the invertible objects. A tensor autoequivalence $F$ maps a module category $\mathcal{M}$ to the module category $F^\ast\mathcal{M}$ with the action twisted by $F$; since $F(X)=X$, the two have the same $X$-fusion graph, and their dual categories are equivalent. The resulting action of $\mathrm{Out}(\mathrm{Rep}(D_8))\simeq S_3$ on the module categories is consistent with the classification of~\cite[Sec.~3.5]{Diatlyk:2023fwf}. Here $\mathrm{Out}(\mathcal{C})$ denotes the group of tensor autoequivalences up to monoidal natural isomorphism, modulo conjugation $Y\mapsto u\otimes Y\otimes u^*$ by invertible objects $u$. Correspondingly, $e^{(g)}_n\mapsto e^{(\pi(g))}_n$ is an automorphism of the coupled TL algebra $\mathrm{cTL}(L,G,\chi_a)$, as is manifest from the relations \eqref{eq:coupledTL1}--\eqref{eq:coupledTL3}.

\subsection{Module categories and the five fusion graphs}
\label{subsec:modulesummary}

\paragraph{Classification.} By Theorem~2 of~\cite{Ostrik2003}, the indecomposable module categories over $\mathrm{Rep}(\mathsf{G})$, for a finite group $\mathsf{G}$, are classified by pairs $(H,\psi)$ up to conjugation, where $H\subset \mathsf{G}$ is a subgroup and $\psi\in H^2(H,U(1))$.\footnote{Given $g \in \mathsf{G}$ such that $g H_1 g^{-1} =H_2$, the induced map $g_* : H^2 (H_1 , U(1)) \rightarrow H^2 (H_2 , U(1))$ is
\begin{equation*}
    (g_* \cdot \widetilde{\psi}_1 ) (h_a , h_b) = \widetilde{\psi}_1 (g^{-1} h_a g , g^{-1} h_b g) \, , \quad h_a , h_b \in H_2 \; ,
\end{equation*}
where $\widetilde{\psi}_1$ is a cocycle on $H_1$ representing $\psi_1 = [\widetilde{\psi}_1]$.}

We realise $\mathcal{M}(H,\psi)$ as a category of right $A$-modules in $\mathrm{Rep}(\mathsf{G})$, as in Sec.~\ref{sec:buildingmodels}. Fix a $\psi$-projective representation $\varrho$ of $H$ on a nonzero space $W$. Tensoring it with its dual $\varrho^*$ cancels the projective phases, so $\varrho\otimes\varrho^*$ is an ordinary $H$-representation on $W\otimes W^*$.

To obtain a $\mathsf{G}$-representation, take one copy of $W\otimes W^*$ for each left coset in $\mathsf{G}/H$. Choose coset representatives $t$. An element $g\in\mathsf{G}$ sends the copy at $t$ to the copy at $t'$, acting by $(\varrho\otimes\varrho^*)(h)$, where $gt=t'h$ with $t'$ a chosen representative and $h\in H$. This construction is induction from $H$ to $\mathsf{G}$, denoted by $\mathrm{Ind}_H^{\mathsf{G}}$. We define
\begin{equation}
    A(H,\psi)=\mathrm{Ind}_H^{\mathsf{G}}(\varrho\otimes\varrho^*) \; .
\end{equation}
The identification $W\otimes W^*\cong\mathrm{End}(W)$ makes each coset copy a matrix algebra. We use matrix multiplication within each copy and set products between different copies to zero; the unit is the identity matrix in every copy. We set $\mathcal{M}(H,\psi)=\mathrm{Rep}(\mathsf{G})_{A(H,\psi)}$: its objects are $\mathsf{G}$-representations equipped with a $\mathsf{G}$-equivariant right $A(H,\psi)$-action. The category $\mathrm{Rep}(\mathsf{G})$ acts by tensoring from the left, with $A(H,\psi)$ acting on the module factor.

Keeping $\varrho$ fixed, let $\rho$ run over the irreducible $\psi$-projective representations of $H$, with representation spaces $V_\rho$. The simple objects of $\mathcal{M}(H,\psi)$ are
\begin{equation}
    M_{H,\psi,\rho}=\mathrm{Ind}_H^{\mathsf{G}}(\rho\otimes\varrho^*) \; .
\end{equation}
Here $\rho\otimes\varrho^*$ is again an ordinary $H$-representation, on $\mathrm{Hom}(W,V_\rho)$. The right $A(H,\psi)$-action is composition with $\mathrm{End}(W)$ within each coset block. Different choices of $\varrho$ give Morita-equivalent algebras. We take $\varrho$ to be the trivial representation when $\psi$ is trivial, and an irreducible $\psi$-projective representation otherwise.

For $\mathsf{G}=D_8$, Table~\ref{tab:modules} lists representative pairs $(H,\psi)$ up to conjugation and the corresponding module categories $\mathcal{M}(H,\psi)$. We write $H$ when $\psi$ is trivial and $H_*$ when $\psi$ is nontrivial.

\paragraph{The $X$-fusion graph.} We build the lattice models of Sec.~\ref{sec:buildingmodels} with the non-invertible object $X$ on every site. For a module category $\mathcal{M}$, the action of $X$ on the simple objects,
\begin{equation}
    X\rhd\mathfrak{m}=\bigoplus_{\mathfrak{n}}N_{X\mathfrak{m}}^{\mathfrak{n}}\,\mathfrak{n} \; ,
\end{equation}
is encoded in the \emph{$X$-fusion graph} $\Gamma_{\mathcal{M}}$: its vertices are the simple objects of $\mathcal{M}$, and $\mathfrak{m}$ and $\mathfrak{n}$ are joined by $N_{X\mathfrak{m}}^{\mathfrak{n}}=N_{X\mathfrak{n}}^{\mathfrak{m}}$ edges (the matrix $N_X$ is symmetric because $X$ is self-dual). The graph $\Gamma_{\mathcal{M}}$ is the adjacency diagram of the lattice model: by \eqref{globalhilbertspace}, the basis states of the periodic chain of length $L$ are the closed paths of length $L$ on $\Gamma_{\mathcal{M}}$, so that
\begin{equation}
    \dim\mathcal{H}=\mathrm{Tr}\left(N_X^L\right) \; .
\label{eq:dimH}
\end{equation}

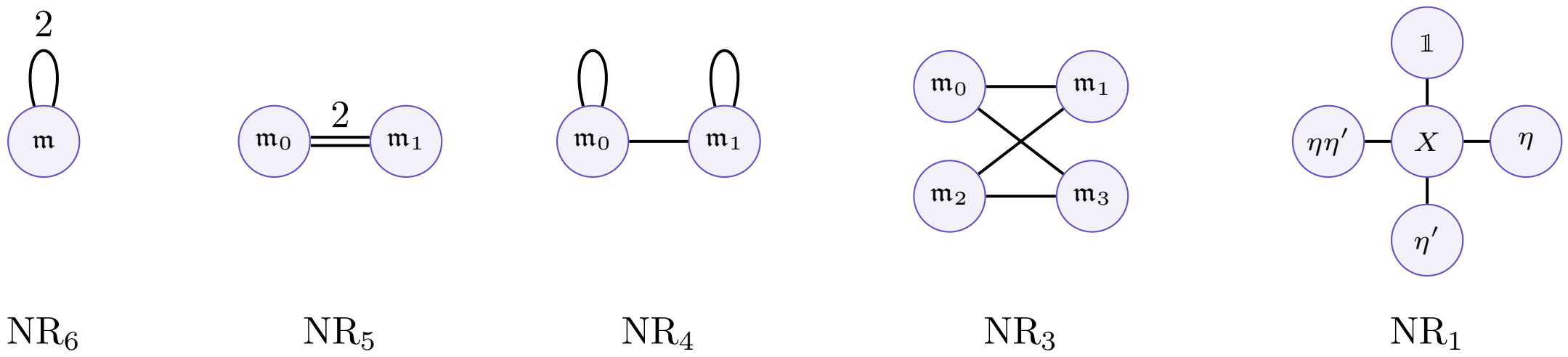
\begin{figure}[H]
\centering
\begin{tikzpicture}[
  gvertex/.style={circle,draw=modulepurple,fill=modulepurple!8,
                  minimum size=6.5mm,inner sep=0pt,font=\scriptsize},
  gedge/.style={draw=black,line width=.75pt},
  every loop/.style={min distance=7mm}
]
  \begin{scope}[xshift=0cm]
    \node[gvertex] (a) at (0,0) {$\mathfrak{m}$};
    \draw[gedge] (a) edge[loop above] node[above] {$2$} (a);
    \node at (0,-1.75) {$\mathrm{NR}_6$};
  \end{scope}

  \begin{scope}[xshift=2.7cm]
    \node[gvertex] (a) at (-.6,0) {$\mathfrak{m}_0$};
    \node[gvertex] (b) at (.6,0) {$\mathfrak{m}_1$};
    \draw[gedge,double distance=1.4pt] (a)--node[above] {$2$}(b);
    \node at (0,-1.75) {$\mathrm{NR}_5$};
  \end{scope}

  \begin{scope}[xshift=5.6cm]
    \node[gvertex] (a) at (-.6,0) {$\mathfrak{m}_0$};
    \node[gvertex] (b) at (.6,0) {$\mathfrak{m}_1$};
    \draw[gedge] (a)--(b);
    \draw[gedge] (a) edge[loop above] (a);
    \draw[gedge] (b) edge[loop above] (b);
    \node at (0,-1.75) {$\mathrm{NR}_4$};
  \end{scope}

  \begin{scope}[xshift=8.9cm]
    \node[gvertex] (a1) at (-.65,.5) {$\mathfrak{m}_0$};
    \node[gvertex] (a2) at (-.65,-.5) {$\mathfrak{m}_2$};
    \node[gvertex] (b1) at (.65,.5) {$\mathfrak{m}_1$};
    \node[gvertex] (b2) at (.65,-.5) {$\mathfrak{m}_3$};
    \foreach \u in {a1,a2}{\foreach \v in {b1,b2}{\draw[gedge](\u)--(\v);}}
    \node at (0,-1.75) {$\mathrm{NR}_3$};
  \end{scope}

  \begin{scope}[xshift=12.6cm]
    \node[gvertex] (c) at (0,0) {$X$};
    \node[gvertex] (n) at (0,.9) {$\mathbbm{1}$};
    \node[gvertex] (s) at (0,-.9) {$\eta'$};
    \node[gvertex] (e) at (.9,0) {$\eta$};
    \node[gvertex] (w) at (-.9,0) {$\eta\eta'$};
    \foreach \u in {n,s,e,w}{\draw[gedge](c)--(\u);}
    \node at (0,-1.75) {$\mathrm{NR}_1$};
  \end{scope}
\end{tikzpicture}
\caption{The five $X$-fusion graphs of the module categories of $\mathrm{Rep}(D_8)$. The vertices are the simple objects of $\mathcal{M}$, labelled as in \eqref{eq:dictionary}, and the edges encode the action \eqref{eq:Xaction} of $X$; the $\mathrm{NR}_5$ edge and the $\mathrm{NR}_6$ loop have multiplicity two. The module categories realising each graph are listed in Table~\ref{tab:modules}. The three loopless graphs $\mathrm{NR}_5$, $\mathrm{NR}_3$, $\mathrm{NR}_1$ are bipartite, which forces the periodic Hilbert space to vanish for odd $L$.}
\label{fig:five-V-graphs}
\end{figure}

The pairs in Table~\ref{tab:modules} give five distinct $X$-fusion graphs, denoted by $\mathrm{NR}_1$, $\mathrm{NR}_3$, $\mathrm{NR}_4$, $\mathrm{NR}_5$ and $\mathrm{NR}_6$ following~\cite{Diatlyk:2023fwf}, and drawn in Fig.~\ref{fig:five-V-graphs}.\footnote{The action of $\mathcal{C}$ on the simple objects of $\mathcal{M}$ is a non-negative integer matrix representation (NIM-rep) of the fusion ring of $\mathcal{C}$. Up to the automorphisms \eqref{eq:S3}, the fusion ring of $\mathrm{Rep}(D_8)$ has one further indecomposable NIM-rep, of rank four, in which the two halves of the bipartite graph $\mathrm{NR}_3$ have different stabilisers in $G$. It is not realised by any module category of $\mathrm{Rep}(D_8)$, and does not appear below; it is realised for $\mathrm{Rep}(H_8)\simeq\mathrm{TY}(\mathbb{Z}_2\times\mathbb{Z}_2,\chi_b,+1)$, which has the same fusion ring~\cite{Diatlyk:2023fwf}.}

In Table~\ref{tab:modules}, the representation $\rho$ in $M_{H,\psi,\rho}$ is replaced by its label $k$, $\sigma$ or $(\sigma_1,\sigma_2)$, as specified in App.~\ref{app:tencases}. We omit $\psi$ when it is trivial and the representation label when there is only one simple object. For $(H,\psi)=(D_8,1)$, $A=\mathbbm{1}$ and $M_{D_8,\rho}=\rho$.

We write $K_{\mathcal{M}}\subset G$ for the subgroup of invertible objects that fix every simple object of $\mathcal{M}$. For $\mathrm{NR}_3$ and $\mathrm{NR}_4$, $g_{\mathcal{M}}$ is the unique nonidentity element of $K_{\mathcal{M}}$. For $\mathrm{NR}_5$ and $\mathrm{NR}_6$, where every site carries a two-dimensional multiplicity space, $g_{\mathcal{M}}$ is the fusion channel for which $P_j^{(g_{\mathcal{M}})}$ projects onto the antisymmetric combination of the multiplicity labels of sites $j$ and $j+1$; this definition does not depend on the choice of basis of the multiplicity space. No $g_{\mathcal{M}}$ is assigned for $\mathrm{NR}_1$.

\begin{table}[H]
\centering
\renewcommand{\arraystretch}{1.35}
\begin{tabular}{||c|c|c|c|c|c|c||}
    \hline
    $(H,\psi)$ & Simple objects of $\mathcal{M}$ & Rank & $K_{\mathcal{M}}$ & $g_{\mathcal{M}}$ & Graph & $\mathcal{C}^{\ast}_{\mathcal{M}}$  \\
    \hline \hline
    $D_8$ & $\mathbbm{1},\eta,\eta',\eta\eta',X$ & $5$ & $\{\mathbbm{1}\}$ & -- & $\mathrm{NR}_1$ & $\mathrm{Rep}(D_8)$  \\
    \hline
    $\langle r \rangle$ & $M_{\langle r \rangle , k}$, $k\in\mathbb{Z}_4$ & $4$ & $\{\mathbbm{1},\eta\}$ & $\eta$ & $\mathrm{NR}_3$ & $\mathrm{Vec}_{D_8}$  \\
    $\langle r^2 , s \rangle$ & $M_{\langle r^2 , s \rangle , (\sigma_1,\sigma_2)}$, $\sigma_{1,2}\in\mathbb{Z}_2$ & $4$ & $\{\mathbbm{1},\eta'\}$ & $\eta'$ & $\mathrm{NR}_3$ & $\mathrm{Vec}_{D_8}$  \\
    $\langle r^2 , r s \rangle$ & $M_{\langle r^2 , r s \rangle , (\sigma_1,\sigma_2)}$, $\sigma_{1,2}\in\mathbb{Z}_2$ & $4$ & $\{\mathbbm{1},\eta\eta'\}$ & $\eta\eta'$ & $\mathrm{NR}_3$ & $\mathrm{Vec}_{D_8}$  \\
    \hline
    $D_{8,*}$ & $M_{D_8 , \psi , \sigma}$, $\sigma\in\mathbb{Z}_2$ & $2$ & $\{\mathbbm{1},\eta\}$ & $\eta$ & $\mathrm{NR}_4$ & $\mathrm{Rep}(D_8)$ \\
    $\langle s \rangle$ & $M_{\langle s \rangle , \sigma}$, $\sigma\in\mathbb{Z}_2$ & $2$ & $\{\mathbbm{1},\eta'\}$ & $\eta'$ & $\mathrm{NR}_4$ & $\mathrm{Rep}(D_8)$  \\
    $\langle r s \rangle$ & $M_{\langle r s \rangle , \sigma}$, $\sigma\in\mathbb{Z}_2$ & $2$ & $\{\mathbbm{1},\eta\eta'\}$ & $\eta\eta'$ & $\mathrm{NR}_4$ & $\mathrm{Rep}(D_8)$  \\
    \hline
    $\langle r^2 \rangle$ & $M_{\langle r^2 \rangle , \sigma}$, $\sigma\in\mathbb{Z}_2$ & $2$ & $G$ & $\eta$ & $\mathrm{NR}_5$ & $\mathrm{Vec}_{\mathbb{Z}_2^3}^{\omega}$  \\
    \hline
    $\{e\}$ & $M_{\{e\}}$ & $1$ & $G$ & $\eta$ & $\mathrm{NR}_6$ & $\mathrm{Vec}_{D_8}$ \\
    $\langle r^2 , s \rangle_*$ & $M_{\langle r^2 , s \rangle , \psi}$ & $1$ & $G$ & $\eta\eta'$ & $\mathrm{NR}_6$ & $\mathrm{Vec}_{D_8}$  \\
    $\langle r^2 , r s \rangle_*$ & $M_{\langle r^2 , r s \rangle , \psi}$ & $1$ & $G$ & $\eta'$ & $\mathrm{NR}_6$ & $\mathrm{Vec}_{D_8}$  \\
    \hline
\end{tabular}
\caption{Representative pairs $(H,\psi)$ and the corresponding module data. The eleven rows are grouped by the five distinct $X$-fusion graphs in Fig.~\ref{fig:five-V-graphs}. The rank is the number of simple objects, and $\mathcal{C}^{\ast}_{\mathcal{M}}$ is the dual category~\cite{Diatlyk:2023fwf}, with $\omega$ a nontrivial 3-cocycle. The explicit data can be found in App.~\ref{app:tencases}.}
\label{tab:modules}
\end{table}

\paragraph{Summary of results.} The explicit data in App.~\ref{app:modulecats} give the following results.
\begin{enumerate}
\item \emph{Uniform labels.} Within a class, we use the same labels $\mathfrak{m}$ for the vertices of the graph, i.e.~for the simple objects of $\mathcal{M}$; these are the labels of Fig.~\ref{fig:five-V-graphs} and of Sec.~\ref{sec:5models}. In terms of the simple objects $M_{H,\cdots}$ constructed in App.~\ref{app:modulecats}, they are
\begin{equation}
\begin{aligned}
    \mathrm{NR}_6 : & \quad \mathfrak{m} = M_{\{e\}} \, , \; M_{\langle r^2 , s \rangle , \psi} \, , \; M_{\langle r^2 , r s \rangle , \psi} \; ; \\
    \mathrm{NR}_5 : & \quad \mathfrak{m}_\sigma = M_{\langle r^2 \rangle , \sigma} \, , \quad \sigma\in\mathbb{Z}_2 \; ; \\
    \mathrm{NR}_4 : & \quad \mathfrak{m}_\sigma = M_{D_8 , \psi , \sigma} \, , \; M_{\langle s \rangle , \sigma} \, , \; M_{\langle r s \rangle , \sigma} \, , \quad \sigma\in\mathbb{Z}_2 \; ; \\
    \mathrm{NR}_3 : & \quad \mathfrak{m}_k = M_{\langle r \rangle , k} \, , \quad \mathfrak{m}_{\sigma_1+2\sigma_2} = M_{\langle r^2 , s \rangle , (\sigma_1,\sigma_2)} \, , \; M_{\langle r^2 , r s \rangle , (\sigma_1,\sigma_2)} \, , \quad k\in\mathbb{Z}_4 \; ; \\
    \mathrm{NR}_1 : & \quad \mathfrak{m} \in\{ \mathbbm{1} , \eta , \eta' , \eta\eta' , X \} \; .
\end{aligned}
\label{eq:dictionary}
\end{equation}
With these labels, the action of $X$ reads
\begin{equation}
\begin{aligned}
    \mathrm{NR}_6 : & \quad X\rhd\mathfrak{m} = 2\,\mathfrak{m} \; ; \\
    \mathrm{NR}_5 : & \quad X\rhd\mathfrak{m}_\sigma = 2\,\mathfrak{m}_{\sigma+1} \; ; \\
    \mathrm{NR}_4 : & \quad X\rhd\mathfrak{m}_\sigma = \mathfrak{m}_{0}\oplus\mathfrak{m}_{1} \; ; \\
    \mathrm{NR}_3 : & \quad X\rhd\mathfrak{m}_k = \mathfrak{m}_{k+1}\oplus\mathfrak{m}_{k-1} \; ; \\
    \mathrm{NR}_1 : & \quad X\rhd g = X \, , \quad X\rhd X = \mathbbm{1}\oplus\eta\oplus\eta'\oplus\eta\eta' \; .
\end{aligned}
\label{eq:Xaction}
\end{equation}

\item \emph{Action of the invertible objects.} For $\mathrm{NR}_5$ and $\mathrm{NR}_6$, $K_{\mathcal{M}}=G$. For $\mathrm{NR}_3$ and $\mathrm{NR}_4$, the two elements $g\notin K_{\mathcal{M}}$ act as
\begin{equation}
    \mathrm{NR}_4 : \quad g\rhd\mathfrak{m}_\sigma=\mathfrak{m}_{\sigma+1} \; ; \qquad \mathrm{NR}_3 : \quad g\rhd\mathfrak{m}_k=\mathfrak{m}_{k+2} \; .
\end{equation}
Within each of the classes $\mathrm{NR}_3$ and $\mathrm{NR}_4$, the three module categories are distinguished by $g_{\mathcal{M}}\in\{\eta,\eta',\eta\eta'\}$; for those with $H\neq D_8$, it is the unique nontrivial character \eqref{eq:D8characters} whose restriction to $H$ is trivial. The three module categories of $\mathrm{NR}_6$ are again distinguished by $g_{\mathcal{M}}$, see Table~\ref{tab:modules}.

\item \emph{$F$-symbols and projectors.} For each module category, the module $F$-matrices ${^\rhd F}_{XX\mathfrak{m}}^{\mathfrak{n}}$, which determine the projectors $P_j^{(g)}$, $g\in G$, through \eqref{eq:projectormatrixelements}, are listed in App.~\ref{app:modulecats}. They are unitary, and all their nonvanishing entries have modulus $\frac{1}{\sqrt2}$ (for $\mathcal{M}\neq\mathcal{C}$) or $\frac12$ and $1$ (for $\mathcal{M}=\mathcal{C}$). In agreement with the general result of Sec.~\ref{sec:buildingmodels} and App.~\ref{app:TYandcTL}, the operators $e_j^{(g)}=2P_j^{(g)}$ satisfy the relations of $\mathrm{cTL}(L,\mathbb{Z}_2\times\mathbb{Z}_2,\chi_a)$ for each of the eleven module categories; we have also checked this directly from the explicit $F$-matrices. The resulting operators are given in closed form in Sec.~\ref{sec:5models}.

\item \emph{Triality.} The automorphism group \eqref{eq:S3} permutes the three module categories within each of the classes $\mathrm{NR}_3$, $\mathrm{NR}_4$ and $\mathrm{NR}_6$, and fixes $D_8$ and $\langle r^2\rangle$. On the lattice, this takes the following form. Let $\mathcal{M}$ and $\mathcal{M}'$ belong to the same class, and let $\pi\in S_3$ be such that $\pi(g_{\mathcal{M}})=g_{\mathcal{M}'}$. Then there is a unitary map $U:\mathcal{H}_{\mathcal{M}}\to\mathcal{H}_{\mathcal{M}'}$ such that
\begin{equation}
    U\,P_j^{(g)}\big|_{\mathcal{M}}\,U^{-1}=P_j^{(\pi(g))}\big|_{\mathcal{M}'} \qquad \text{for all } j \text{ and } g\in G \; .
\label{eq:triality}
\end{equation}
For $\mathrm{NR}_3$ and $\mathrm{NR}_4$, $U$ is the identification \eqref{eq:dictionary} of the basis states, up to diagonal signs, possibly composed with a controlled-$Z$ entangler of neighboring links; its explicit form is given in Sec.~\ref{subsec:NR4}. For $\mathrm{NR}_6$, it is a product of on-site unitaries acting on the multiplicity spaces. Consequently, the lattice models built from the module categories of one class coincide up to a permutation of the three nontrivial fusion channels, and it is enough to study one representative per class.
\end{enumerate}

\section{Elliptic Baxterisation of the coupled Temperley--Lieb algebra}
\label{sec:baxterization}

In this section we Baxterise the coupled TL algebra $\mathrm{cTL}(L,\mathbb{Z}_2 \times \mathbb{Z}_2, \chi_a)$: we construct an element $\check{R}_j(u)$ of the algebra, depending on a spectral parameter $u$, that satisfies the Yang--Baxter equation. Throughout this section $G=\mathbb{Z}_2\times\mathbb{Z}_2$, with elements labelled as in \eqref{eq:Glabels}.

\subsection{Ansatz and elliptic solutions}
\label{subsec:ellipticsolution}

We make the following ansatz in terms of the four local generators,
\begin{equation}
    \check{R}_j (u) = \sum_{g \in G} f_g(u) \, e^{(g)}_j \; ,
\label{eq:Rcheck-ansatz}
\end{equation}
and require the Yang--Baxter equation,
\begin{equation}
    \check{R}_j (u-v) \check{R}_{j+1} (u) \check{R}_j (v) = \check{R}_{j+1} (v) \check{R}_j (u) \check{R}_{j+1} (u-v) \; .
\label{eq:YBE}
\end{equation}
Since $\chi_a^{-1}=\chi_a$ and $g^{-1}=g$ for all $g\in G$, the coupled TL relations \eqref{eq:coupledTL2} give
\begin{equation}
    e^{(g)}_j e^{(h)}_{j+1} e^{(k)}_j = \frac12\sum_{l\in G}\chi_a(hl,gk)\, e^{(g)}_j e^{(l)}_{j+1} \; , \qquad
    e^{(g)}_{j+1} e^{(h)}_{j} e^{(k)}_{j+1} = \frac12\sum_{l\in G}\chi_a(hl,gk)\, e^{(l)}_j e^{(k)}_{j+1} \; ,
\end{equation}
so that both sides of \eqref{eq:YBE} become linear combinations of the sixteen products $e^{(g)}_j e^{(g')}_{j+1}$. Comparing the coefficients, we find that \eqref{eq:YBE} holds if
\begin{equation}
    f_g (u-v) \sum_{h,k\in G} \chi_a (h g', g k) f_h (u) f_k (v) = f_{g'} (u-v) \sum_{h,k\in G} \chi_a (h g, g' k) f_h (u) f_k (v) \; , \qquad g,g'\in G \; .
\label{eq:functionalYBE}
\end{equation}
These conditions are also necessary whenever the products $e^{(g)}_j e^{(g')}_{j+1}$ are linearly independent, as is the case, for instance, in the XYZ and Ashkin--Teller representations of Sec.~\ref{sec:5models}. The relations \eqref{eq:functionalYBE} are trivial for $g=g'$ and antisymmetric under $g\leftrightarrow g'$, so that six of them are independent.

It is convenient to define
\begin{equation}
    a(u) = f_{(0,0)} + f_{(1,0)} \, , \quad b(u) = f_{(0,1)} - f_{(1,1)} \, , \quad c(u) = f_{(0,1)} + f_{(1,1)} \, , \quad d(u) = f_{(0,0)} - f_{(1,0)} \; .
\label{eq:abcd}
\end{equation}
In terms of these functions, the six independent relations in \eqref{eq:functionalYBE} are equivalent to
\begin{equation}
\begin{aligned}
	& a(u) \big( c(u-v) c(v) -d (u-v) d(v) \big) = c(u) \big( a(u-v) a(v) -b(u-v) b (v) \big) \, ,\\
	& c(v) \big(a(u-v) b(u) -a(u) b(u-v) \big) = b(v) \big(c(u-v) c(u) - d(u-v) d(u) \big)\, ,\\
	& c(u-v) \big(a(v) b(u) -a(u) b(v) \big) = b(u-v) \big(c(v) c(u) - d(v) d(u) \big)\, ,\\
	& d(u-v) \big(a(u) a(v) -b(u) b(v) \big) = a(u-v) \big(c(v) d(u) - c(u) d(v) \big)\, ,\\
	& d(v) \big(a(u) a(u-v) -b(u) b(u-v) \big) = a(v) \big(c(u-v) d(u) - c(u) d(u-v) \big)\, ,\\
	& d(u) \big(a(u-v) b(v) -a(v) b(u-v) \big) = b(u) \big(c(u-v) d(v) - c(v) d(u-v) \big)\, .
\end{aligned}
\label{eq:8vertexrelations}
\end{equation}

The relations \eqref{eq:8vertexrelations} are precisely the functional equations solved by Baxter for the Boltzmann weights of the eight-vertex model~\cite{Baxter1972a, Baxter1982}. Their solution is parametrized by Jacobi theta-functions (see App.~\ref{app:theta} for the conventions), and depends on the crossing parameter $\mu \in\mathbb{C}$ and on the modular parameter $\tau$ (or equivalently the elliptic nome $q= e^{\mathrm{i} \pi \tau}$). 
This leads to the main result of this section, the elliptic Baxterisation of the coupled TL algebra. We define the following functions
\begin{equation}
\begin{split}
    a(u) = \frac{\theta_4 (\mu| 2\tau) \theta_1 (u+\mu| 2\tau)}{\theta_1 (\mu| 2\tau) \theta_4 (u+\mu| 2\tau)} \, , \quad
    b(u) = \frac{\theta_4 (\mu| 2\tau) \theta_1 (u| 2\tau)}{\theta_1 (\mu| 2\tau) \theta_4 (u| 2\tau)} \, , \quad
    c(u) = 1 \, , \quad
    d(u) = \frac{\theta_1 (u| 2\tau) \theta_1 (u+\mu| 2\tau)}{\theta_4 (u| 2\tau) \theta_4 (u+\mu| 2\tau)} \; ,
\end{split}
\label{eq:ellipticweights}
\end{equation}
and through \eqref{eq:abcd} we define $f_g (u)$ as
\begin{equation}
    f_{\mathbbm{1}}=\frac{a+d}{2} \, , \quad f_{\eta}=\frac{a-d}{2} \, , \quad f_{\eta'}=\frac{c+b}{2} \, , \quad f_{\eta\eta'}=\frac{c-b}{2} \; .
\label{eq:fweights}
\end{equation}
Then $\check{R}_j(u)=\sum_{g}f_g(u)\,e_j^{(g)}$ in \eqref{eq:Rcheck-ansatz} satisfies the Yang--Baxter equation \eqref{eq:YBE} for all $j$ in $\mathrm{cTL}(L,G,\chi_a)$ and in $\mathrm{cTL}^{\rm per}(L,G,\chi_a)$, with $G=\mathbb{Z}_2\times\mathbb{Z}_2$, and hence in every representation of these algebras. Moreover,
\begin{equation}
    \check{R}_j (0) = 1 \; .
\label{eq:regularity}
\end{equation}

Here we assume $\theta_1(\mu|2\tau)\,\theta_4(\mu|2\tau)\neq0$, so that the weights \eqref{eq:ellipticweights} are well defined at $u=0$.

To prove this, consider the representation of $\mathrm{cTL}(3,G,\chi_a)$ on $(\mathbb{C}^2)^{\otimes 3}$ given by $e^{(g)}_j=2\,|\Psi_g\rangle\langle\Psi_g|_{j,j+1}$, $j=1,2$, with the Bell states
\begin{equation}
    |\Psi_{\mathbbm{1}}\rangle=\tfrac{1}{\sqrt2}(|00\rangle+|11\rangle) \, , \quad
    |\Psi_{\eta}\rangle=\tfrac{1}{\sqrt2}(|00\rangle-|11\rangle) \, , \quad
    |\Psi_{\eta'}\rangle=\tfrac{1}{\sqrt2}(|01\rangle+|10\rangle) \, , \quad
    |\Psi_{\eta\eta'}\rangle=\tfrac{1}{\sqrt2}(|01\rangle-|10\rangle) \; .
\label{eq:Bellrep}
\end{equation}
Up to the automorphism $\pi\in\mathrm{Aut}(G,\chi_a)$ of \eqref{eq:S3} with $\pi(\eta)=\eta'$, $\pi(\eta')=\eta\eta'$, $\pi(\eta\eta')=\eta$, this is the representation \eqref{eq:NR6-P-e} of Sec.~\ref{subsec:NR6}, and hence satisfies the relations of $\mathrm{cTL}(3,G,\chi_a)$. In it, the sixteen products $e^{(g)}_1e^{(g')}_2$ are linearly independent, so that \eqref{eq:YBE} is equivalent to \eqref{eq:functionalYBE}, and
\begin{equation}
    \check{R}_j(u)=\sum_{g}f_g(u)\,e^{(g)}_j=
    \begin{bmatrix}
        a(u) & 0 & 0 & d(u) \\
        0 & c(u) & b(u) & 0 \\
        0 & b(u) & c(u) & 0 \\
        d(u) & 0 & 0 & a(u)
    \end{bmatrix}_{j,j+1}
\end{equation}
in the basis $|00\rangle,|01\rangle,|10\rangle,|11\rangle$, i.e.~$\check{R}=PR$ with $P$ the permutation and $R$ the eight-vertex $R$-matrix with weights $a,b,c,d$. Writing $\theta_1(u|2\tau)/\theta_4(u|2\tau)=\kappa^{1/2}\,\mathrm{sn}(2Ku/\pi,\kappa)$, with $\kappa=\theta_2(0|2\tau)^2/\theta_3(0|2\tau)^2$ and $K=\frac{\pi}{2}\theta_3(0|2\tau)^2$, the weights \eqref{eq:ellipticweights} become
\begin{equation}
    a:b:c:d=\mathrm{sn}(\tilde u+\tilde\mu):\mathrm{sn}(\tilde u):\mathrm{sn}(\tilde\mu):\kappa\,\mathrm{sn}(\tilde\mu)\,\mathrm{sn}(\tilde u)\,\mathrm{sn}(\tilde u+\tilde\mu) \, , \qquad \tilde u=\tfrac{2K}{\pi}u \, , \quad \tilde\mu=\tfrac{2K}{\pi}\mu \; ,
\end{equation}
which is Baxter's elliptic parametrisation of the eight-vertex weights solving the Yang--Baxter equation~\cite{Baxter1972a, Baxter1982}. Hence \eqref{eq:YBE} holds in this representation, so that \eqref{eq:functionalYBE}, equivalently \eqref{eq:8vertexrelations}, holds, and therefore \eqref{eq:YBE} holds in $\mathrm{cTL}(L,G,\chi_a)$ for any $L$. Since the derivation of \eqref{eq:functionalYBE} only uses the relations among the generators at the sites $j$ and $j+1$, the same holds for all $j\in\mathbb{Z}_L$ in $\mathrm{cTL}^{\rm per}(L,G,\chi_a)$. We have also verified \eqref{eq:8vertexrelations} for \eqref{eq:ellipticweights} numerically for generic $u$, $v$, $\mu$ and $\tau$. Finally, $a(0)=c(0)=1$ and $b(0)=d(0)=0$ give $f_g(0)=\frac12$ for all $g$, and \eqref{eq:regularity} follows from the first relation in \eqref{eq:coupledTL1}.

We emphasise that this result only uses the relations of the coupled TL algebra. It therefore applies at once to all the lattice models of Sec.~\ref{sec:buildingmodels} built from $\mathrm{Rep}(D_8)$, for any choice of module category.

\subsection{The integrable Hamiltonian}

The $\check{R}$-matrix takes a simple form in terms of the Fourier-transformed generators
\begin{equation}
    \varepsilon^{(k)}_j := \frac12\sum_{g\in G}\chi_a(g,k)\,e^{(g)}_j \, , \qquad e^{(g)}_j = \frac12\sum_{k\in G}\chi_a(g,k)\,\varepsilon^{(k)}_j \, , \qquad k\in G \; .
\label{eq:epsilon}
\end{equation}
The relations \eqref{eq:coupledTL1} are equivalent to
\begin{equation}
    \varepsilon^{(\mathbbm{1})}_j=1 \, , \qquad \varepsilon^{(k)}_j\,\varepsilon^{(k')}_j=\varepsilon^{(kk')}_j \; ,
\label{eq:epsilongroup}
\end{equation}
so that, for each $j$, the operators $\varepsilon^{(k)}_j$ are commuting involutions that form a representation of $\mathbb{Z}_2\times\mathbb{Z}_2$. Moreover, the relation \eqref{eq:coupledTL2} is equivalent to the twisted commutation relation
\begin{equation}
    \varepsilon^{(k)}_j\,\varepsilon^{(k')}_{j\pm1}=\chi_a(k,k')\,\varepsilon^{(k')}_{j\pm1}\,\varepsilon^{(k)}_j \; , \qquad k,k'\in G \; ,
\label{eq:twistedcomm}
\end{equation}
while generators at distance two or more commute. Hence $\mathrm{cTL}(L,G,\chi_a)$ is the twisted group algebra of $\mathbb{Z}_2^{2(L-1)}$ generated by the involutions $\varepsilon^{(\eta)}_j,\varepsilon^{(\eta')}_j$ subject to \eqref{eq:twistedcomm}, a Pauli-type algebra of dimension $4^{L-1}$, closely related to the extraspecial 2-groups studied in~\cite{Rowell:2010}. From this point of view, the elliptic Baxterisation of Sec.~\ref{subsec:ellipticsolution} transports Baxter's solution to this algebra; the content of our construction is that this algebra is realised, uniformly in $\mathcal{M}$, by the fusion-channel projectors of $\mathrm{Rep}(D_8)$, so that the resulting $\check{R}$-matrix commutes with the symmetry operators of $\mathcal{C}^{\ast}_{\mathcal{M}}$. Using \eqref{eq:abcd}, we obtain
\begin{equation}
    \check{R}_j(u)=\frac12\Big[\big(a(u)+c(u)\big)+\big(a(u)-c(u)\big)\,\varepsilon^{(\eta)}_j+\big(d(u)+b(u)\big)\,\varepsilon^{(\eta')}_j+\big(d(u)-b(u)\big)\,\varepsilon^{(\eta\eta')}_j\Big] \; .
\label{eq:Rcheck-epsilon}
\end{equation}

Thanks to \eqref{eq:regularity}, a local integrable Hamiltonian is obtained in the standard way from the logarithmic derivative of the transfer matrix built from $\check{R}_j(u)$,
\begin{equation}
    H_{\rm int} = \frac{1}{\mathsf{C}} \sum_{j=1}^L \check{R}_{j}^{\prime} (0) = \sum_{j=1}^L \left( \frac{ r_4 -r_3+2r_2 }{2} \, e^{(\mathbbm{1})}_j + \frac{ r_3 -r_4+2r_2 }{2} \, e^{(\eta)}_j  +\frac{r_4+r_3}{2} \, \big(e^{(\eta')}_j - e^{(\eta \eta')}_j \big) \right) \; ,
\label{eq:Hint}
\end{equation}
where the constants are
\begin{equation}
    r_i = \frac{\theta_i (\mu | \tau)}{\theta_i (0 | \tau)} \, , \quad i=2,3,4 \, , \qquad \mathsf{C} = \frac{\theta_2 (0 | \tau) \theta_3 (0 | \tau) \theta_4 (0 | \tau)}{2\theta_1 (\mu | \tau)} \; .
\label{eq:rconstants}
\end{equation}
Note that the weights \eqref{eq:ellipticweights} involve theta-functions of modular parameter $2\tau$, whereas the couplings \eqref{eq:rconstants} are naturally expressed with the modular parameter $\tau$. The weights are well defined for generic $\mu \in\mathbb{C}$ and generic $u$; for $\tau\in\mathrm{i}\mathbb{R}_{>0}$ and $\mu\in\mathbb{R}$, the couplings $r_\alpha$ and $\mathsf{C}$ are real and $H_{\rm int}$ is Hermitian. To derive \eqref{eq:Hint}, note that $\check{R}'_j(0)=\sum_g f'_g(0)e^{(g)}_j$ with $f'_{(0,0)}\pm f'_{(1,0)}$ given by $a'(0)$ and $d'(0)$, and $f'_{(0,1)}\pm f'_{(1,1)}$ given by $c'(0)=0$ and $b'(0)$. From \eqref{eq:ellipticweights},
\begin{equation}
    a'(0)=\frac{d}{du}\log\frac{\theta_1(u|2\tau)}{\theta_4(u|2\tau)}\bigg|_{u=\mu} \, , \quad
    b'(0)=\frac{\theta_1'(0|2\tau)\,\theta_4(\mu|2\tau)}{\theta_4(0|2\tau)\,\theta_1(\mu|2\tau)} \, , \quad
    d'(0)=\frac{\theta_1'(0|2\tau)\,\theta_1(\mu|2\tau)}{\theta_4(0|2\tau)\,\theta_4(\mu|2\tau)} \; .
\end{equation}
These are converted to theta-functions with modular parameter $\tau$ by the Landen-type identities
\begin{equation}
    \frac{\theta_1(u|2\tau)^2}{\theta_4(u|2\tau)^2}
    = \frac{\theta_3(0|\tau)\theta_4(u|\tau)-\theta_4(0|\tau)\theta_3(u|\tau)}{\theta_3(0|\tau)\theta_4(u|\tau)+\theta_4(0|\tau)\theta_3(u|\tau)} \, , \qquad
    \frac{\theta_1'(0|2\tau)}{\theta_4(0|2\tau)} = \frac{\theta_2(0|\tau)^2}{2} \; ,
\label{eq:Landen}
\end{equation}
together with the Jacobi identity \eqref{eq:Jacobiidentity}. One finds $a'(0)=2\mathsf{C}\,r_2$, $b'(0)=\mathsf{C}(r_4+r_3)$ and $d'(0)=\mathsf{C}(r_4-r_3)$, which gives \eqref{eq:Hint}.

In terms of the generators \eqref{eq:epsilon}, the Hamiltonian reads
\begin{equation}
    H_{\rm int} = \sum_{j=1}^L \Big( r_2 + r_2\,\varepsilon^{(\eta)}_j + r_4\,\varepsilon^{(\eta')}_j - r_3\,\varepsilon^{(\eta\eta')}_j \Big) = \sum_{j=1}^L\sum_{k\in G}J_k\,\varepsilon^{(k)}_j \, , \qquad \big(J_{\mathbbm{1}},J_{\eta},J_{\eta'},J_{\eta\eta'}\big)=\big(r_2,r_2,r_4,-r_3\big) \; .
\label{eq:Hint-epsilon}
\end{equation}
\paragraph{Parameter regimes and trigonometric limit.} For $\tau\in\mathrm{i}\mathbb{R}_{>0}$, so that the nome $q=e^{\mathrm{i}\pi\tau}$ lies in $(0,1)$, and $0<\mu<\pi$, the weights \eqref{eq:ellipticweights} are positive for $0<u<\pi-\mu$, which is analogous to the principal regime of the eight-vertex model~\cite{Baxter1982}. The couplings \eqref{eq:rconstants} then satisfy
\begin{equation}
    |r_2|\leq r_3\leq 1\leq r_4 \; .
\label{eq:rordering}
\end{equation}
In the trigonometric limit $q\to0$, i.e.~$\tau\to\mathrm{i}\infty$, we have $\theta_1(u|2\tau)/\theta_4(u|2\tau)\simeq 2q^{1/2}\sin u$, so that
\begin{equation}
    a(u)\to\frac{\sin(u+\mu)}{\sin\mu} \, , \qquad b(u)\to\frac{\sin u}{\sin\mu} \, , \qquad c(u)=1 \, , \qquad d(u)\to0 \; ,
\end{equation}
which are the weights of the six-vertex model, while $r_2\to\cos\mu$ and $r_3,r_4\to1$. 

For instance, after the rotation by $\pi$ about the $z$-axis of every other spin ($L$ even), the XYZ chain \eqref{eq:HXYZ} of Sec.~\ref{subsec:NR6} becomes $\sum_j\big(r_3\,\psigma^x_j\psigma^x_{j+1}+r_2\,\psigma^y_j\psigma^y_{j+1}+r_4\,\psigma^z_j\psigma^z_{j+1}+r_2\big)$. For $0<q<1$, by \eqref{eq:rordering}, it is an anisotropic antiferromagnet in the massive regime of the XYZ chain~\cite{Baxter1982}, while for $q\to0$ it reduces to the XXZ chain with anisotropy parameter $\Delta=\cos\mu$ along the $y$-axis, which is critical for real $\mu$. Since the five models of Sec.~\ref{sec:5models} are related to one another by the dualities of Sec.~\ref{subsec:dualities}, they all approach critical points in this limit.

\paragraph{Inversion relation.} Since $b$ is odd and $c=1$, we have $f_{\eta'}(u)f_{\eta'}(-u)=f_{\eta\eta'}(u)f_{\eta\eta'}(-u)=\frac14\big(1-b(u)^2\big)$, and the unitarity of the eight-vertex $R$-matrix~\cite{Baxter1982}, gives the same value for $f_{\mathbbm{1}}(u)f_{\mathbbm{1}}(-u)$ and $f_{\eta}(u)f_{\eta}(-u)$. Using \eqref{eq:coupledTL1}, we obtain
\begin{equation}
    \check{R}_j(u)\,\check{R}_j(-u)=\big(1-b(u)^2\big)\,1 \; ,
\label{eq:inversion}
\end{equation}
so that $\check{R}_j(u)$ is invertible for generic $u$.

\paragraph{Transfer matrices.} In a periodic chain, the generators $e^{(g)}_j$ with $j\in\mathbb{Z}_L$ represent the periodic algebra $\mathrm{cTL}^{\rm per}(L,\mathbb{Z}_2\times\mathbb{Z}_2,\chi_a)$ of Sec.~\ref{sec:coupledTL}, to which the elliptic Baxterisation of Sec.~\ref{subsec:ellipticsolution} applies. The commuting transfer matrices are constructed in the standard way, depending on the representation of Sec.~\ref{sec:5models}.
\begin{itemize}
    \item For $\mathrm{NR}_6$ and $\mathrm{NR}_5$ (in each sector), every site carries a two-dimensional multiplicity space, and $\check{R}_j(u)$ acts on the multiplicity spaces of the sites $j$ and $j+1$. With an auxiliary space $\mathbb{C}^2_0$ and $R_{0j}(u):=P_{0j}\check{R}_{0j}(u)$, the row-to-row transfer matrix of the vertex model is $t(u)=\mathrm{Tr}_0\,R_{0L}(u)\cdots R_{01}(u)$.
    \item For $\mathrm{NR}_4$, $\mathrm{NR}_3$ and $\mathrm{NR}_1$, the sites carry no multiplicity and the basis states are closed paths $(\mathfrak{m}_{j+\frac12})_j$ on the graph $\Gamma_{\mathcal{M}}$. The operator $\check{R}_j(u)$ changes only the label $\mathfrak{m}_{j+\frac12}$, and its matrix elements define the face weights
    \begin{equation}
        W(\mathfrak{a},\mathfrak{b},\mathfrak{c},\mathfrak{d}|u) := \langle \cdots\mathfrak{a}\,\mathfrak{d}\,\mathfrak{b}\cdots|\check{R}_j(u)|\cdots\mathfrak{a}\,\mathfrak{c}\,\mathfrak{b}\cdots\rangle \, , \qquad \mathfrak{a}=\mathfrak{m}_{j-\frac12} \, , \quad \mathfrak{b}=\mathfrak{m}_{j+\frac32} \; ,
    \end{equation}
    of an interaction-round-a-face model with heights on $\Gamma_{\mathcal{M}}$. The row-to-row transfer matrix is
    \begin{equation}
        \langle\mathfrak{m}'|t(u)|\mathfrak{m}\rangle=\prod_{j=1}^{L}W\big(\mathfrak{m}'_{j-\frac12},\mathfrak{m}_{j+\frac12},\mathfrak{m}_{j-\frac12},\mathfrak{m}'_{j+\frac12}\big|u\big) \; .
    \end{equation}
\end{itemize}
In both cases, the Yang--Baxter equation \eqref{eq:YBE}, which in the second case is the Yang--Baxter equation for the face weights, together with the invertibility \eqref{eq:inversion} implies $[t(u),t(v)]=0$ by the standard argument~\cite{Baxter1982, Andrews1984}. Since $\check{R}_j(0)=1$, the transfer matrix $t(0)$ is the lattice translation by one site, and $H_{\rm int}\propto t(0)^{-1}t'(0)=\sum_{j\in\mathbb{Z}_L}\check{R}'_j(0)$, so that the sums in \eqref{eq:Hint} and \eqref{eq:Hint-epsilon} run over all $L$ sites. For $\mathrm{NR}_5$, the direct sum $t_1(u)\oplus t_2(u)$ of the vertex transfer matrices of the two sectors preserves each sector, and so does its value at $u=0$, whereas the physical translation by one site exchanges the two sectors, since the link labels alternate between $\mathfrak{m}_0$ and $\mathfrak{m}_1$ (Sec.~\ref{subsec:NR5}). If $t(0)$ is to be this translation on the full space $\mathcal{H}_{\mathrm{NR}_5}$, one takes instead $t(u)=\mathsf{S}\,\big(t_1(u)\oplus t_2(u)\big)$, where $\mathsf{S}$ is the exchange of the two sectors, which commutes with $t_1(u)\oplus t_2(u)$. Both conventions give the same Hamiltonian $t(0)^{-1}t'(0)$.

\section{\texorpdfstring{Five elliptic integrable models from $\mathrm{Rep}(D_8)$}{Five elliptic integrable models from Rep(D8)}}
\label{sec:5models}

We now apply the elliptic Baxterisation of Sec.~\ref{sec:baxterization} to the lattice models of Sec.~\ref{sec:buildingmodels} with $\mathcal{C}=\mathrm{Rep}(D_8)$, the object $X$ on every site, and $\mathcal{M}$ one of the eleven module categories of Sec.~\ref{sec:RepD8}. For every $\mathcal{M}$, the operators $e^{(g)}_j=2P^{(g)}_j$ represent the coupled TL algebra $\mathrm{cTL}(L,\mathbb{Z}_2\times\mathbb{Z}_2,\chi_a)$, so that \eqref{eq:Rcheck-epsilon} and \eqref{eq:Hint-epsilon} define an $\check{R}$-matrix and an integrable Hamiltonian acting on the Hilbert space $\mathcal{H}_{\mathcal{M}}$. As explained in Sec.~\ref{subsec:modulesummary}, the module categories fall into the five classes of Fig.~\ref{fig:five-V-graphs}, and the models within a class coincide up to a permutation of the fusion channels $\eta,\eta',\eta\eta'$. For each class, we give the Hilbert space, the projectors $P^{(g)}_j$, the Fourier-transformed generators $\varepsilon^{(k)}_j$ of \eqref{eq:epsilon}, and the integrable Hamiltonian.

\paragraph{Notation.} As in Sec.~\ref{sec:buildingmodels}, the sites $j=1,\ldots,L$ carry the object $X$, the link between the sites $j$ and $j+1$ carries a simple object $\mathfrak{m}_{j+\frac12}$ of $\mathcal{M}$, and we impose periodic boundary conditions. The projector $P^{(g)}_j$ acts on the sites $j$ and $j+1$; it can change the link label $\mathfrak{m}_{j+\frac12}$ and the multiplicity labels of the two sites, and it depends on the outer link labels $\mathfrak{m}_{j-\frac12}$ and $\mathfrak{m}_{j+\frac32}$. The degrees of freedom are of two kinds:
\begin{itemize}
    \item For $\mathrm{NR}_6$ and $\mathrm{NR}_5$, $N_{X\mathfrak{m}}^{\mathfrak{n}}\in\{0,2\}$: every site carries a two-dimensional multiplicity space $\mathbb{C}^2$ with basis $|{\uparrow}\rangle,|{\downarrow}\rangle$, corresponding to the two fusion channels $\uparrow,\downarrow$ of App.~\ref{app:modulecats}. We denote by $\psigma^{x,y,z}_j$ the Pauli matrices acting on the multiplicity space of the site $j$. Upright symbols $\psigma$, $\ptau$ always denote Pauli matrices; they should not be confused with the labels $\sigma\in\mathbb{Z}_2$ of the simple objects of $\mathcal{M}$ in App.~\ref{app:modulecats}, nor with the modular parameter $\tau$.
    \item For $\mathrm{NR}_4$, $\mathrm{NR}_3$ and $\mathrm{NR}_1$, $N_{X\mathfrak{m}}^{\mathfrak{n}}\in\{0,1\}$: the sites carry no multiplicity, and a basis state is specified by the link labels alone. The degrees of freedom live on the links, and we denote the operators acting on the link $j+\frac12$ with a subscript $j+\frac12$.
\end{itemize}
We recall that $g_{\mathcal{M}}$ denotes the distinguished fusion channel of $\mathcal{M}$ (Table~\ref{tab:modules}), and that the couplings are $\big(J_{\mathbbm{1}},J_{\eta},J_{\eta'},J_{\eta\eta'}\big)=\big(r_2,r_2,r_4,-r_3\big)$, see \eqref{eq:Hint-epsilon}. In every case, the projectors are recovered from the Fourier-transformed generators through
\begin{equation}
    P^{(g)}_j=\frac14\sum_{k\in G}\chi_a(g,k)\,\varepsilon^{(k)}_j \; .
\label{eq:Pfromepsilon}
\end{equation}

\subsection{\texorpdfstring{$\mathrm{NR}_6$: the XYZ chain}{NR6: the XYZ chain}}
\label{subsec:NR6}

\paragraph{Module categories.} $\{e\}$, $\langle r^2,s\rangle_*$ and $\langle r^2,rs\rangle_*$, with $g_{\mathcal{M}}=\eta$, $\eta\eta'$ and $\eta'$, respectively. These are the three module categories with a single simple object $\mathfrak{m}$.

\paragraph{Hilbert space.} All the links carry the same label $\mathfrak{m}$, and each site carries the multiplicity space $\mathbb{C}^2$ of $X\rhd\mathfrak{m}=2\,\mathfrak{m}$. The Hilbert space is therefore the unconstrained tensor product
\begin{equation}
    \mathcal{H}_{\mathrm{NR}_6} = \big(\mathbb{C}^2\big)^{\otimes L} \, , \qquad \mathrm{dim} \, \mathcal{H}_{\mathrm{NR}_6} = 2^L \; .
\end{equation}

\paragraph{Projectors.} In a suitable basis of the multiplicity space, the Fourier-transformed generators are
\begin{equation}
    \varepsilon^{(h)}_j=\psigma^x_j\psigma^x_{j+1} \, , \qquad \varepsilon^{(g_{\mathcal{M}})}_j=-\psigma^y_j\psigma^y_{j+1} \, , \qquad \varepsilon^{(h')}_j=\psigma^z_j\psigma^z_{j+1} \; ,
\label{eq:NR6-epsilon}
\end{equation}
where $h,h'$ are the two nontrivial elements of $G = \mathbb{Z}_2 \times \mathbb{Z}_2 $ other than $g_{\mathcal{M}}$, so that
\begin{equation}
    P^{(g)}_j = \frac{1}{4} \left( 1 + \chi_a(g,h)\, \psigma^x_j \psigma^x_{j+1} - \chi_a(g,g_{\mathcal{M}})\, \psigma^y_j \psigma^y_{j+1} + \chi_a(g,h')\, \psigma^z_j \psigma^z_{j+1} \right) \; .
\label{eq:NR6-P}
\end{equation}
These are the projectors onto the four Bell states of the sites $j$ and $j+1$; the channel $g_{\mathcal{M}}$ is the singlet. For $\mathcal{M}=\{e\}$, \eqref{eq:NR6-epsilon} holds in the basis $|{\uparrow}\rangle,|{\downarrow}\rangle$ of App.~\ref{paragraph: e} with $(g_{\mathcal{M}},h,h')=(\eta,\eta\eta',\eta')$, i.e.
\begin{equation}
\begin{split}
    P^{(\mathbbm{1})}_j & = \frac{1}{4} \left( 1 + \psigma^x_j \psigma^x_{j+1} - \psigma^y_j \psigma^y_{j+1} + \psigma^z_j \psigma^z_{j+1} \right) \; , \\
    P^{(\eta)}_j & = \frac{1}{4} \left( 1 - \psigma^x_j \psigma^x_{j+1} - \psigma^y_j \psigma^y_{j+1} - \psigma^z_j \psigma^z_{j+1} \right) \; , \\
    P^{(\eta')}_j & = \frac{1}{4} \left( 1 - \psigma^x_j \psigma^x_{j+1} + \psigma^y_j \psigma^y_{j+1} + \psigma^z_j \psigma^z_{j+1} \right) \; , \\
    P^{(\eta \eta')}_j & = \frac{1}{4} \left( 1 + \psigma^x_j \psigma^x_{j+1} + \psigma^y_j \psigma^y_{j+1} - \psigma^z_j \psigma^z_{j+1} \right) \; .
\end{split}
\label{eq:NR6-P-e}
\end{equation}
For $\langle r^2,s\rangle_*$ and $\langle r^2,rs\rangle_*$, \eqref{eq:NR6-epsilon} holds after the change of basis $|{\downarrow}\rangle\to \mathrm{i}\,|{\downarrow}\rangle$, with $(g_{\mathcal{M}},h,h')=(\eta\eta',\eta,\eta')$ and $(\eta',\eta,\eta\eta')$, respectively.

\paragraph{Integrable model.} Inserting \eqref{eq:NR6-epsilon} into \eqref{eq:Rcheck-epsilon}, the $\check{R}$-matrix is a linear combination of $1$ and $\psigma^\alpha_j\psigma^\alpha_{j+1}$, $\alpha =x,y,z$, i.e.~an $\check{R}$-matrix of eight-vertex type~\cite{Baxter1972a, Baxter1972b}. The Hamiltonian \eqref{eq:Hint-epsilon} becomes
\begin{equation}
    H_{\mathrm{NR}_6} = \sum_{j=1}^L \left( J_{h}\, \psigma^x_j \psigma^x_{j+1} - J_{g_{\mathcal{M}}}\, \psigma^y_j \psigma^y_{j+1} + J_{h'}\, \psigma^z_j \psigma^z_{j+1} + r_2 \right) \; ,
\end{equation}
which is the spin-$\tfrac{1}{2}$ XYZ chain. For $\mathcal{M}=\{e\}$,
\begin{equation}
    H_{\mathrm{XYZ}} = \sum_{j=1}^L \left( - r_3\, \psigma^x_j \psigma^x_{j+1} - r_2\, \psigma^y_j \psigma^y_{j+1} + r_4\, \psigma^z_j \psigma^z_{j+1} + r_2 \right) \; ,
\label{eq:HXYZ}
\end{equation}
while the other two module categories give XYZ chains whose couplings are permutations of those in \eqref{eq:HXYZ}, up to signs.

\subsection{\texorpdfstring{$\mathrm{NR}_5$: two decoupled XYZ chains}{NR5: two decoupled XYZ chains}}
\label{subsec:NR5}

\paragraph{Module category.} $\langle r^2\rangle$, with simple objects $\mathfrak{m}_0,\mathfrak{m}_1$.

\paragraph{Hilbert space.} Since $X\rhd\mathfrak{m}_\sigma=2\,\mathfrak{m}_{\sigma+1}$, the link labels alternate between $\mathfrak{m}_0$ and $\mathfrak{m}_1$, and each site carries a multiplicity space $\mathbb{C}^2$. The Hilbert space vanishes for odd $L$, unable to satisfy the periodic boundaries. For even $L$, it splits into two sectors according to the label of the link $\frac12$,
\begin{equation}
    \mathcal{H}_{\mathrm{NR}_5} = \mathcal{H}_1 \oplus \mathcal{H}_2 \, , \qquad \mathcal{H}_{1}\simeq\mathcal{H}_{2}\simeq\big(\mathbb{C}^2\big)^{\otimes L} \, , \qquad
    \mathrm{dim}\,\mathcal{H}_{\mathrm{NR}_5} = \begin{cases} 0 \, ,  & L \text{ odd} \; ,\\ 2^{L+1} \, ,  & L \text{ even} \; . \end{cases}
\end{equation}

\paragraph{Projectors and integrable model.} The module $F$-matrices do not depend on $\sigma$ and coincide with those of $\mathcal{M}=\{e\}$ (App.~\ref{paragraph: r2 case}). The projectors preserve the two sectors, and in each of them they are given by \eqref{eq:NR6-P-e}. Denoting by $\psigma^\mu_j$ and $\widetilde{\psigma}^\mu_j$ the Pauli matrices acting on $\mathcal{H}_1$ and $\mathcal{H}_2$, respectively, the integrable Hamiltonian consists of two decoupled copies of the XYZ chain \eqref{eq:HXYZ} with the same couplings,
\begin{equation}
\begin{split}
    & H_{\mathrm{NR}_5} = H^{(1)}\oplus H^{(2) } \, , \\
    & H^{(1)} = \sum_{j=1}^L \left( - r_3\, \psigma^x_j \psigma^x_{j+1} - r_2\, \psigma^y_j \psigma^y_{j+1} + r_4\, \psigma^z_j \psigma^z_{j+1} + r_2 \right) \, , \\
    & H^{(2)} = \sum_{j=1}^L \left( - r_3\, \widetilde{\psigma}^x_j \widetilde{\psigma}^x_{j+1} - r_2\, \widetilde{\psigma}^y_j \widetilde{\psigma}^y_{j+1} + r_4\, \widetilde{\psigma}^z_j \widetilde{\psigma}^z_{j+1} + r_2 \right) \; .
\end{split}
\end{equation}

\subsection{\texorpdfstring{$\mathrm{NR}_4$: the Ising zig-zag chain}{NR4: the Ising zig-zag chain}}
\label{subsec:NR4}

\paragraph{Module categories.} $D_{8,*}$, $\langle s\rangle$ and $\langle rs\rangle$, with $g_{\mathcal{M}}=\eta$, $\eta'$ and $\eta\eta'$, respectively. The simple objects are $\mathfrak{m}_0,\mathfrak{m}_1$.

\paragraph{Hilbert space.} Since $X\rhd\mathfrak{m}_\sigma=\mathfrak{m}_0\oplus\mathfrak{m}_1$, any sequence of link labels is allowed, and the sites carry no multiplicity. Each link carries a qubit $\mathbb{C}^2 = \mathrm{span}_{\mathbb{C}} \{ |\mathfrak{m}_0\rangle , |\mathfrak{m}_1\rangle\}$, and
\begin{equation}
    \mathcal{H}_{\mathrm{NR}_4} = \big(\mathbb{C}^2\big)^{\otimes L} \, , \qquad \mathrm{dim} \, \mathcal{H}_{\mathrm{NR}_4} = 2^L \; .
\end{equation}
We denote by $Z_{j+\frac12}$ and $X_{j+\frac12}$ the Pauli matrices acting on the link $j+\frac12$, with $Z|\mathfrak{m}_\sigma\rangle=(-1)^\sigma|\mathfrak{m}_\sigma\rangle$ and $X|\mathfrak{m}_\sigma\rangle=|\mathfrak{m}_{\sigma+1}\rangle$. (The Pauli matrix $X_{j+\frac12}$ should not be confused with the object $X$.)

\paragraph{Projectors.} The Fourier-transformed generators are
\begin{equation}
    \varepsilon^{(g_{\mathcal{M}})}_j=Z_{j-\frac12}Z_{j+\frac32} \, , \qquad \varepsilon^{(h_{\mathcal{M}})}_j=X_{j+\frac12} \, , \qquad \varepsilon^{(g_{\mathcal{M}}h_{\mathcal{M}})}_j=Z_{j-\frac12}X_{j+\frac12}Z_{j+\frac32} \; ,
\label{eq:NR4-epsilon}
\end{equation}
where $h_{\mathcal{M}}=\eta'$, $\eta\eta'$, $\eta'$ for $\mathcal{M}=D_{8,*}$, $\langle s\rangle$, $\langle rs\rangle$, respectively. Equivalently,
\begin{equation}
    P^{(g)}_j =\frac{1}{4} \left(1+\chi_a(g,g_{\mathcal{M}})\, Z_{j-\frac12} Z_{j+\frac32}\right) \left(1+\chi_a(g,h_{\mathcal{M}})\, X_{j+\frac12}\right) \; .
\label{eq:NR4-P}
\end{equation}
The first factor expresses the fact that the fusion channels $g\in K_{\mathcal{M}}=\{\mathbbm{1},g_{\mathcal{M}}\}$ require equal outer link labels, and the other two channels require different ones. In terms of $h_{\mathcal{M}}$, the unitary map $U$ of \eqref{eq:triality} between two module categories of this class is the identification \eqref{eq:dictionary} of the basis states, up to diagonal signs, if $\pi(h_{\mathcal{M}})=h_{\mathcal{M}'}$; if instead $\pi(h_{\mathcal{M}})=g_{\mathcal{M}'}h_{\mathcal{M}'}$, $U$ includes in addition the controlled-$Z$ entangler $\prod_j\mathrm{CZ}_{j-\frac12,j+\frac12}$ of neighboring links, which maps $X_{j+\frac12}$ to $Z_{j-\frac12}X_{j+\frac12}Z_{j+\frac32}$ and leaves $Z_{j-\frac12}Z_{j+\frac32}$ invariant. The same holds for $\mathrm{NR}_3$. For $\mathcal{M}=D_{8,*}$, where $\chi_a(g,\eta)=(-1)^{g_2}$ and $\chi_a(g,\eta')=(-1)^{g_1}$,
\begin{equation}
\begin{split}
    P^{(\mathbbm{1})}_j &=\frac{1}{4} \big(1+Z_{j-\frac12} Z_{j+\frac32}\big) \big(1+X_{j+\frac12}\big) \; , \qquad
    P^{(\eta)}_j =\frac{1}{4} \big(1+Z_{j-\frac12} Z_{j+\frac32}\big) \big(1-X_{j+\frac12}\big) \; ,\\
    P^{(\eta')}_j &=\frac{1}{4} \big(1-Z_{j-\frac12} Z_{j+\frac32}\big) \big(1+X_{j+\frac12}\big) \; , \qquad
    P^{(\eta \eta')}_j =\frac{1}{4} \big(1-Z_{j-\frac12} Z_{j+\frac32}\big) \big(1-X_{j+\frac12}\big) \; .
\end{split}
\label{eq:NR4-Pauli-form}
\end{equation}

\paragraph{Integrable model.} The Hamiltonian \eqref{eq:Hint-epsilon} becomes
\begin{equation}
    H_{\mathrm{NR}_4} = \sum_{j=1}^L \left( J_{g_{\mathcal{M}}}\, Z_{j-\frac12} Z_{j+\frac32} + J_{h_{\mathcal{M}}}\, X_{j+\frac12} + J_{g_{\mathcal{M}}h_{\mathcal{M}}}\, Z_{j-\frac12} X_{j+\frac12} Z_{j+\frac32} + r_2 \right) \; .
\end{equation}
For $\mathcal{M}=D_{8,*}$, this is the fully anisotropic Ising zig-zag chain,
\begin{equation}
    H_{\mathrm{zz}} = \sum_{j=1}^L \left( r_2\, Z_{j-\frac12} Z_{j+\frac32} + r_4\, X_{j+\frac12} - r_3\, Z_{j-\frac12} X_{j+\frac12} Z_{j+\frac32} + r_2 \right) \; ,
\label{eq:Hzz}
\end{equation}
and the other two module categories give the same chain with permuted couplings. The projectors \eqref{eq:NR4-Pauli-form} have the same form as those of the Ising zig-zag ladder of~\cite{Eck:2023gic}, whose integrable Hamiltonian is related to the XXZ chain; \eqref{eq:Hzz} provides an elliptic family built from the same projectors. For even $L$, the first two terms describe two transverse-field Ising chains, living on the links $j+\frac12$ with $j$ even and with $j$ odd, which are coupled by the three-spin term. For odd $L$, the periodic boundary joins the two sublattices into a single transverse-field Ising chain of length $L$. In this representation, the $\check{R}$-matrix \eqref{eq:Rcheck-epsilon} is the weight of an interaction-round-a-face model with two-valued heights.

\subsection{\texorpdfstring{$\mathrm{NR}_3$: two decoupled Ising zig-zag chains}{NR3: two decoupled Ising zig-zag chains}}
\label{subsec:NR3}

\paragraph{Module categories.} $\langle r\rangle$, $\langle r^2,s\rangle$ and $\langle r^2,rs\rangle$, with $g_{\mathcal{M}}=\eta$, $\eta'$ and $\eta\eta'$, respectively. The simple objects are $\mathfrak{m}_k$, $k\in\mathbb{Z}_4$.

\paragraph{Hilbert space.} Since $X\rhd\mathfrak{m}_k=\mathfrak{m}_{k+1}\oplus\mathfrak{m}_{k-1}$, the link labels alternate between the two halves $\{\mathfrak{m}_0,\mathfrak{m}_2\}$ and $\{\mathfrak{m}_1,\mathfrak{m}_3\}$ of the bipartite graph, and are otherwise unconstrained. We decompose the four-dimensional space of link labels into two two-dimensional subspaces,
\begin{equation}
    \mathbb{C}^4 \simeq \mathbb{C}^2_{\rm even} \oplus \mathbb{C}^2_{\rm odd} \; , \qquad \mathbb{C}^2_{\rm even} = \mathrm{span}_{\mathbb{C}} \{ | \mathfrak{m}_0 \rangle , | \mathfrak{m}_2 \rangle\} \; , \quad \mathbb{C}^2_{\rm odd} = \mathrm{span}_{\mathbb{C}} \{| \mathfrak{m}_1 \rangle , | \mathfrak{m}_3 \rangle\} \; .
\end{equation}
The Hilbert space vanishes for odd $L$ from the periodic boundary constraint. For even $L$, it splits into two sectors, in which the links $j+\frac12$ with $j$ even carry $\mathbb{C}^2_{\rm even}$ and those with $j$ odd carry $\mathbb{C}^2_{\rm odd}$, or vice versa,
\begin{equation}
    \mathcal{H}_{\mathrm{NR}_3} = \mathcal{H}_1 \oplus \mathcal{H}_2 \, , \qquad \mathcal{H}_{1}\simeq\mathcal{H}_{2}\simeq\big(\mathbb{C}^2\big)^{\otimes L} \, , \qquad
    \mathrm{dim}\,\mathcal{H}_{\mathrm{NR}_3} = \begin{cases} 0 \, ,  & L \text{ odd} \; ,\\ 2^{L+1} \, ,  & L \text{ even} \; . \end{cases}
\end{equation}
Each link thus carries a qubit. On both $\mathbb{C}^2_{\rm even}$ and $\mathbb{C}^2_{\rm odd}$, we define the Pauli matrices by $Z|\mathfrak{m}_k\rangle=(-1)^{\lfloor k/2\rfloor}|\mathfrak{m}_k\rangle$ and $X|\mathfrak{m}_k\rangle=|\mathfrak{m}_{k+2}\rangle$.

\paragraph{Projectors and integrable model.} The projectors preserve the two sectors. In each of them, the Fourier-transformed generators and the projectors are given by the same expressions \eqref{eq:NR4-epsilon} and \eqref{eq:NR4-P} as for $\mathrm{NR}_4$, where now $h_{\mathcal{M}}=\eta'$, $\eta\eta'$, $\eta'$ for $\mathcal{M}=\langle r\rangle$, $\langle r^2,s\rangle$, $\langle r^2,rs\rangle$, respectively. For $\mathcal{M}=\langle r\rangle$, the projectors are thus given by \eqref{eq:NR4-Pauli-form}. Denoting by $Z_{j+\frac12},X_{j+\frac12}$ the Pauli matrices acting on $\mathcal{H}_1$ and by $\widetilde{Z}_{j+\frac12},\widetilde{X}_{j+\frac12}$ those acting on $\mathcal{H}_2$, the integrable Hamiltonian for $\mathcal{M}=\langle r\rangle$ consists of two decoupled copies of the Ising zig-zag chain \eqref{eq:Hzz},
\begin{equation}
\begin{split}
    & H_{\mathrm{NR}_3} = H^{(1)}\oplus H^{(2) } \, , \\
    & H^{(1)} = \sum_{j=1}^L \left( r_2\, Z_{j-\frac12} Z_{j+\frac32} + r_4\, X_{j+\frac12} - r_3\, Z_{j-\frac12} X_{j+\frac12} Z_{j+\frac32} + r_2 \right) \, , \\
    & H^{(2)} = \sum_{j=1}^L \left( r_2\, \widetilde{Z}_{j-\frac12} \widetilde{Z}_{j+\frac32} + r_4\, \widetilde{X}_{j+\frac12} - r_3\, \widetilde{Z}_{j-\frac12} \widetilde{X}_{j+\frac12} \widetilde{Z}_{j+\frac32} + r_2 \right) \; ,
\end{split}
\end{equation}
and the other two module categories give the same model with permuted couplings.

\subsection{\texorpdfstring{$\mathrm{NR}_1$: the Ashkin--Teller model}{NR1: the Ashkin-Teller model}}
\label{subsec:NR1}

\paragraph{Module category.} The regular module category $D_8$, i.e.~$\mathcal{M}=\mathcal{C}$, with simple objects $\mathbbm{1},\eta,\eta',\eta\eta',X$. This is the anyon chain of $\mathrm{Rep}(D_8)$.

\paragraph{Hilbert space.} Since $X\rhd g=X$ and $X\rhd X=\mathbbm{1}\oplus\eta\oplus\eta'\oplus\eta\eta'$, the link labels alternate between $X$ and an arbitrary element of $G$. The Hilbert space vanishes for odd $L$. For even $L$, it splits into two sectors, in which the $G$-valued labels sit on the links $j+\frac12$ with $j$ even, or with $j$ odd,
\begin{equation}
    \mathcal{H}_{\mathrm{NR}_1} = \mathcal{H}_1 \oplus \mathcal{H}_2 \, , \qquad \mathcal{H}_{1}\simeq\mathcal{H}_{2}\simeq\big(\mathbb{C}^4\big)^{\otimes L/2} \, , \qquad
    \mathrm{dim}\,\mathcal{H}_{\mathrm{NR}_1} = \begin{cases} 0 \, ,  & L \text{ odd} \; ,\\ 2 \cdot 4^{L/2} = 2^{L+1} \, ,  & L \text{ even} \; . \end{cases}
\end{equation}
The two sectors are exchanged by the translation by one site. We decompose the space of a $G$-valued link into two qubits, $\mathbb{C}^4\simeq\mathbb{C}^2\otimes\mathbb{C}^2$, $|x\rangle=|x_1\rangle\otimes|x_2\rangle$ for $x=(x_1,x_2)\in G$, and denote by $\psigma^\alpha_{j+\frac12}$ and $\ptau^\alpha_{j+\frac12}$ the Pauli matrices acting on the first and on the second qubit, respectively: $\psigma^z|x\rangle=(-1)^{x_1}|x\rangle$, $\ptau^z|x\rangle=(-1)^{x_2}|x\rangle$, while $\psigma^x$ and $\ptau^x$ flip $x_1$ and $x_2$.

\paragraph{Projectors.} The projectors follow from the $F$-symbols \eqref{eq:RepD8Fsymbols}, see App.~\ref{app:TYandcTL}. If the link $j+\frac12$ carries a $G$-valued label, $P^{(g)}_j$ acts on this link only,
\begin{equation}
    \varepsilon^{(\eta)}_j=\psigma^x_{j+\frac12} \, , \qquad \varepsilon^{(\eta')}_j=\ptau^x_{j+\frac12} \, , \qquad \varepsilon^{(\eta\eta')}_j=\psigma^x_{j+\frac12}\ptau^x_{j+\frac12} \; ,
\label{eq:NR1-epsilon-a}
\end{equation}
\begin{equation}
    P^{(g)}_j=\frac14\left(1+(-1)^{g_2}\,\psigma^x_{j+\frac12}\right)\left(1+(-1)^{g_1}\,\ptau^x_{j+\frac12}\right) \; .
\label{eq:NR1-P-a}
\end{equation}
If the link $j+\frac12$ carries the label $X$, $P^{(g)}_j$ is diagonal and depends on the two neighboring $G$-valued links: it projects onto the configurations with $x_{j-\frac12}\,x_{j+\frac32}=g$,
\begin{equation}
    \varepsilon^{(\eta)}_j=\ptau^z_{j-\frac12}\ptau^z_{j+\frac32} \, , \qquad \varepsilon^{(\eta')}_j=\psigma^z_{j-\frac12}\psigma^z_{j+\frac32} \, , \qquad \varepsilon^{(\eta\eta')}_j=\psigma^z_{j-\frac12}\psigma^z_{j+\frac32}\ptau^z_{j-\frac12}\ptau^z_{j+\frac32} \; ,
\label{eq:NR1-epsilon-b}
\end{equation}
\begin{equation}
    P^{(g)}_j=\frac14\left(1+(-1)^{g_1}\,\psigma^z_{j-\frac12}\psigma^z_{j+\frac32}\right)\left(1+(-1)^{g_2}\,\ptau^z_{j-\frac12}\ptau^z_{j+\frac32}\right) \; .
\label{eq:NR1-P-b}
\end{equation}

\paragraph{Integrable model.} We relabel the $G$-valued links of a given sector by $\ell=1,\ldots,L/2$. The Hamiltonian \eqref{eq:Hint-epsilon} restricted to this sector is the fully anisotropic Ashkin--Teller model~\cite{Ashkin1943, Kohmoto1981},
\begin{equation}
\begin{split}
    H_{\mathrm{AT}} = \sum_{\ell=1}^{L/2} \Big( & r_2\, \psigma^x_{\ell} + r_4\, \ptau^x_{\ell} - r_3\, \psigma^x_{\ell}\ptau^x_{\ell} + r_4\, \psigma^z_{\ell} \psigma^z_{\ell+1} + r_2\, \ptau^z_{\ell}\ptau^z_{\ell+1} - r_3\, \psigma^z_{\ell}\psigma^z_{\ell+1}\ptau^z_{\ell}\ptau^z_{\ell+1} + 2 r_2 \Big) \; ,
\end{split}
\label{eq:HAT}
\end{equation}
i.e.~two transverse-field Ising chains (with the ratio of couplings being $\frac{r_2}{r_4}$ and $\frac{r_4}{r_2}$ respectively), with spins $\psigma$ and $\ptau$, coupled by the terms proportional to $r_3$. The full Hamiltonian is the sum of two decoupled copies of \eqref{eq:HAT}, one for each sector,
\begin{equation}
    H_{\mathrm{NR}_1} = H_{\mathrm{AT}}^{(1)}\oplus H_{\mathrm{AT}}^{(2)} \; ,
\end{equation}
where the two summands are exchanged by the translation by one site.
In this representation, the $\check{R}$-matrix \eqref{eq:Rcheck-epsilon} alternates between the single-link form \eqref{eq:NR1-epsilon-a} and the diagonal two-link form \eqref{eq:NR1-epsilon-b}; these are the two types of edge weights of a four-state spin model satisfying a star-triangle relation, see App.~\ref{app:KMmodel}.

\subsection{Dualities between the five models}
\label{subsec:dualities}

The five families of models obtained above are different representations of the same Baxterised element \eqref{eq:Rcheck-epsilon} of the coupled TL algebra. In particular, the XYZ chain \eqref{eq:HXYZ}, the Ising zig-zag chain \eqref{eq:Hzz} and the Ashkin--Teller model \eqref{eq:HAT} are obtained from one another by the substitutions
\begin{equation}
\renewcommand{\arraystretch}{1.3}
\begin{array}{c|ccc}
 & \varepsilon^{(\eta)}_j & \varepsilon^{(\eta')}_j & \varepsilon^{(\eta\eta')}_j \\ \hline
 \{e\} & -\sigma^y_j\sigma^y_{j+1} & \sigma^z_j\sigma^z_{j+1} & \sigma^x_j\sigma^x_{j+1} \\
 D_{8,*} & Z_{j-\frac12}Z_{j+\frac32} & X_{j+\frac12} & Z_{j-\frac12}X_{j+\frac12}Z_{j+\frac32} \\
 D_8 \, , \;\; \mathfrak{m}_{j+\frac12}\in G & \sigma^x_{j+\frac12} & \tau^x_{j+\frac12} & \sigma^x_{j+\frac12}\tau^x_{j+\frac12} \\
 D_8 \, , \;\; \mathfrak{m}_{j+\frac12}=X & \tau^z_{j-\frac12}\tau^z_{j+\frac32} & \sigma^z_{j-\frac12}\sigma^z_{j+\frac32} & \sigma^z_{j-\frac12}\sigma^z_{j+\frac32}\tau^z_{j-\frac12}\tau^z_{j+\frac32}
\end{array}
\label{eq:dualitytable}
\end{equation}
which preserve all the local relations of the coupled TL algebra. The substitutions therefore identify the bond algebras locally, i.e.~as algebras generated by $\varepsilon^{(k)}_j$ subject to relations among neighbouring generators. On a finite periodic chain, however, they are not isomorphisms between the bond algebras, and they relate symmetry sectors of one model to (possibly twisted) symmetry sectors of the other~\cite{Lootens:2021tet, Lootens:2022avn}. For instance, $\prod_j\varepsilon^{(\eta)}_j=(-1)^L$ for $\{e\}$, whereas $\prod_j\varepsilon^{(\eta)}_j=\prod_jZ_{j-\frac12}Z_{j+\frac32}=1$ for $D_{8,*}$. Hence, for odd $L$, every operator $U$ with $U\varepsilon^{(k)}_j=\varepsilon'^{(k)}_jU$ for all $j$ and $k$, where $\varepsilon$ and $\varepsilon'$ are the generators of the two untwisted periodic chains in the first two rows of \eqref{eq:dualitytable}, vanishes, and the duality necessarily involves a twisted sector. For even $L$, $\prod_j\varepsilon^{(\eta')}_j=1$ for $\{e\}$, whereas $\prod_j\varepsilon^{(\eta')}_j=\prod_jX_{j+\frac12}$ for $D_{8,*}$, so that such a $U$ maps the periodic XYZ chain into the sector $\prod_jX_{j+\frac12}=1$ of the Ising zig-zag chain. Likewise, the Hilbert spaces of $\mathrm{NR}_6$ and $\mathrm{NR}_1$ have dimensions $2^L$ and $2^{L+1}$ for even $L$, and $2^L$ and $0$ for odd $L$ (Secs.~\ref{subsec:NR6} and~\ref{subsec:NR1}). Statements about dualities between periodic chains are to be understood in this sense, with the chain length and the sectors specified. Such maps between the models associated with different module categories of the same fusion category are dualities in the sense of~\cite{Cobanera2010, Cobanera2011, Lootens:2021tet, Lootens:2022avn}. The duality between the XYZ chain and the Ashkin--Teller model obtained in this way is the classical one of~\cite{Wegner1972, Kohmoto1981}, known in integrable field theory as the non-critical orbifold~\cite{Fendley:1989vt}. The symmetry operators of the three models in \eqref{eq:dualitytable} form the dual categories $\mathrm{Vec}_{D_8}$, $\mathcal{C}^{\ast}_{\mathcal{M}(D_8,\psi)}$ and $\mathrm{Rep}(D_8)$, respectively.

\subsection{Symmetry operators}
\label{subsec:symmetries}

As explained in Sec.~\ref{sec:buildingmodels}, the lattice model associated with a module category $\mathcal{M}$ has a symmetry described by the dual category $\mathcal{C}^{\ast}_{\mathcal{M}}$: every simple object $\alpha\in\mathcal{C}^{\ast}_{\mathcal{M}}$ is represented by a matrix product operator $O^{(\alpha)}$ that commutes with all the projectors $P_j^{(g)}$. We stress that this symmetry does not rely on integrability. Since $O^{(\alpha)}$ commutes with every element of the bond algebra, it commutes with any Hamiltonian of the form $\sum_{j=1}^L\sum_{g\in G}h(j,g)\,P_j^{(g)}$, with arbitrary, possibly site-dependent, couplings $h(j,g)$, and not only with the integrable Hamiltonians \eqref{eq:Hint-epsilon}. At the integrable points, it also commutes with $\check{R}_j(u)$ for every value of $u$, and hence with the transfer matrices built from it. In the following, we write such Hamiltonians as $\sum_{j}\sum_{k\in G}J_k(j)\,\varepsilon^{(k)}_j$, in terms of the generators \eqref{eq:epsilon}.

For $\mathcal{M}=\mathcal{M}(H,\psi)$, the dual category is the group-theoretical fusion category $\mathcal{C}(D_8,1,H,\psi)$~\cite{EGNO2015}. Equivalently, the lattice model associated with $\mathcal{M}(H,\psi)$ is obtained from the $D_8$-symmetric model of class $\mathrm{NR}_6$ by gauging the subgroup $H$ with discrete torsion $\psi$~\cite{Bhardwaj:2017xup, Lootens:2021tet, Lootens:2022avn}. The resulting symmetries are summarised in Table~\ref{tab:symmetries}.

\begin{table}[H]
\centering
\renewcommand{\arraystretch}{1.35}
\begin{tabular}{||c|c|c|c||}
    \hline
    Class & $\mathcal{M}$ & $\mathcal{C}^{\ast}_{\mathcal{M}}$ & Operators on the periodic chain \\
    \hline \hline
    $\mathrm{NR}_6$ & $\{e\}$, $\langle r^2,s\rangle_*$, $\langle r^2,rs\rangle_*$ & $\mathrm{Vec}_{D_8}$ & $U_r$, $U_s$, Eq.~\eqref{eq:NR6-sym} \\
    \hline
    $\mathrm{NR}_5$ & $\langle r^2\rangle$ & $\mathrm{Vec}^{\omega}_{\mathbb{Z}_2^3}$ & $U_{\hat\chi}$, $U_r$, $U_s$, Eq.~\eqref{eq:NR5-sym} \\
    \hline
    $\mathrm{NR}_4$ & $D_{8,*}$, $\langle s\rangle$, $\langle rs\rangle$ & $\mathrm{Rep}(D_8)$ & $O^{(g)}$, $O^{(X)}$, Eq.~\eqref{eq:NR4-sym} \\
    \hline
    $\mathrm{NR}_3$ & $\langle r\rangle$, $\langle r^2,s\rangle$, $\langle r^2,rs\rangle$ & $\mathrm{Vec}_{D_8}$ & $R$, $S$, Eq.~\eqref{eq:NR3-sym} \\
    \hline
    $\mathrm{NR}_1$ & $D_8$ & $\mathrm{Rep}(D_8)$ & $O^{(g)}$, $O^{(X)}$, Eqs.~\eqref{eq:NR1-sym-inv} and \eqref{eq:NR1-OX} \\
    \hline
\end{tabular}
\caption{Symmetry categories $\mathcal{C}^{\ast}_{\mathcal{M}}$ of the five classes of lattice models, and the operators that realise them on the periodic chain. Here $\omega$ denotes the type-III anomaly of $\mathbb{Z}_2^3$. Only for the classes $\mathrm{NR}_4$ and $\mathrm{NR}_1$ does $\mathcal{C}^{\ast}_{\mathcal{M}}$ contain a non-invertible object.}
\label{tab:symmetries}
\end{table}

We have constructed the operators $O^{(\alpha)}$ explicitly from the $\mathcal{C}$-module functors that represent the simple objects of $\mathcal{C}^{\ast}_{\mathcal{M}}$, or equivalently from the bimodule $F$-symbols of Sec.~\ref{sec:buildingmodels}, and evaluated them on the periodic chain. We list the results below for one representative of each class, in the notation of Secs.~\ref{subsec:NR6}--\ref{subsec:NR1}. For the other module categories of a class, the same operators appear, up to the relabelling \eqref{eq:triality} of the channels. For $L\leq6$, we have verified numerically that these operators commute with all the projectors and with the translation $\mathsf{T}$ by one site, and that they obey the fusion rules of $\mathcal{C}^{\ast}_{\mathcal{M}}$. Moreover, for $L=4$ in all five classes, and for $L=5$ in the classes $\mathrm{NR}_4$ and $\mathrm{NR}_6$, we find that the common commutant of the projectors and of the translation is spanned by these operators,
\begin{equation}
    \big\{P^{(g)}_j,\mathsf{T}\big\}'=\mathrm{span}_{\mathbb{C}}\big\{O^{(\alpha)}\big\}_{\alpha\in\mathcal{C}^{\ast}_{\mathcal{M}}} \; .
\label{eq:commutant}
\end{equation}
We have not proven \eqref{eq:commutant} for general $L$. Note that \eqref{eq:commutant} concerns operators commuting with the whole bond algebra; a particular Hamiltonian may have additional symmetries, such as the Kramers--Wannier operator \eqref{eq:clusterD} on the self-dual locus of $\mathrm{NR}_4$ discussed below.

\paragraph{$\mathrm{NR}_6$.} For $\mathcal{M}=\{e\}$, the symmetry $\mathrm{Vec}_{D_8}$ acts on-site, through the two-dimensional representation $X$ of $D_8$ on the multiplicity space of every site. In the basis of \eqref{eq:NR6-P-e}, it is generated by
\begin{equation}
    U_r=\prod_{j=1}^L \mathrm{i}\,\psigma^y_j \; , \qquad U_s=\prod_{j=1}^L\psigma^z_j \; , \qquad U_sU_rU_s=U_r^{-1} \; , \qquad U_r^2=(-1)^L \; .
\label{eq:NR6-sym}
\end{equation}
On two neighboring sites, $U_g$ multiplies the fusion channel $c\in G$ by the character $c(g)$ of \eqref{eq:D8characters}, which is why it commutes with the projectors. For even $L$, the center $r^2$ acts trivially, and $D_8$ acts through $D_8/\mathbb{Z}_2\simeq\mathbb{Z}_2\times\mathbb{Z}_2$, generated by the $\pi$-rotations $\prod_j \psigma^y_j$ and $\prod_j\sigma^z_j$ of the XYZ chain.

\paragraph{$\mathrm{NR}_5$.} Gauging the center $\langle r^2\rangle$, which acts trivially on the $\mathrm{NR}_6$ chain for even $L$, produces the two decoupled copies of Sec.~\ref{subsec:NR5}, together with a $\mathbb{Z}_2^3$ symmetry with the type-III anomaly. On the periodic chain, it is generated by
\begin{equation}
    U_{\hat\chi}:\ \mathfrak{m}_\sigma \mapsto\mathfrak{m}_{\sigma+1}\ \text{on every link} \; , \qquad U_r=\prod_{j}\mathrm{i}\,\psigma^y_j\oplus\prod_{j}\mathrm{i}\,\ptau^y_j \; , \qquad U_s=\prod_{j}\psigma^z_j\oplus\prod_{j}\ptau^z_j \; .
\label{eq:NR5-sym}
\end{equation}
Here $U_{\hat\chi}$, the Wilson line of the gauged center, exchanges the two copies, $\psigma^\alpha_j\leftrightarrow\ptau^\alpha_j$, while $U_r$ and $U_s$ are inherited from \eqref{eq:NR6-sym}. The three generators commute on the periodic chain; the anomaly shows up only in the twisted sectors.

\paragraph{$\mathrm{NR}_4$.} For $\mathcal{M}=D_{8,*}$, i.e.~the $\psi$-projective representations of $D_8$, the dual category is $\mathrm{Rep}(D_8)$, whose simple objects $\alpha$ act by the tensor product $\mathfrak{m}\mapsto\mathfrak{m}\otimes\alpha$. These are the Wilson lines obtained by gauging all of $D_8$ with discrete torsion. In the notation of \eqref{eq:NR4-Pauli-form}, let $P_{\rm e}=\prod_{j\ {\rm even}}X_{j+\frac12}$ and $P_{\rm o}=\prod_{j\ {\rm odd}}X_{j+\frac12}$ be the spin flips of the two sublattices; they commute with every projector only for even $L$. For odd $L$, the terms $Z_{L-\frac32}Z_{\frac12}$ and $Z_{L-\frac12}Z_{\frac32}$ crossing the periodic boundary couple links of opposite parity and anticommute with $P_{\rm e}$ and $P_{\rm o}$; e.g.~for $L=5$, $Z_{\frac92}Z_{\frac32}$ anticommutes with $P_{\rm e}$. We find
\begin{equation}
\begin{gathered}
    O^{(\eta)}=(-1)^L \; , \qquad O^{(\eta')}=\prod_{j=1}^L X_{j+\frac12} \; , \qquad O^{(\eta\eta')}=(-1)^L\prod_{j=1}^L X_{j+\frac12} \; , \\
    O^{(X)}=\mathrm{Tr}\prod_{j=1}^{L}\begin{pmatrix} 0 & X_{j+\frac12}\\ 1 & 0\end{pmatrix}
    =\begin{cases} P_{\rm e}+P_{\rm o} \, , & L \text{ even} \; ,\\ 0 \, , & L \text{ odd} \; ,\end{cases}
\end{gathered}
\label{eq:NR4-sym}
\end{equation}
which obey $O^{(X)}O^{(X)}=\sum_{g\in G}O^{(g)}$ and $O^{(X)}O^{(g)}=O^{(X)}$. On the periodic chain with even $L$, the non-invertible line thus acts as the sum of the two sublattice spin flips, an MPO of bond dimension two, while for odd $L$ it vanishes; and the line $\eta$ acts as the scalar $(-1)^L$; for even $L$, $\mathrm{Rep}(D_8)$ does not act faithfully. For even $L$, the flips $P_{\rm e}$ and $P_{\rm o}$ separately commute with every projector, but they are exchanged by the translation by one site, and only the combinations $P_{\rm e}P_{\rm o}$ and $P_{\rm e}+P_{\rm o}$ belong to $\mathcal{C}^{\ast}_{\mathcal{M}}$.

No Kramers--Wannier operator commutes with all the projectors of this model. Indeed, $X_{j+\frac12}$ and $Z_{j-\frac12}Z_{j+\frac32}$ both belong to the bond algebra, as linear combinations of the projectors $P_j^{(g)}$ at fixed $j$, and every operator that commutes with all of them is a polynomial in $P_{\rm e}$ and $P_{\rm o}$ (in $\prod_jX_{j+\frac12}$ for odd $L$). Kramers--Wannier operators appear instead as dualities. Writing $Z_{j+\frac12}|s\rangle=(-1)^{s_{j+\frac12}}|s\rangle$, the operator
\begin{equation}
    \langle s'|\mathsf{D}|s\rangle=2^{-L/2}\prod_{j=1}^{L}(-1)^{s'_{j+\frac12}\left(s_{j-\frac12}+s_{j+\frac32}\right)}
\label{eq:clusterD}
\end{equation}
is, for even $L$, the product of the Kramers--Wannier transformations of the two sublattice Ising chains, each mapped onto the other sublattice. For even $L$, it satisfies $\mathsf{D}X_{j+\frac12}=Z_{j-\frac12}Z_{j+\frac32}\mathsf{D}$, $\mathsf{D}Z_{j-\frac12}Z_{j+\frac32}=X_{j+\frac12}\mathsf{D}$, $\mathsf{D}^2=(1+P_{\rm e})(1+P_{\rm o})$ and $\mathsf{D}P_{\rm e}=\mathsf{D}P_{\rm o}=\mathsf{D}$. Hence $\mathsf{D}$ exchanges $\varepsilon^{(g_{\mathcal{M}})}_j$ and $\varepsilon^{(h_{\mathcal{M}})}_j$ and preserves $\varepsilon^{(g_{\mathcal{M}}h_{\mathcal{M}})}_j$: it intertwines the generators according to one of the automorphisms \eqref{eq:S3} of the abstract coupled TL algebra. On the full Hilbert space of the periodic chain, this is not an automorphism of the bond algebra, since it would map $\prod_j\varepsilon^{(g_{\mathcal{M}})}_j=1$ to $\prod_j\varepsilon^{(h_{\mathcal{M}})}_j=\prod_jX_{j+\frac12}\neq1$. Restricted to the sector $P_{\rm e}=P_{\rm o}=+1$, where $\mathsf{D}^2=4$, the operator $\mathsf{D}/2$ is unitary and implements the automorphism. $\mathsf{D}$ is therefore a non-invertible duality between the models with couplings $(J_{g_{\mathcal{M}}},J_{h_{\mathcal{M}}})$ and $(J_{h_{\mathcal{M}}},J_{g_{\mathcal{M}}})$, and a symmetry on the self-dual locus $J_{g_{\mathcal{M}}}(j)=J_{h_{\mathcal{M}}}(j)$ in the general coupling space. For site-dependent couplings, this condition is sufficient but not necessary: for $L=4$, e.g., $H=X_{\frac12}-X_{\frac52}$, acting on one sublattice, satisfies $\mathsf{D}H=H\mathsf{D}=0$ and hence commutes with $\mathsf{D}$, although its couplings are not self-dual. For the integrable chain \eqref{eq:Hzz}, this would require $r_2=r_4$. In the real principal regime $0<q<1$, $0<\mu<\pi$ of \eqref{eq:rordering}, however, $\theta_2(u|\tau)$ is maximal and $\theta_4(u|\tau)$ minimal at $u=0$, so that the inequalities \eqref{eq:rordering} are strict, $|r_2|<1<r_4$, and the self-dual locus is not realised inside the elliptic family. Nor is it reached in the trigonometric limit, where $r_2\to\cos\mu<1=r_4$. The full non-invertible symmetry on the self-dual locus $r_2=r_4$, a continuous counterpart of the non-invertible symmetry, is discussed in \cite{Cao:2025qnc}. The cluster model $-\sum_jZ_{j-\frac12}X_{j+\frac12}Z_{j+\frac32}$ lies on this locus, and $\mathsf{D}$ coincides, up to conventions, with the non-invertible symmetry of the cluster model found in Ref.~\cite{Seifnashri:2024dsd} (see also~\cite{Cao:2025spt}), where, together with $P_{\rm e}$ and $P_{\rm o}$, it generates a $\mathrm{Rep}(D_8)$ symmetry. That symmetry is not part of $\mathcal{C}^{\ast}_{\mathcal{M}}$, and it should not be confused with \eqref{eq:NR4-sym}, whose non-invertible line is $P_{\rm e}+P_{\rm o}$.

\paragraph{$\mathrm{NR}_3$.} For $\mathcal{M}=\langle r\rangle$, gauging the normal subgroup $\langle r\rangle\simeq\mathbb{Z}_4$ gives the dual symmetry $\widehat{\mathbb{Z}}_4\rtimes\mathbb{Z}_2\simeq D_8$, without anomaly since the extension $D_8\simeq\mathbb{Z}_4\rtimes\mathbb{Z}_2$ splits. This $\mathrm{Vec}_{D_8}$ acts on-site, as the symmetry group of the square fusion graph of Fig.~\ref{fig:five-V-graphs}, and is generated by
\begin{equation}
    R:\ \mathfrak{m}_k\mapsto\mathfrak{m}_{k+1} \; , \qquad S:\ \mathfrak{m}_k\mapsto\mathfrak{m}_{-k} \qquad \text{on every link} \; , \qquad R^4=S^2=1 \; , \quad SRS=R^{-1} \; .
\label{eq:NR3-sym}
\end{equation}
The rotation $R$ is the Wilson line of the gauged $\mathbb{Z}_4$, which tensors with the character $r\mapsto\mathrm{i}$, and $S$ is the remnant of the reflection $s$. Let us identify $\mathcal{H}_1\simeq\mathcal{H}_2\simeq(\mathbb{C}^2)^{\otimes L}$ through the Pauli matrices of Sec.~\ref{subsec:NR3}, write $|1\rangle$ and $|2\rangle$ for the two sectors, and let $P_{\rm e}$ and $P_{\rm o}$ be the sublattice flips defined above. Then
\begin{equation}
    R=P_{\rm o}\otimes|2\rangle\langle1|+P_{\rm e}\otimes|1\rangle\langle2| \; , \qquad S=P_{\rm o}\otimes|1\rangle\langle1|+P_{\rm e}\otimes|2\rangle\langle2| \; .
\end{equation}
Thus $R^2=\prod_jX_{j+\frac12}$ acts on both copies, $S$ and $R^2S$ flip all the links labelled by $\mathfrak{m}_1$ or $\mathfrak{m}_3$ and by $\mathfrak{m}_0$ or $\mathfrak{m}_2$, respectively, and $RS$ is the bare exchange of the two copies. For $\langle r^2,s\rangle$ and $\langle r^2,rs\rangle$, the same eight automorphisms of the square generate $\mathcal{C}^{\ast}_{\mathcal{M}}$.

\paragraph{$\mathrm{NR}_1$.} For the regular module category, $\mathcal{C}^{\ast}_{\mathcal{M}}=\mathcal{C}=\mathrm{Rep}(D_8)$, and the $O^{(\alpha)}$ are the topological symmetry operators of the anyon chain~\cite{Feiguin:2006ydp, Buican:2017rxc}, which act on the link labels by the tensor product $\mathfrak{m}\mapsto\mathfrak{m}\otimes\alpha$. In the notation of Sec.~\ref{subsec:NR1}, the invertible lines multiply every $G$-valued label by $g$,
\begin{equation}
    O^{(\eta)}=\prod\psigma^x \; , \qquad O^{(\eta')}=\prod\ptau^x \; , \qquad O^{(\eta\eta')}=\prod\psigma^x\ptau^x \; ,
\label{eq:NR1-sym-inv}
\end{equation}
where the products run over the $G$-valued links; they preserve the two sectors. Since $g\otimes X=X$ and $X\otimes X=\bigoplus_{g}g$, the non-invertible line exchanges the sectors. If the $G$-valued labels $x$ of a configuration sit on the links $j+\frac12$ with $j$ of one parity, $O^{(X)}$ maps it to the configurations whose $G$-valued labels $y$ sit on the links of the other parity, with amplitudes
\begin{equation}
    \langle y|O^{(X)}|x\rangle=2^{-L/2}\prod_{j}\chi_a\big(y_{j+\frac12},\,x_{j-\frac12}x_{j+\frac32}\big) \; ,
\label{eq:NR1-OX}
\end{equation}
where the product runs over the links that carry $G$-valued labels in $y$. Since
\begin{equation*}
    \chi_a(y,xx')=(-1)^{y_1(x_2+x'_2)+y_2(x_1+x'_1)} \; ,
\end{equation*}
this is the Kramers--Wannier duality of the two Ising chains $\sigma$ and $\tau$ of \eqref{eq:HAT}, combined with the exchange $\sigma\leftrightarrow\tau$ of the dual spins, $O^{(X)}=\mathsf{N}_{\sigma\to\tau}\,\mathsf{N}_{\tau\to\sigma}$. Here $\mathsf{N}$ is the Kramers--Wannier operator of an Ising chain with $L/2$ sites, $\langle b|\mathsf{N}|a\rangle=2^{-L/4}\prod_j(-1)^{b_{j+\frac12}(a_{j-\frac12}+a_{j+\frac32})}$, an MPO of bond dimension two~\cite{Aasen:2016dop, Seiberg:2023cdc, Seiberg:2024gek}. Accordingly,
\begin{equation}
    O^{(X)}\psigma^x_{j+\frac12}=\ptau^z_{j-\frac12}\ptau^z_{j+\frac32}\,O^{(X)} \; , \qquad O^{(X)}\ptau^x_{j+\frac12}=\psigma^z_{j-\frac12}\psigma^z_{j+\frac32}\,O^{(X)} \; ,
\end{equation}
so that $O^{(X)}$ maps the Ashkin--Teller chain \eqref{eq:HAT} of one sector onto that of the other sector, with the same couplings. Moreover, $O^{(X)}O^{(X)}=(1+O^{(\eta)})(1+O^{(\eta')})$ and $O^{(X)}O^{(g)}=O^{(g)}O^{(X)}=O^{(X)}$. In contrast with $\mathrm{NR}_4$, the non-invertible symmetry of the $\mathrm{NR}_1$ chain is thus a genuine Kramers--Wannier operator.

\section{A universal SymTFT description of the lattice models}
\label{sec:universal-symtft}

In this section we give a universal SymTFT description of the lattice models of Sec.~\ref{sec:5models}. Our starting point is the two copies of the XYZ chain in $\mathrm{NR}_5$ for even $L$. The same XYZ Hamiltonian acts in each of the two sectors of $\mathrm{NR}_5$, while $\mathrm{NR}_6$ has a single copy. What distinguishes the two sectors, and why can changing the module category remove one copy while preserving the local interactions? We use the condensation interfaces in the Hasse diagram of~\cite{Bhardwaj:2024qrf} and the SymTFT description of decomposition in~\cite{Perez-Lona:2025ncg,Lin:2025oml}. In this picture a bulk line can give a topological local operator that distinguishes the copies. We first identify the two bulk theories, their interface and the symmetry boundaries. We then specify the physical boundary that carries the XYZ interactions and recover the five lattice models by gauging.

\paragraph{The two SymTFTs and the interface.}
The larger bulk is the 3D SymTFT with category of lines $\mathcal Z(\mathrm{Rep}(D_8))$. Here $\mathcal Z(\mathcal C)$ denotes the Drinfeld centre of the fusion category $\mathcal C$. By Morita equivalence, $\mathcal Z(\mathrm{Rep}(D_8))\simeq\mathcal Z(\mathrm{Vec}_{D_8})$ as braided categories, so we may describe this bulk as untwisted Dijkgraaf--Witten theory with gauge group $D_8$~\cite{DijkgraafWitten1990}. Write $z=r^2$ for the central element of order two and $\pi:D_8\to V=D_8/\langle z\rangle$ for the quotient. Then $V\simeq\mathbb Z_2\times\mathbb Z_2$, and its character group $\widehat V$ is the group $G$ of invertible objects in Sec.~\ref{sec:RepD8}. The four one-dimensional representations are trivial on $z$, whereas the two-dimensional representation on a lattice site has $X(z)=-\mathbf 1_X$. Let $m_z=(z,\mathbbm{1})$ denote the line carrying magnetic flux $z$ and no electric charge. Taking an electric line in representation $\rho$ around $m_z$ acts by $\rho(z)$, giving $+1$ for each one-dimensional representation and $-1$ for $X$.

The line $m_z$ is a boson with $m_z^2=\mathbbm{1}$. Condensing the algebra $A=\mathbbm{1}\oplus m_z$ allows this flux to end on a topological interface $\mathcal I_A$. Across the interface, fluxes differing by $z$ are identified and electric charges that pass through must be trivial on $z$. The smaller bulk is the untwisted $V$ gauge theory. The bulk lines after condensation form the category of local $A$-modules in $\mathcal Z(\mathrm{Rep}(D_8))$, denoted by $\mathcal Z(\mathrm{Rep}(D_8))_A^0$. Thus
\begin{equation}
  \mathcal Z(\mathrm{Rep}(D_8))^{\,0}_{A}
      \simeq \mathcal Z(\mathrm{Vec}_{V}) ,
  \qquad A=\mathbbm{1}\oplus (z,\mathbbm{1}) .
  \label{eq:symtft-condensation}
\end{equation}
$A$ is the algebra $\mathcal A_7=\mathbbm{1}\oplus e_{RGB}$ in the notation of~\cite{Bhardwaj:2024qrf}.

\begin{figure}[htbp]
\centering
\begin{tikzpicture}[x=1cm,y=1cm,font=\small]
  \fill[modulepurple!7] (0,0) rectangle (5,1.75);
  \fill[darkcyan!7] (5,0) rectangle (9.4,1.75);
  \draw[black!35] (0,0)--(9.4,0) (0,1.75)--(9.4,1.75);
  \draw[line width=1.45pt] (0,0)--(0,1.75);
  \draw[modulepurple,line width=1.45pt] (5,0)--(5,1.75);
  \draw[darkcyan,line width=1.45pt] (9.4,0)--(9.4,1.75);
  \node at (2.5,1.35) {$\mathcal Z(\mathrm{Rep}(D_8))$};
  \node at (7.2,1.35) {$\mathcal Z(\mathrm{Vec}_{V})$};
  \draw[modulepurple,line width=1.1pt] (0,.52)--(5,.52)
      node[midway,above] {$m_z$};
  \fill[modulepurple] (0,.52) circle (2pt) (5,.52) circle (2pt);
  \node[below,align=center] at (0,-.03) {symmetry boundary\\$L_{H,\psi}$};
  \node[below,align=center] at (5,-.03) {condensation interface\\$\mathcal I_A$};
  \node[below,align=center] at (9.4,-.03) {physical boundary\\XYZ chain};
\end{tikzpicture}
\caption{The interval construction. The central flux can end on the interface for every choice of symmetry boundary. When it can also end on $L_{H,\psi}$, the segment drawn on the left becomes a topological local operator upon shrinking the interval.}
\label{fig:xyz-symtft}
\end{figure}
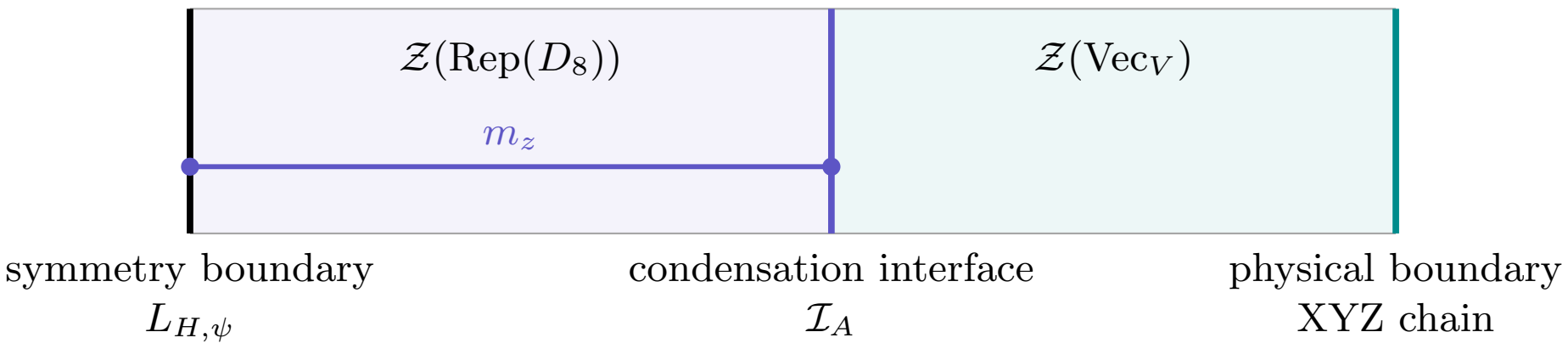

For each pair $(H,\psi)$ of Table~\ref{tab:modules}, let $L_{H,\psi}$ be the full centre of the algebra $A(H,\psi)$ in $\mathrm{Rep}(D_8)$. This Lagrangian algebra specifies the symmetry boundary on the $D_8$ side. Figure~\ref{fig:xyz-symtft} shows the geometry. We hold the interface and the physical boundary on the $V$ side fixed throughout.

\paragraph{Symmetry boundaries and decomposition.}
Lines on the symmetry boundary specified by $L_{H,\psi}$ form the dual category $\mathcal C^*_{\mathcal M}$ of $\mathcal M=\mathcal M(H,\psi)$, with $\mathcal C=\mathrm{Rep}(D_8)$. The eleven choices give three fusion categories in the same Morita equivalence class. Table~\ref{tab:xyz-lagrangians} identifies the algebras in the Hasse diagram. We use $V_t=\langle z,t\rangle$ for $t=s,rs$ and $K_t=\langle\pi(t)\rangle\subset V$ for $t=r,s,rs$.

\begin{table}[htbp]
\centering
\renewcommand{\arraystretch}{1.17}
\begin{tabular}{l l l l}
\hline
Graph & $(H,\psi)$ & Lagrangian algebra & Boundary lines $\mathcal C^*_{\mathcal M}$\\
\hline
$\mathrm{NR}_1$ & $D_8$ & $\mathcal A_{33}$ & $\mathrm{Rep}(D_8)$\\
$\mathrm{NR}_3$ & $\langle r\rangle,\,V_s,\,V_{rs}$ & $\mathcal A_{28},\,\mathcal A_{29},\,\mathcal A_{31}$ & $\mathrm{Vec}_{D_8}$\\
$\mathrm{NR}_4$ & $D_{8,*},\,\langle s\rangle,\,\langle rs\rangle$ & $\mathcal A_{34},\,\mathcal A_{35},\,\mathcal A_{36}$ & $\mathrm{Rep}(D_8)$\\
$\mathrm{NR}_5$ & $\langle z\rangle$ & $\mathcal A_{37}$ & $\mathrm{Vec}_{\mathbb Z_2^3}^{\omega}$\\
$\mathrm{NR}_6$ & $\{e\},\,V_{s,*},\,V_{rs,*}$ & $\mathcal A_{27},\,\mathcal A_{30},\,\mathcal A_{32}$ & $\mathrm{Vec}_{D_8}$\\
\hline
\end{tabular}
\caption{Symmetry boundaries of the larger SymTFT. The subgroup pairs and the Lagrangian algebras correspond in the order shown. The numbering follows Tables~2 and~3 of~\cite{Bhardwaj:2024qrf} with $a=r$ and $x=s$. A star denotes the nontrivial class in $H^2(H,U(1))$, and $\omega$ is the associator class of Table~\ref{tab:modules}.}
\label{tab:xyz-lagrangians}
\end{table}

To determine the number of copies, consider which lines in $A$ also admit a vacuum endpoint on $L_{H,\psi}$~\cite{Bhardwaj:2024qrf,Perez-Lona:2025ncg,Lin:2025oml}. In the gauge description $m_z$ can end there if $z\in H$ and its endpoint carries trivial $H$ charge. A residual gauge transformation $h\in H$ acts on the endpoint by the discrete torsion phase $\psi(z,h)/\psi(h,z)$. Thus the precise condition is
\begin{equation}
 m_z\subset L_{H,\psi}
 \quad\Longleftrightarrow\quad
 z\in H\quad\text{and}\quad \psi(z,h)=\psi(h,z)\quad\text{for all }h\in H .
 \label{eq:symtft-endpoint}
\end{equation}
When this holds, the segment in Fig.~\ref{fig:xyz-symtft} gives a point operator $Q$ with $Q^2=1$. Its two idempotents $(1\pm Q)/2$ select the two summands of the theory. This occurs for $\mathrm{NR}_1$, $\mathrm{NR}_3$ and $\mathrm{NR}_5$. For $\mathrm{NR}_4$ and $\mathrm{NR}_6$ the vacuum line is the only common summand and the interface produces a single copy. The endpoint criterion counts the summands. To identify the Hamiltonian in each one we now specify the dynamics on the other end of the interval.

\subsection{The XYZ physical boundary}
\label{subsec:symtft-physical}

We take the physical boundary on the $V$ side of the interface to be the single XYZ chain $T$ of \eqref{eq:HXYZ}, coupled to the restriction of the bulk $V$ gauge field. For a periodic chain of even length $L$, we construct this coupling microscopically to define the partition function in a fixed background $V$ gauge field. Each spin carries the representation $X$ of $D_8$, in which $z$ acts by $-\mathbf{1}$. Given $a\in V$, either lift $\widetilde a\in D_8$ therefore gives the same action on spin operators by conjugation, although the matrix $u_a=X(\widetilde a)$ acting on a spin state depends on the lift. Pairing sites $2j-1$ and $2j$ removes this sign. On each cell the matrix $w_a=u_a\otimes u_a$ defines a linear representation of $V$, with decomposition
\begin{equation}
 W=X\otimes X
   \simeq \mathbbm{1}\oplus\eta\oplus\eta'\oplus\eta\eta'
   \simeq \mathbb C[V].
 \label{eq:symtft-cell}
\end{equation}
In the basis of Sec.~\ref{subsec:RepD8data}, the reflections $s$ and $rs$ act by $\psigma^z$ and $\psigma^x$, respectively. The four Bell states of \eqref{eq:NR6-P-e} are simultaneous eigenstates of $\psigma^z\otimes\psigma^z$ and $\psigma^x\otimes\psigma^x$, one for each character of $V$ in \eqref{eq:symtft-cell}. Keeping all four states retains the full Hilbert space of each pair. For odd $L$ the pairing leaves one unpaired $X$ carrying the projective action of $V$.

The physical boundary must also specify the interaction between neighboring cells. Let $p_\chi$ project $X\otimes X$ onto the character $\chi$ in \eqref{eq:symtft-cell}. On a bond inside a cell the corresponding operator is $p_\chi\in\mathrm{End}_V(W)$. On the bond joining the second spin of one cell to the first spin of the next it is
\begin{equation}
 \mathbf{1}_X\otimes p_\chi\otimes\mathbf{1}_X
       \ \in\ \mathrm{End}_V(W\otimes W).
 \label{eq:symtft-crossing-bond}
\end{equation}
Both expressions carry precisely the coefficient of the original fusion channel in the Hamiltonian. In particular, \eqref{eq:symtft-crossing-bond} also gives the bond between the last cell and the first. For a spatial gauge holonomy $a$ we put the twist on this closing bond, conjugating the operator on spin $1$ by $u_a$.

The same pairing has a direct interpretation in the path basis of Sec.~\ref{sec:5models}. For a module category $\mathcal M$, fix the simple labels $\mathfrak m,\mathfrak m'$ at the two ends of a cell. Summing over the intermediate simple label $\mathfrak n$ gives the recoupling
\begin{equation}
 \bigoplus_{\mathfrak n\in\mathrm{Irr}(\mathcal M)}
 \mathrm{Hom}_{\mathcal M}(\mathfrak m',X\rhd\mathfrak n)\otimes
 \mathrm{Hom}_{\mathcal M}(\mathfrak n,X\rhd\mathfrak m)
 \ \simeq\
 \mathrm{Hom}_{\mathcal M}(\mathfrak m',W\rhd\mathfrak m).
 \label{eq:symtft-cell-paths}
\end{equation}
The map composes the two intertwiners and applies the module associator. It is unitary in the orthonormal fusion bases used for the projectors. Applying it around the circle rewrites the chain on the restriction of $\mathcal M$ to $\mathrm{Rep}(V)\subset\mathrm{Rep}(D_8)$. Thus each choice of symmetry boundary evaluates the same local operators on its own space of paths.

For the periodic XYZ chain $T$ with Hamiltonian $H$ in \eqref{eq:HXYZ}, the partition function at inverse temperature $\beta$ is $Z_T=\mathrm{Tr}(e^{-\beta H})$. Now fix a spatial twist $a\in V$ and a temporal twist $b\in V$. The spatial twist changes the closing bond of $H$, giving the Hamiltonian $H(a)$. The temporal twist leaves $H(a)$ unchanged and inserts the symmetry operator $U_b$ in the trace. The partition function in this background is
\begin{equation}
 Z_T(a,b)=\mathrm{Tr}_{W^{\otimes L/2}}\!
       \left(U_b e^{-\beta H(a)}\right),
 \qquad U_b=w_b^{\otimes L/2}=u_b^{\otimes L}.
 \label{eq:symtft-twisted-trace}
\end{equation}
Here $a$ and $b$ are the holonomies of the background $V$ gauge field around the spatial and Euclidean time cycles, respectively; $Z_T(e,e)=Z_T$ is the untwisted partition function. These sixteen amplitudes contain the dependence on the XYZ couplings. Gluing a symmetry boundary to the other side of the interface specifies which holonomies to sum over and with which phases.

\subsection{Reconstructing the lattice models by gauging}
\label{subsec:symtft-gauging}

We now keep the XYZ physical boundary fixed and choose the symmetry boundary labelled by $(H,\psi)$. For this boundary we gauge $H$: we sum the XYZ partition function over flat $H$ gauge fields with the discrete torsion phases determined by $\psi$. A temporal insertion $b\in H$ sends a spatial twist $a\in H$ to $bab^{-1}$, so it contributes to the trace in the $a$-twisted sector only if $ab=ba$. The corresponding twists of the XYZ chain are $\pi(a),\pi(b)\in V$. Thus the partition function for even $L$ is
\begin{equation}
  Z_{H,\psi}=\frac{1}{|H|}\!
  \sum_{\substack{a,b\in H\\ab=ba}}
  \epsilon_\psi(a,b)\,Z_T\bigl(\pi(a),\pi(b)\bigr),
  \qquad
  \epsilon_\psi(a,b)=\frac{\psi(a,b)}{\psi(b,a)} .
  \label{eq:symtft-gauging-torus}
\end{equation}
The sum over $b$ imposes Gauss' law in the sector twisted by $a$. The factor $\epsilon_\psi$ specifies the charge selected by that projection.

For $\mathrm{NR}_6$ with $H=\{e\}$, we recover the periodic chain $T$ of \eqref{eq:HXYZ}. For $\mathrm{NR}_5$ with $H=\langle z\rangle$, all four pairs of holonomies reach the physical boundary as $(e,e)$. Dividing by $|\langle z\rangle|=2$ gives $2Z_T(e,e)$. The two copies can be distinguished locally on the lattice. In $\mathrm{NR}_5$, the label $\mathfrak m_{j+1/2}$ on a link is a character of $\langle z\rangle$. Its value on $z$ changes sign across each site since $X(z)=-\mathbf1_X$. Hence
\begin{equation}
  Q=(-1)^j\,\mathfrak m_{j+1/2}(z),\qquad
  \Pi_\pm=\tfrac12(1\pm Q)
  \label{eq:symtft-universe-projectors}
\end{equation}
are independent of the link used to define them. The local operator $Q$ represents the central flux line stretched between the symmetry boundary and the interface. The projectors $\Pi_\pm$ select the sectors with $Q=\pm1$. In each sector the local fusion projectors act as in $\mathrm{NR}_6$, so the Hamiltonian restricts to $H_{\rm XYZ}$. The full Hamiltonian is therefore $H_{\mathrm{NR}_5}=H_{\rm XYZ}\oplus H_{\rm XYZ}$. Translation by one site exchanges $\Pi_+$ and $\Pi_-$.

Table~\ref{tab:symtft-reconstruction} gives the result for all eleven boundaries. For $K\subset V$, $(T/K)_\alpha$ denotes the gauging with discrete torsion $\alpha$, with the subscript omitted for trivial torsion. We denote by $\nu$ the nontrivial class in $H^2(V,U(1))$ carried by a single spin. For the three untwisted $\mathrm{NR}_3$ boundaries, every pair of holonomies in $K_t$ has four commuting lifts. The normalisation in \eqref{eq:symtft-gauging-torus} then gives two copies of $T/K_t$.

To see what changes for a starred boundary, set $\chi_\psi(h)=\epsilon_\psi(z,h)$. Replacing $a$ by $za$ multiplies the summand by $\chi_\psi(b)$, so the sum over lifts projects $b$ to $\ker\chi_\psi$, and likewise for $a$. In the double cover $D_{16}\to D_8$ representing the starred class, a lift of $z$ commutes with lifted rotations and has commutator equal to the nontrivial covering transformation with any lifted reflection. Thus the surviving image is $K_r$ for $D_{8,*}$ and the trivial group for either $V_{t,*}$~\cite{Robbins:2020msp}.

\begin{table}[htbp]
\centering
\begin{tabular}{c l l l}
\hline
Graph & Boundary $(H,\psi)$ & Effective gauging & Chain per copy\\
\hline
$\mathrm{NR}_6$ & $\{e\},\, V_{s,*},\, V_{rs,*}$ & $T$ & XYZ\\
$\mathrm{NR}_5$ & $\langle z\rangle$ & $T\oplus T$ & XYZ\\
$\mathrm{NR}_4$ & $D_{8,*},\,\langle s\rangle,\,\langle rs\rangle$ & $T/K_t$, $t=r,s,rs$ & Ising zig-zag\\
$\mathrm{NR}_3$ & $\langle r\rangle,\,V_s,\,V_{rs}$ & $(T/K_t)\oplus(T/K_t)$, $t=r,s,rs$ & Ising zig-zag\\
$\mathrm{NR}_1$ & $D_8$ & $(T/V)_0\oplus(T/V)_\nu$ & Ashkin--Teller\\
\hline
\end{tabular}
\caption{The five lattice models obtained from a common XYZ physical boundary on an even periodic chain. In each of the two rows with cyclic gaugings the three choices of $t$ follow the order of the three boundaries. A star denotes the nontrivial cocycle on the indicated subgroup.}
\label{tab:symtft-reconstruction}
\end{table}

The two starred $\mathrm{NR}_6$ entries give the same periodic XYZ chain at the same $r_i$. To compare with the spin bases in \eqref{eq:NR6-epsilon}, interchange the $x$ and $y$ axes of $T$ for $V_{s,*}$, and cycle $x\to z\to y\to x$ for $V_{rs,*}$. In each case a further rotation by $\pi$ about $z$ on every even site changes the signs of the $xx$ and $yy$ bonds. This gives the respective coefficient triples $(r_2,r_3,r_4)$ and $(r_2,-r_4,-r_3)$ of Sec.~\ref{subsec:NR6}.

For $D_{8,*}$, the sum over lifts reduces \eqref{eq:symtft-gauging-torus} to the gauging of $K_r\subset V$ in the XYZ chain. Its generator has lift $X(r)=-\mathrm{i}\psigma^y$, so the operators $A_j=(-1)^j\psigma_j^y$ obey $\prod_j A_j=U_{\pi(r)}$ for even $L$. Introduce dual link Pauli matrices $X_{j+1/2},Z_{j+1/2}$ by the Kramers--Wannier relations
\begin{equation}
 X_{j+1/2}=\psigma^z_j\psigma^z_{j+1},\qquad
 A_j=Z_{j-1/2}Z_{j+1/2},
\end{equation}
with the seam fixed by the spatial holonomy. The bond $-\psigma^y_j\psigma^y_{j+1}=A_jA_{j+1}$ maps to $Z_{j-1/2}Z_{j+3/2}$. The $zz$ bond gives the transverse field and the $xx$ bond, the product of the other two signed bonds, gives $Z_{j-1/2}X_{j+1/2}Z_{j+3/2}$. Their coefficients are $r_2,r_4,-r_3$, respectively. With the constant $r_2$ per bond this gives \eqref{eq:Hzz}. The same construction for $K_s$ and $K_{rs}$ gauges the $z$ and $x$ spin axes, respectively. In the order of the next-nearest-neighbour, field and three-spin terms, the channel labels are $(\eta',\eta\eta',\eta)$ for $K_s$ and $(\eta\eta',\eta',\eta)$ for $K_{rs}$, in agreement with \eqref{eq:NR4-epsilon} for each single or doubled chain.

For the regular boundary $H=D_8$, a pair $g,h\in V$ has commuting lifts precisely when $\epsilon_\nu(g,h)=1$. In that case it has four pairs of lifts. Its coefficient in \eqref{eq:symtft-gauging-torus} is therefore $(1+\epsilon_\nu(g,h))/4$. This gives the sum of the two full orbifolds in the last row of Table~\ref{tab:symtft-reconstruction}, in agreement with~\cite{Robbins:2020msp}.

To identify the local Hamiltonian in the first orbifold, resolve the $V$ charge of each cell in the simultaneous eigenbasis of its $xx$ and $zz$ bonds. In the gauged chain this charge is the difference of the characters on the neighboring links. Label a link character by two Ising spins $\psigma_\ell,\ptau_\ell$ and write $B^\sigma_\ell=\psigma^z_\ell\psigma^z_{\ell+1}$ and $B^\tau_\ell=\ptau^z_\ell\ptau^z_{\ell+1}$. For example, the $zz$ bond inside the cell measures $B^\sigma_\ell$, and the $xx$ bond measures $B^\sigma_\ell B^\tau_\ell$. In the link basis of Sec.~\ref{sec:5models}, the same two bonds across cells shift the shared character by $\ptau_\ell^x$ and $\psigma_\ell^x\ptau_\ell^x$, respectively. The $yy$ bond is minus the product of the $xx$ and $zz$ bonds in either case. These measurements and shifts give the last two rows of \eqref{eq:dualitytable}. Weighting the $xx$, $yy$ and $zz$ bonds by $(-r_3,-r_2,r_4)$ and adding the constant $2r_2$ per cell gives \eqref{eq:HAT}.

Finally, the two torsion choices give the same periodic Ashkin--Teller spectrum. In the sector of spatial twist $g$, let $\mathsf T_g$ translate by one site and then act on the spin at the seam by $u_g$ to return the seam to its original bond. Homogeneity gives $[\mathsf T_g,H(g)]=0$. Since the single spin carries the projective representation of $V$ with class $\nu$, its commutator with the temporal insertion gives~\cite{YaoOshikawa2021}
\begin{equation}
  \mathsf T_g U_h\mathsf T_g^{-1}=\epsilon_\nu(g,h)U_h .
\end{equation}
Thus $\mathsf T_g$ sends the invariant states at each energy to the states of charge $\epsilon_\nu(g,\cdot)$ at the same energy. These are precisely the two Gauss projections of the two orbifolds. This identifies the exchange of the two Ashkin--Teller sectors under one-site translation in the lattice construction.

\paragraph{Odd circumference.}
The role of even $L$ is to make the $V$ action linear. For an odd ring one can keep the unpaired $X$ of Sec.~\ref{subsec:symtft-physical} at the seam and use its $D_8$ action. Indeed, composing the intertwiners along a closed path in \eqref{globalhilbertspace} gives, for either parity,
\begin{equation}
 \mathcal H_{H,\psi}(L)\simeq
 \bigoplus_{\rho\in\mathrm{Irr}_\psi(H)}
 \mathrm{Hom}_{H}\!\left(\rho,X^{\otimes L}\otimes\rho\right)
 \simeq
 \left(X^{\otimes L}\otimes\mathbb C_\psi[H]\right)^H .
 \label{eq:symtft-lifted-hilbert}
\end{equation}
Here $\rho$ runs over the irreducible $\psi$-projective representations, and $H$ acts by conjugation on its twisted group algebra $\mathbb C_\psi[H]\simeq\bigoplus_\rho\mathrm{End}(\rho)$. In the basis of group elements the conjugation projection gives the commuting-pair sum in \eqref{eq:symtft-gauging-torus}, now with temporal insertion $X(b)^{\otimes L}$ and spatial twist $\pi(a)$ on the closing bond. For odd $L$ and $z\in H$, replacing $b$ by $zb$ changes the sign of the trace. Whenever \eqref{eq:symtft-endpoint} holds, the discrete torsion phase is unchanged, so the two contributions cancel. Equivalently $z$ acts as $-1$ on the space before projection in \eqref{eq:symtft-lifted-hilbert}. This accounts for the empty odd-length periodic path spaces of $\mathrm{NR}_1$, $\mathrm{NR}_3$ and $\mathrm{NR}_5$. The other two rows retain $2^L$ states as in Sec.~\ref{sec:5models}. For a starred subgroup containing $z$, these states come from spatial holonomies with $\epsilon_\psi(a,z)=-1$.

\section{Conclusion and outlook}
\label{sec:conclusion}

In this article we have constructed elliptic integrable lattice models from the data of a fusion category and its module categories. For $\mathcal{C}=\mathrm{Rep}(D_8)\simeq\mathrm{TY}(\mathbb{Z}_2\times\mathbb{Z}_2,\chi_a,+1)$, the eleven indecomposable module categories give rise to five classes of quantum chains, distinguished by the fusion graph of the non-invertible object $X$ (Table~\ref{tab:modules} and Fig.~\ref{fig:five-V-graphs}). Independently of the module category, the fusion-channel projectors furnish a representation of the coupled TL algebra $\mathrm{cTL}(L,\mathbb{Z}_2\times\mathbb{Z}_2,\chi_a)$, and the corresponding statement holds, up to a reflection of the chain, for $\mathrm{TY}(G,\chi,+1)$ with an arbitrary finite Abelian group $G$ (App.~\ref{app:TYandcTL}). The central result is the elliptic Baxterisation of this algebra (Sec.~\ref{subsec:ellipticsolution}): the $\check{R}$-matrix \eqref{eq:Rcheck-epsilon}, whose weights are those of the eight-vertex model, satisfies the Yang--Baxter equation as an identity in the algebra, and therefore in all of its representations. In the five classes of representations provided by the module categories, it yields the spin-$\frac12$ XYZ chain, the fully anisotropic Ising zig-zag chain and the fully anisotropic Ashkin--Teller model, together with doubled versions of these chains. These models furnish representations of the same algebra and are related by dualities that correspond to changing the module category, while their symmetry operators form the respective dual categories. As a by-product, we have identified explicitly the fully anisotropic Ashkin--Teller model at $\mu=\frac{3\pi}{4}$ with the four-state Kashiwara--Miwa model (App.~\ref{app:KMmodel}), see also~\cite{AnglesdAuriac:2002}.

Our results suggest several directions for future work.

\paragraph{Other Tambara--Yamagami categories.} Since the projectors of $\mathrm{TY}(G,\chi,+1)$ furnish a representation of the coupled TL algebra associated with $(G,\chi)$ for any finite Abelian group $G$, it is natural to ask for which pairs $(G,\chi)$ this algebra admits a Baxterisation beyond the trigonometric one inherited from its Temperley--Lieb quotients, and whether the resulting models are related to known $\mathbb{Z}_N$-symmetric integrable models. The equivalence with the Kashiwara--Miwa model found here at a special value of the crossing parameter points in this direction. Elliptic $sl(n)$ generalisations of Kashiwara--Miwa type have recently been obtained from the root-of-unity limit of the lens elliptic gamma function solution of the star-star relation~\cite{Yamazaki:2026lens}, which also include the broken $\mathbb{Z}_N$ model of Quano and Fujii~\cite{Quano1993YangBaxter}. In the trigonometric limit, these elliptic weights reduce to an $sl(n)$ analogue of the Fateev--Zamolodchikov model, while the $sl(n)$ chiral Potts model arises from a different trigonometric limit, in which the background variables are shifted proportionally to the modular parameter~\cite[Secs.~7.1--7.3]{Yamazaki:2026lens}; see~\cite{Kels:2017vbc} for the corresponding solution of the Yang--Baxter equation at roots of unity, \cite{Yamazaki:2018wkw} for a review of the gauge/YBE correspondence underlying these solutions, and~\cite{Moosavian:2025gcp} for generalised chiral Potts models from gauge theory. It would be interesting to see whether these models also admit a description in terms of coupled TL algebras and fusion-category symmetries. It would also be interesting to treat the Tambara--Yamagami categories with Frobenius--Schur indicator $-1$, such as $\mathrm{Rep}(Q_8)$, which is expected to play a role with open boundaries, and those associated with the bicharacter $\chi_b$.

\paragraph{Symmetry operators and dualities.} The matrix product operators of Sec.~\ref{sec:buildingmodels} commute with $\check{R}_j(u)$ for every value of the spectral parameter, and hence with all the operators built from it, such as the Hamiltonian \eqref{eq:Hint} and the transfer matrices $t(u)$ of Sec.~\ref{sec:baxterization}. It would be worthwhile to work out explicitly the symmetry operators of the dual categories for the eleven module categories, the duality operators intertwining the five models~\cite{Lootens:2021tet, Lootens:2022avn}, and their interplay with the integrable structure, e.g.~with the $Q$-operators and the functional relations of the eight-vertex model~\cite{Baxter1972a, Baxter1982}.

\paragraph{Topological holography.} In the SymTFT description~\cite{Ji:2019jhk, Kong:2020cie, Chatterjee:2022kxb, Freed2022, Bhardwaj:2024kvy}, the module categories of $\mathrm{Rep}(D_8)$ correspond to the topological boundary conditions of the Drinfeld centre $\mathcal{Z}(\mathrm{Rep}(D_8))$. With the physical boundary of Sec.~\ref{subsec:symtft-physical} in hand, one can ask how the $S_3$ action \eqref{eq:S3} lifts to defects of the full interval construction and how these defects act along the elliptic family.

\paragraph{Open boundaries.} We have considered periodic chains. For open chains, integrability requires boundary $K$-matrices solving the reflection equation~\cite{Cherednik:1984vvp, Sklyanin:1988yz}. It would be interesting to construct such solutions within (a boundary extension of) the coupled TL algebra, and to understand which boundary conditions are compatible with the fusion-category symmetry along the elliptic family.

\paragraph{Spectrum and continuum limit.} The gauging construction determines which sectors of the XYZ chain contribute to the periodic spectrum of each model, but not the energy levels within those sectors. The methods of the eight-vertex model could be used to compute these levels and compare their scaling limits with the non-critical orbifolds of~\cite{Fendley:1989vt}. For example, the periodic Ising zig-zag chain obtained by gauging $K_r$ receives contributions from both the untwisted and the $K_r$-twisted XYZ sectors. Near the XXZ line, the proposed two-folded sine-Gordon description of the XYZ chain~\cite{KlassenMelzer1993} could be used to identify which kink states survive the $K_r$ projection in each sector.

\section*{Acknowledgements}

Y.M. would like to thank Paul Fendley, Hosho Katsura and Eric Vernier for their valuable discussions and constant encouragement. 
The work of Y.M., Y.S., M.Y. and Y.Z.\ was supported by the World Premier International Research Center Initiative (WPI), MEXT, Japan. The research of M.Y. was also supported in part by JSPS KAKENHI Grant No. 23K25865; JST, Japan (CREST Grant No. JPMJCR26XA, Moonshot R\&D Grant No. JPMJMS256E); and IBM-UTokyo-sponsored research. Y.M. has received support under the Major Research Program of PSL Research University ``Statistical Physics and Mathematics'' launched by PSL Research University and implemented by ANR with the references ANR-10-IDEX-0001. Y. S. has received suppport under the GSGC program of the University of Tokyo.
The work of Y.Z.\ is funded by the European Union (ERC, SymQuaG, 101163591).

We acknowledge the use of GPT 6 Astra, Claude Fable 5.2 and Claude Opus 5.5 to assist with proofreading the manuscript. The authors of this paper are ordered alphabetically.

\appendix
\emergencystretch=1.5em

\section{\texorpdfstring{Module categories of $\mathrm{Rep}(D_8)$: explicit data}{Module categories of Rep(D8): explicit data}}
\label{app:modulecats}

This appendix contains the explicit data behind the results summarised in Sec.~\ref{sec:RepD8}. For each pair $(H,\psi)$ in Table~\ref{tab:modules}, we give a representative algebra object $A(H,\psi)$, the simple objects of the module category $\mathcal{M}(H,\psi)$, the action of the simple objects of $\mathrm{Rep}(D_8)$ on them, and the left module $F$-matrices ${^\rhd F}_{XX\mathfrak{m}}^{\mathfrak{n}}$ that enter the projectors \eqref{eq:projectormatrixelements}. In this appendix, $\mathsf{G}$ denotes a finite group, which we eventually specialise to $D_8$, whereas $G=\mathbb{Z}_2\times\mathbb{Z}_2$ is the group of invertible objects of $\mathrm{Rep}(D_8)$.

\subsection{Conventions for representations}
\label{app:repconventions}

For a representation $R$ of $\mathsf{G}$ on an $n$-dimensional space $V$, we write $R[v_0,\ldots,v_{n-1}]$ to specify a chosen ordered orthonormal basis. The matrix $\Pi(g)$ of $g\in\mathsf{G}$ is defined by $R(g)v_q=\sum_p v_p\Pi(g)_{pq}$, and we specify $R$ by $g\mapsto\Pi(g)$ for the generators $g=r,s$. We use the representations of Sec.~\ref{sec:RepD8}, with matrices
\begin{equation}
\begin{split}
    & \mathbbm{1}[v_\mathbbm{1}] : \quad r \mapsto +1 \, , \quad s \mapsto +1 \; . \\
    & \eta [v_\eta] : \quad r \mapsto +1 \, , \quad s \mapsto -1 \; . \\
    & \eta' [v_{\eta'}] : \quad r \mapsto -1 \, , \quad s \mapsto +1 \; . \\
    & \eta\eta' [v_{\eta \eta'}] : \quad r \mapsto -1 \, , \quad s \mapsto -1 \; . \\    
    & X [v_0,v_1] : \quad r \mapsto 
    \begin{bmatrix}
        0 & -1 \\
        1 & 0
    \end{bmatrix} 
    \, , \quad s \mapsto
    \begin{bmatrix}
        1 & 0 \\
        0 & -1 
    \end{bmatrix}
    \; . \\
\end{split}
\end{equation}
The following tensor-product decompositions specify a basis in each simple summand. The vectors in brackets give the images of its basis vectors under the splitting map; the Hermitian adjoint is the corresponding fusion map. Here $a,b,c,d\in\mathbb{Z}_2$, $\overline{a}=a+1$ in $\mathbb{Z}_2$, and juxtaposition of vectors denotes their tensor product:
\begin{equation}
\begin{split}
    \eta^a \eta'^b [f] \otimes \eta^c \eta'^d [h] = & \eta^{a + c} \eta'^{b + d} [f h] \; ; \\
    \eta^a \eta'^b [f] \otimes X [h_0 , h_1] = & X [f h_a , (-1)^{a + b} f h_{\overline{a}}] \; ; \\
    X [f_0 , f_1] \otimes  \eta^a \eta'^b [h] = & X [f_a h , (-1)^{a + b} f_{\overline{a}} h] \; ; \\
    X [f_0,f_1] \otimes X [h_0,h_1] = & \mathbbm{1} \left[\frac{1}{\sqrt{2}} (f_0 h_0 + f_1 h_1)\right] \oplus \eta \left[\frac{1}{\sqrt{2}}(f_0 h _1 - f_1 h_0)\right] \\
    & \oplus \eta' \left[\frac{1}{\sqrt{2}} ( f_0 h_0 - f_1 h_1)\right] \oplus \eta \eta' \left[\frac{1}{\sqrt{2}} (f_0 h_1 + f_1 h_0)\right] \; .
\end{split}
\end{equation}
For $\mathcal{M}(H,\psi)=\mathrm{Rep}(D_8)_{A(H,\psi)}$, the notation $M_{H,\cdots}[v_0,\ldots,v_{n-1}]$ also includes the right $A(H,\psi)$-action constructed in Sec.~\ref{subsec:modulesummary}. On each coset block, $\mathrm{End}(W)$ acts on $\mathrm{Hom}(W,V_\rho)$ by composition. In a decomposition of $a\rhd M$, the displayed bases specify splitting maps that are both $D_8$-equivariant and $A$-linear, with $A$ acting on the factor $M$. Thus a simple object of $\mathcal{M}(H,\psi)$ need not be irreducible as a $D_8$-representation. The indices on $M_{H,\cdots}$ label the representations $\rho$ used in the construction of $M_{H,\psi,\rho}$; their values are specified in each case below.

\paragraph{Action of the invertible objects.} Let $g\in G$, viewed as a one-dimensional representation of $D_8$ with character \eqref{eq:D8characters}. For $M_{H,\psi,\rho}=\mathrm{Ind}_H^{D_8}(\rho\otimes\varrho^*)$, the splitting map that sends a basis vector $v_t$ of $\mathrm{Ind}_H^{D_8}\big((g|_H\otimes\rho)\otimes\varrho^*\big)$ in the copy at the coset representative $t$ to $g(t)\,f\otimes v_t\in g\otimes M_{H,\psi,\rho}$ is $D_8$-equivariant, since $xt=t'h$ with $h\in H$ implies $g(x)g(t)=g(t')g(h)$, and commutes with the right $A$-action. It gives $g\otimes M_{H,\psi,\rho}\cong\mathrm{Ind}_H^{D_8}\big((g|_H\otimes\rho)\otimes\varrho^*\big)$. The $\psi$-projective representation $g|_H\otimes\rho$ is isomorphic to one of the representations $\rho'$ of App.~\ref{app:tencases}, through an intertwiner $\Lambda_g$. Hence
\begin{equation}
    g[f]\rhd M_{H,\psi,\rho}\big[\,\cdots,v_{t,ij},\cdots\big] = M_{H,\psi,\rho'}\Big[\,\cdots,\,g(t)\,f\sum_k(\Lambda_g)_{ki}\,v_{t,kj},\,\cdots\Big] \; ,
\label{eq:invertibleaction}
\end{equation}
where $v_{t,ij}$ corresponds to $u_i\otimes u_j^*$ in the copy at $t$. For one-dimensional $\rho$, the indices $i,j$ are absent, $\rho'=g|_H\otimes\rho$ and $\Lambda_g=1$. In each case below, we only specify $\rho'$ and $\Lambda_g$.

\subsection{\texorpdfstring{Conventions for the module $F$-symbols}{Conventions for the module F-symbols}}
\label{app:Fsymbols}

We use the convention \eqref{leftmoduleFsymbol}, which defines ${^\rhd F}_{ab\mathfrak{m}}^{\mathfrak{n}}$ by comparing the two compositions of fusion maps. To compute it from the displayed bases, fix an orthonormal basis of the representation space underlying $\mathfrak{n}$, of dimension $D$. Composing the splitting maps through $c$ or $\mathfrak{o}$ embeds its $p$th basis vector into $a\otimes b\otimes\mathfrak{m}$ as $v_p^{(c,\mathsf{i},\mathsf{j})}$ or $v_p^{(\mathfrak{o},\mathsf{k},\mathsf{l})}$, respectively. Taking the Hermitian adjoint of \eqref{leftmoduleFsymbol} gives
\begin{equation}
    v_p^{(c , \mathsf{i} , \mathsf{j})} = \sum_{\mathfrak{o} , \mathsf{k} , \mathsf{l}} \overline{\left(^\rhd F_{a b \mathfrak{m}}^\mathfrak{n} \right)_{c , \mathsf{i} , \mathsf{j}}^{\mathfrak{o} , \mathsf{k} , \mathsf{l}}} \, v_p^{(\mathfrak{o} , \mathsf{k} , \mathsf{l})} \, , \qquad p = 0 , \cdots , D - 1 \; ,
\end{equation}
where the overline denotes complex conjugation. The same coefficients relate the vectors for every $p$, since the two sets of splitting maps have the same simple source $\mathfrak{n}$. Equivalently, each matrix element is the inner product $\langle v_p^{(c,\mathsf{i},\mathsf{j})},v_p^{(\mathfrak{o},\mathsf{k},\mathsf{l})}\rangle$, with the inner product antilinear in the first argument. The orthonormality of the splitting bases makes the $F$-matrices unitary.

For $a=b=X$, the decomposition $X\otimes X=\bigoplus_{c\in G}c$ is multiplicity-free, and each invertible object $c$ sends a simple module object to a simple object. Thus the rows of ${^\rhd F}_{XX\mathfrak{m}}^{\mathfrak{n}}$ are labelled by the admissible $c\in G$ satisfying $c\rhd\mathfrak{m}\cong\mathfrak{n}$; the indices $\mathsf{i},\mathsf{j}$ are omitted. A column records the two successive fusions $X\rhd\mathfrak{m}\to\mathfrak{o}$ and $X\rhd\mathfrak{o}\to\mathfrak{n}$. For the ten cases in App.~\ref{app:tencases}, we abbreviate $(\mathfrak{o},\mathsf{k},\mathsf{l})$ to $(\mathsf{k},\mathsf{l})$ using the following labels.

For $\mathrm{NR}_5$ and $\mathrm{NR}_6$, $X\rhd\mathfrak{m}$ consists of two copies of a single simple object. The labels $\uparrow,\downarrow$ distinguish these copies and give the basis of the two-dimensional multiplicity space used in Sec.~\ref{sec:5models}.

For $\mathrm{NR}_3$ and $\mathrm{NR}_4$, $X\rhd\mathfrak{m}$ has two distinct simple summands, each with multiplicity one. The labels $+,-$ distinguish these summands, not multiplicity indices for a fixed summand. In the cases $\langle s\rangle,\langle rs\rangle$ and $D_{8,*}$, $+$ preserves $\sigma$ and $-$ changes it. For $H=\langle r\rangle$, $+$ sends $k$ to $k+1$ and $-$ sends it to $k-1$. For $H=\langle r^2,s\rangle,\langle r^2,rs\rangle$ with trivial cocycle, both channels change $\sigma_1$, while $+$ preserves $\sigma_2$ and $-$ changes it. All binary labels are understood modulo two.

For fixed outer labels $\mathfrak{m},\mathfrak{n}$, these channel labels determine the omitted intermediate object $\mathfrak{o}$. We therefore write the matrix elements as $\left({^\rhd F}_{XX\mathfrak{m}}^{\mathfrak{n}}\right)_c^{(\mathsf{k},\mathsf{l})}$, with the row and column order specified after each matrix below. The regular module category is treated separately in App.~\ref{subsubsec: D8 case}, where the column label $\mathfrak{o}$ is retained.

In the lattice notation of Sec.~\ref{sec:buildingmodels}, $\mathsf{k}$ labels the fusion at site $j+1$ and $\mathsf{l}$ that at site $j$, with outer link labels $\mathfrak{m}_{j-\frac12}=\mathfrak{n}$ and $\mathfrak{m}_{j+\frac32}=\mathfrak{m}$. The projector onto the channel $c$ follows from \eqref{eq:projectormatrixelements}:
\begin{equation}
    \big\langle (\mathsf{k}',\mathsf{l}') \big| P_j^{(c)} \big| (\mathsf{k},\mathsf{l}) \big\rangle = \overline{\left({^\rhd F}_{X X \mathfrak{m}}^{\mathfrak{n}}\right)_c^{(\mathsf{k}' , \mathsf{l}')}}\, \left({^\rhd F}_{X X \mathfrak{m}}^{\mathfrak{n}}\right)_c^{(\mathsf{k} , \mathsf{l})} \; .
\label{eq:PfromF}
\end{equation}
The expressions for the projectors given in Sec.~\ref{sec:5models} follow from \eqref{eq:PfromF} and from the $F$-matrices listed below.

\subsection{\texorpdfstring{The ten module categories with $(H,\psi)\neq(D_8,1)$}{The ten module categories with (H,psi) different from (D8,1)}}
\label{app:tencases}

\paragraph{\texorpdfstring{$\{e\}$ case}{{e} case}} \label{paragraph: e}

This module category is $\mathcal{M}=\mathrm{Vec}$. It belongs to the class $\mathrm{NR}_6$, with $\mathfrak{m}=M_{\{e\}}$ and $g_{\mathcal{M}}=\eta$.

The cosets with respect to $\{e\}$ are $\{e \{e\} , r \{e\} , r^2 \{e\} , r^3 \{e\} , s \{e\} , rs \{e\} , r^2 s \{e\} , r^3 s\{e\}\}$. The trivial subgroup $\{e\}$ only has the trivial representation, which induces the representation underlying $A$, and also the only simple object in the module category:
\begin{equation}
    M_{\{e\}} [v_e , v_r , v_{r^2} , v_{r^3} , v_{s} , v_{rs} , v_{r^2 s} , v_{r^3 s}] : \quad r \mapsto 
    \begin{bmatrix}
        E_1 & \mathrm{O} \\
        \mathrm{O} & E_1
    \end{bmatrix}
    \, , \quad s \mapsto
    \begin{bmatrix}
        \mathrm{O} & E_2 \\
        E_2 & \mathrm{O}
    \end{bmatrix}
    \; ,
\end{equation}
with
\begin{equation*}
    E_1 :=
    \begin{bmatrix}
        0 & 0 & 0 & 1 \\
        1 & 0 & 0 & 0 \\
        0 & 1 & 0 & 0 \\
        0 & 0 & 1 & 0 \\
    \end{bmatrix}
    \, , \quad E_2 : = 
    \begin{bmatrix}
        1 & 0 & 0 & 0 \\
        0 & 0 & 0 & 1 \\
        0 & 0 & 1 & 0 \\
        0 & 1 & 0 & 0 
    \end{bmatrix}
    \; .
\end{equation*}
The invertible objects act as in \eqref{eq:invertibleaction}. Since $H=\{e\}$, every $g\in G$ fixes $M_{\{e\}}$, and the signs $g(t)$, $t=r^k,r^ks$, follow from \eqref{eq:D8characters}. The object $X$ acts as
\begin{equation}
\begin{split}
    & X[f_0 , f_1] \rhd M_{\{e\}} [v_e , v_r , v_{r^2} , v_{r^3} , v_{s} , v_{rs} , v_{r^2 s} , v_{r^3 s}] \\
    & \quad = M_{\{e\}}^\uparrow [ f_0 v_e , f_1 v_r , - f_0 v_{r^2} , - f_1 v_{r^3} , f_0 v_s , f_1 v_{rs} , - f_0 v_{r^2 s} , - f_1 v_{r^3 s}] \\
    & \qquad \oplus M_{\{e\}}^\downarrow [f_1 v_e , - f_0 v_r , - f_1 v_{r^2} , f_0 v_{r^3} , -f_1 v_s , f_0 v_{rs} , f_1 v_{r^2 s} , - f_0 v_{r^3 s}] \; ,
\end{split}
\end{equation}
where $\uparrow$ and $\downarrow$ label the two fusion channels, i.e.~a basis of the two-dimensional multiplicity space.

The left module $F$-matrix is
\begin{equation}
    {^\rhd F}_{X X M_{\{e\}}}^{M_{\{e\}}} = 
    \begin{bmatrix}
        \frac{1}{\sqrt{2}} & 0 & 0 & \frac{1}{\sqrt{2}} \\
        0 & - \frac{1}{\sqrt{2}} & \frac{1}{\sqrt{2}} & 0 \\
        \frac{1}{\sqrt{2}} & 0 & 0 & - \frac{1}{\sqrt{2}} \\
        0 & \frac{1}{\sqrt{2}} & \frac{1}{\sqrt{2}} & 0 
    \end{bmatrix} \; .
\end{equation}
The rows of the matrix are labelled with $c = \mathbbm{1} , \eta , \eta' , \eta \eta'$ and the columns are labelled with $(\mathsf{k} , \mathsf{l}) = (\uparrow , \uparrow) , (\uparrow , \downarrow) , (\downarrow , \uparrow) , (\downarrow , \downarrow)$.

\paragraph{\texorpdfstring{$\langle r^2 \rangle$ case}{<r2> case}} \label{paragraph: r2 case}

This is the unique module category of the class $\mathrm{NR}_5$, with $\mathfrak{m}_\sigma=M_{\langle r^2 \rangle , \sigma}$.

The cosets with respect to $\langle r^2 \rangle$ are $ \{e \langle r^2 \rangle,r \langle r^2 \rangle,s \langle r^2 \rangle,rs \langle r^2 \rangle\}$. The subgroup $\langle r^2 \rangle$ has two one-dimensional irreducible representations sending $r^2$ to $+1$ and $-1$, respectively. They induce the two simple objects in the module category:
\begin{equation}
    M_{\langle r^2 \rangle , \sigma} [v_e , v_r , v_s , v_{rs}] : \quad r \mapsto
    \begin{bmatrix}
        0 & (-1)^\sigma & 0 & 0 \\
        1 & 0 & 0 & 0 \\
        0 & 0 & 0 & (-1)^\sigma \\
        0 & 0 & 1 & 0 
    \end{bmatrix}
    \, , \quad s \mapsto
    \begin{bmatrix}
        0 & 0 & 1 & 0 \\
        0 & 0 & 0 & (-1)^\sigma \\
        1 & 0 & 0 & 0 \\
        0 & (-1)^\sigma & 0 & 0 
    \end{bmatrix}
    \; , \\    
\end{equation}
where $\sigma = 0 , 1$. The object $M_{\langle r^2 \rangle , 0}$ is the underlying representation of the algebra object. The invertible objects act as in \eqref{eq:invertibleaction}. Since every $g\in G$ is trivial on $r^2$, the invertible objects fix $M_{\langle r^2\rangle,\sigma}$. The object $X$ acts as
\begin{equation}
\begin{split}
    X[f_0 , f_1] \rhd M_{\langle r^2 \rangle , \sigma} [v_e , v_r , v_s , v_{rs}] & = M_{\langle r^2 \rangle , \overline{\sigma}}^\uparrow [f_0 v_e , f_1 v_r , f_0 v_s , f_1 v_{rs}] \oplus M_{\langle r^2 \rangle , \overline{\sigma}}^\downarrow [f_1 v_e , - f_0 v_r , - f_1 v_s , f_0 v_{rs}] \; ,
\end{split}
\end{equation}
 where $\overline{\sigma}$ stands for $\sigma + 1$ in $\mathbb{Z}_2$.

 The left module $F$-matrices are
 \begin{equation}
    {^\rhd F}_{X  X  M_{\langle r^2 \rangle , \sigma}}^{M_{\langle r^2 \rangle , \sigma}} = 
    \begin{bmatrix}
        \frac{1}{\sqrt{2}} & 0 & 0 & \frac{1}{\sqrt{2}} \\
        0 & -\frac{1}{\sqrt{2}} & \frac{1}{\sqrt{2}} & 0 \\
        \frac{1}{\sqrt{2}} & 0 & 0 & -\frac{1}{\sqrt{2}} \\
        0 & \frac{1}{\sqrt{2}} & \frac{1}{\sqrt{2}} & 0 
    \end{bmatrix} \; .
\end{equation}
The rows of the matrix are labelled with $c = \mathbbm{1} , \eta , \eta' , \eta \eta'$ and the columns are labelled with $(\mathsf{k} , \mathsf{l}) = (\uparrow , \uparrow) , (\uparrow , \downarrow) , (\downarrow , \uparrow) , (\downarrow , \downarrow)$.

\paragraph{\texorpdfstring{$\langle s \rangle$ case}{<s> case}} \label{paragraph: s case}

This module category belongs to the class $\mathrm{NR}_4$, with $\mathfrak{m}_\sigma=M_{\langle s \rangle , \sigma}$ and $g_{\mathcal{M}}=\eta'$.

The cosets with respect to $\langle s \rangle$ are $\{e \langle s \rangle , r \langle s \rangle , r^2 \langle s \rangle , r^3 \langle s \rangle\}$. The subgroup $\langle s \rangle$ has two one-dimensional irreducible representations sending $s$ to $+1$ and $-1$, respectively, inducing the two simple objects in the module category:
\begin{equation}
    M_{\langle s \rangle , \sigma} [v_e , v_r , v_{r^2} , v_{r^3}] : \quad r \mapsto
    \begin{bmatrix}
        0 & 0 & 0 & 1 \\
        1 & 0 & 0 & 0 \\
        0 & 1 & 0 & 0 \\
        0 & 0 & 1 & 0 
    \end{bmatrix}
    \, , \quad s \mapsto (-1)^\sigma
    \begin{bmatrix}
        1 & 0 & 0 & 0 \\
        0 & 0 & 0 & 1 \\
        0 & 0 & 1 & 0 \\
        0 & 1 & 0 & 0
    \end{bmatrix}
    \; .
\end{equation}
The object $M_{\langle s \rangle , 0}$ is the underlying representation of the algebra object. The invertible objects act as in \eqref{eq:invertibleaction}. Since $\eta(s)=\eta\eta'(s)=-1$ and $\eta'(s)=1$, the objects $\eta$ and $\eta\eta'$ map $M_{\langle s\rangle,\sigma}$ to $M_{\langle s\rangle,\overline{\sigma}}$, while $\eta'$ fixes it. The object $X$ acts as
\begin{equation}
\begin{split}
    X[f_0 , f_1] \rhd M_{\langle s \rangle , \sigma} [v_e , v_r , v_{r^2} , v_{r^3}] & = M_{\langle s \rangle , \sigma} [f_0 v_e , f_1 v_r , - f_0 v_{r^2} , - f_1 v_{r^3} ] \oplus M_{\langle s \rangle , \overline{\sigma}} [f_1 v_e , - f_0 v_r , - f_1 v_{r^2} , f_0 v_{r^3}] \; . 
\end{split}
\end{equation}

The left module $F$-matrices are
\begin{equation}
    {^\rhd F}_{X X M_{\langle s \rangle , \sigma}}^{M_{\langle s \rangle , \sigma}} = 
    \begin{bmatrix}
        \frac{1}{\sqrt{2}} & \frac{1}{\sqrt{2}} \\
        \frac{1}{\sqrt{2}} & -\frac{1}{\sqrt{2}}
    \end{bmatrix} \, , \quad {^\rhd F}_{X X M_{\langle s \rangle , \sigma}}^{M_{\langle s \rangle , \overline{\sigma}}} =
    \begin{bmatrix}
        -\frac{1}{\sqrt{2}} & \frac{1}{\sqrt{2}} \\
        \frac{1}{\sqrt{2}} & \frac{1}{\sqrt{2}}
    \end{bmatrix}
    \; .
\end{equation}
In the first matrix, the rows are labelled with $c = \mathbbm{1} , \eta'$, and the columns are labelled with $(\mathsf{k} , \mathsf{l}) = (+ , +) , (- , -)$. In the second matrix, the rows are labelled with $c = \eta , \eta\eta'$, and the columns are labelled with $(\mathsf{k} , \mathsf{l}) = (+ , -) , (- , +)$.

\paragraph{\texorpdfstring{$\langle r s \rangle$ case}{<rs> case}} \label{paragraph: rs case}

This module category belongs to the class $\mathrm{NR}_4$, with $\mathfrak{m}_\sigma=M_{\langle r s \rangle , \sigma}$ and $g_{\mathcal{M}}=\eta\eta'$.

The cosets with respect to $\langle rs \rangle$ are $\{e \langle rs \rangle , r \langle rs \rangle , r^2 \langle rs \rangle , r^3 \langle rs \rangle\}$. The subgroup $\langle rs \rangle$ has two one-dimensional irreducible representations sending $rs$ to $+1$ and $-1$, respectively, inducing the two simple objects in the module category:
\begin{equation}
    M_{\langle rs \rangle , \sigma} [v_e , v_r , v_{r^2} , v_{r^3}] : \quad r \mapsto
    \begin{bmatrix}
        0 & 0 & 0 & 1 \\
        1 & 0 & 0 & 0 \\
        0 & 1 & 0 & 0 \\
        0 & 0 & 1 & 0 
    \end{bmatrix}
    \, , \quad s \mapsto (-1)^\sigma
    \begin{bmatrix}
        0 & 0 & 0 & 1 \\
        0 & 0 & 1 & 0 \\
        0 & 1 & 0 & 0 \\
        1 & 0 & 0 & 0
    \end{bmatrix} \; .
\end{equation}
The object $M_{\langle r s \rangle , 0}$ is the underlying representation of the algebra object. The invertible objects act as in \eqref{eq:invertibleaction}. Since $\eta(rs)=\eta'(rs)=-1$ and $\eta\eta'(rs)=1$, the objects $\eta$ and $\eta'$ map $M_{\langle rs\rangle,\sigma}$ to $M_{\langle rs\rangle,\overline{\sigma}}$, while $\eta\eta'$ fixes it. The object $X$ acts as
\begin{equation}
\begin{split}
    & X [f_0 , f_1] \rhd M_{\langle rs \rangle , \sigma} [v_e , v_r , v_{r^2} , v_{r^3}] \\
    & \quad = M_{\langle r s \rangle , \sigma} \left[ \frac{1}{\sqrt{2}} (f_0 + f_1) v_e , - \frac{1}{\sqrt{2}} (f_0 - f_1) v_r , - \frac{1}{\sqrt{2}} (f_0 + f_1) v_{r^2} , \frac{1}{\sqrt{2}} (f_0 - f_1) v_{r^3}\right] \\
    & \qquad \oplus M_{\langle r s \rangle , \overline{\sigma}} \left[\frac{1}{\sqrt{2}} (f_0 - f_1) v_e , \frac{1}{\sqrt{2}} (f_0 + f_1) v_r , - \frac{1}{\sqrt{2}} (f_0 - f_1) v_{r^2} , - \frac{1}{\sqrt{2}} (f_0 + f_1) v_{r^3}\right] \; .
\end{split}
\end{equation}

The left module $F$-matrices are
\begin{equation}
    {^\rhd F}_{X X M_{\langle r s \rangle , \sigma}}^{M_{\langle r s \rangle , \sigma}} = 
    \begin{bmatrix}
        \frac{1}{\sqrt{2}} & \frac{1}{\sqrt{2}} \\
        \frac{1}{\sqrt{2}} & - \frac{1}{\sqrt{2}}
    \end{bmatrix} 
    \, , \quad {^\rhd F}_{X X M_{\langle r s \rangle , \sigma}}^{M_{\langle r s \rangle , \overline{\sigma}}} = 
    \begin{bmatrix}
         \frac{1}{\sqrt{2}} & -  \frac{1}{\sqrt{2}} \\
          \frac{1}{\sqrt{2}} &  \frac{1}{\sqrt{2}}
    \end{bmatrix} \; .
\end{equation}
In the first matrix, the rows are labelled with $c = \mathbbm{1} , \eta \eta'$, and the columns are labelled with $(\mathsf{k} , \mathsf{l}) = (+ , +) , (- , -)$. In the second matrix, the rows are labelled with $c = \eta , \eta'$, and the columns are labelled with $(\mathsf{k} , \mathsf{l}) = (+ , -) , (- , +)$.

\paragraph{\texorpdfstring{$\langle r \rangle$ case}{<r> case}} \label{paragraph: r case}

This module category belongs to the class $\mathrm{NR}_3$, with $\mathfrak{m}_k=M_{\langle r \rangle , k}$ and $g_{\mathcal{M}}=\eta$.

The cosets with respect to $\langle r \rangle$ are $\{e \langle r \rangle , s \langle r \rangle\}$. The subgroup $\langle r \rangle$ has four one-dimensional irreducible representations implemented as $r \mapsto \exp (k \pi \mathrm{i} / 2)$, each labelled as $k$ with $k \in \mathbb{Z}_4$. The four simple objects in the module category are:
\begin{equation}
    M_{\langle r \rangle , k} : \quad r \mapsto 
    \begin{bmatrix}
        \exp (k \pi \mathrm{i} /2) & 0 \\
        0 & \exp (- k \pi \mathrm{i} /2)
    \end{bmatrix}
    \, , \quad s \mapsto 
    \begin{bmatrix}
        0 & 1 \\
        1 & 0 
    \end{bmatrix}
    \; . 
\end{equation}
The object $M_{\langle r \rangle , 0}$ is the underlying representation of the algebra object. The invertible objects act as in \eqref{eq:invertibleaction}. Since $\eta(r)=1$ and $\eta'(r)=\eta\eta'(r)=-1$, the object $\eta$ fixes $M_{\langle r\rangle,k}$, while $\eta'$ and $\eta\eta'$ map it to $M_{\langle r\rangle,k+2}$. The object $X$ acts as
\begin{equation}
\begin{split}
    X [f_0 , f_1] \rhd M_{\langle r \rangle , k} [v_e , v_s] = & \, M_{\langle r \rangle , k-1} \left[\frac{1}{\sqrt{2}} (f_0 + \mathrm{i} f_1) v_e , \frac{1}{\sqrt{2}} (f_0 - \mathrm{i} f_1) v_s\right] \\
    & \oplus M_{\langle r \rangle , k+1} \left[\frac{1}{\sqrt{2}} (f_0 - \mathrm{i} f_1) v_e , \frac{1}{\sqrt{2}} (f_0 + \mathrm{i} f_1) v_s\right] \; .
\end{split}
\end{equation}

The left module $F$-matrices are 
\begin{equation}
    {^\rhd F}_{X X M_{\langle r \rangle , k}}^{M_{\langle r \rangle , k}} = 
    \begin{bmatrix}
        \frac{1}{\sqrt{2}} & \frac{1}{\sqrt{2}} \\
        -\frac{\mathrm{i}}{\sqrt{2}} & \frac{\mathrm{i}}{\sqrt{2}}
    \end{bmatrix}
    \, , \quad {^\rhd F}_{X X M_{\langle r \rangle , k}}^{M_{\langle r \rangle , k+2}} = 
    \begin{bmatrix}
        \frac{1}{\sqrt{2}} & \frac{1}{\sqrt{2}} \\
        -\frac{\mathrm{i}}{\sqrt{2}} & \frac{\mathrm{i}}{\sqrt{2}}
    \end{bmatrix}
    \; . 
\end{equation}
In the first matrix, the rows are labelled with $c = \mathbbm{1} , \eta$, and the columns are labelled with $(\mathsf{k} , \mathsf{l}) = (+ , -) , (- , +)$. In the second matrix, the rows are labelled with $c = \eta' , \eta \eta'$, and the columns are labelled with $(\mathsf{k} , \mathsf{l}) = (+ , +) , (- , -)$.

\paragraph{\texorpdfstring{$\langle r^2 , s \rangle$ case}{<r2,s> case}} \label{paragraph: r2,s case}

This module category belongs to the class $\mathrm{NR}_3$, with $\mathfrak{m}_{\sigma_1+2\sigma_2}=M_{\langle r^2 , s \rangle , (\sigma_1 , \sigma_2)}$ and $g_{\mathcal{M}}=\eta'$.

The cosets with respect to $\langle r^2 , s \rangle$ are $\{e \langle r^2 , s \rangle , r \langle r^2 , s \rangle\}$. The subgroup $\langle r^2 , s \rangle$ has four one-dimensional irreducible representations implemented as $r^2 \mapsto (-1)^{\sigma_1}$ and $s \mapsto (-1)^{\sigma_2}$, each labelled as $(\sigma_1 , \sigma_2)$ with $\sigma_{1 , 2} \in \{0 , 1\}$. The four simple objects in the module category are:
\begin{equation}
    M_{\langle r^2 , s \rangle , (\sigma_1 , \sigma_2)} [v_e , v_r] :\quad r \mapsto 
    \begin{bmatrix}
        0 & (-1)^{\sigma_1} \\
        1 & 0
    \end{bmatrix}
    \, , \quad s \mapsto (-1)^{\sigma_2}
    \begin{bmatrix}
        1 & 0 \\
        0 & (-1)^{\sigma_1}
    \end{bmatrix}
    \; . 
\end{equation}
The object $M_{\langle r^2 , s \rangle , (0 , 0)}$ is the underlying representation of the algebra object. The invertible objects act as in \eqref{eq:invertibleaction}. Since all $g\in G$ are trivial on $r^2$, and $\eta(s)=\eta\eta'(s)=-1$, $\eta'(s)=1$, the objects $\eta$ and $\eta\eta'$ map $M_{\langle r^2,s\rangle,(\sigma_1,\sigma_2)}$ to $M_{\langle r^2,s\rangle,(\sigma_1,\overline{\sigma_2})}$, while $\eta'$ fixes it. The object $X$ acts as
\begin{equation}
\begin{split}
    X[f_0 , f_1] \rhd M_{\langle r^2 , s \rangle , (\sigma_1 , \sigma_2)} [v_e , v_r] & = M_{\langle r^2 , s \rangle , (\overline{\sigma_1} , \sigma_2)} [f_0 v_e , f_1 v_r] \oplus M_{\langle r^2 , s \rangle , (\overline{\sigma_1} , \overline{\sigma_2})} [f_1 v_e , - f_0 v_r] \; . 
\end{split}
\end{equation}

The left module $F$-matrices are
\begin{equation}
    {^\rhd F}_{X X M_{\langle r^2 , s \rangle , (\sigma_1 , \sigma_2)}}^{M_{\langle r^2 , s \rangle , (\sigma_1 , \sigma_2)}} = 
    \begin{bmatrix}
        \frac{1}{\sqrt{2}} & \frac{1}{\sqrt{2}} \\
        \frac{1}{\sqrt{2}} & - \frac{1}{\sqrt{2}}
    \end{bmatrix} 
    \, , \quad {^\rhd F}_{X X M_{\langle r^2 , s \rangle , (\sigma_1 , \sigma_2)}}^{M_{\langle r^2 , s \rangle , (\sigma_1 , \overline{\sigma_2})}} = 
    \begin{bmatrix}
        -\frac{1}{\sqrt{2}} & \frac{1}{\sqrt{2}} \\
        \frac{1}{\sqrt{2}} & \frac{1}{\sqrt{2}}       
    \end{bmatrix}
    \; .
\end{equation}
In the first matrix, the rows are labelled with $c = \mathbbm{1} , \eta'$, and the columns are labelled with $(\mathsf{k} , \mathsf{l}) = (+ , +) , (- , -)$. In the second matrix, the rows are labelled with $c = \eta , \eta \eta'$, and the columns are labelled with $(\mathsf{k} , \mathsf{l}) = (+ , -), (- , +)$.

\paragraph{\texorpdfstring{$\langle r^2 , r s \rangle$ case}{<r2,rs> case}} \label{paragraph: r2,rs case}

This module category belongs to the class $\mathrm{NR}_3$, with $\mathfrak{m}_{\sigma_1+2\sigma_2}=M_{\langle r^2 , r s \rangle , (\sigma_1 , \sigma_2)}$ and $g_{\mathcal{M}}=\eta\eta'$.

The cosets with respect to $\langle r^2 , r s \rangle$ are $\{e \langle r^2 , r s \rangle , r \langle r^2 , r s \rangle \}$. The subgroup $\langle r^2 , r s \rangle$ has four one-dimensional irreducible representations implemented as $r^2 \mapsto (-1)^{\sigma_1}$ and $r s \mapsto (-1)^{\sigma_2}$, each labelled as $(\sigma_1 , \sigma_2)$ with $\sigma_{1,2} \in \{0 , 1\}$. The four simple objects in the module category are:
\begin{equation}
    M_{\langle r^2 , r s \rangle , (\sigma_1 , \sigma_2)} [v_e , v_r] : \quad r \mapsto
    \begin{bmatrix}
        0 & (-1)^{\sigma_1} \\
        1 & 0
    \end{bmatrix}
    \, , \quad s \mapsto (-1)^{\sigma_1 + \sigma_2}
    \begin{bmatrix}
        0 & 1 \\
        1 & 0
    \end{bmatrix}
    \; . 
\end{equation}
The object $M_{\langle r^2 , r s \rangle , (0 , 0)}$ is the underlying representation of the algebra object. The invertible objects act as in \eqref{eq:invertibleaction}. Since all $g\in G$ are trivial on $r^2$, and $\eta(rs)=\eta'(rs)=-1$, $\eta\eta'(rs)=1$, the objects $\eta$ and $\eta'$ map $M_{\langle r^2,rs\rangle,(\sigma_1,\sigma_2)}$ to $M_{\langle r^2,rs\rangle,(\sigma_1,\overline{\sigma_2})}$, while $\eta\eta'$ fixes it. The object $X$ acts as
\begin{equation}
\begin{split}
    X [f_0 , f_1] \rhd M_{\langle r^2 , r s \rangle , (\sigma_1 , \sigma_2)} [v_e , v_r] = & \, M_{\langle r^2 , r s \rangle , (\overline{\sigma_1} , \sigma_2)} \left[\frac{1}{\sqrt{2}} (f_0 + f_1) v_e , - \frac{1}{\sqrt{2}} (f_0 - f_1) v_r\right] \\
    & \oplus M_{\langle r^2 , r s \rangle , (\overline{\sigma_1} , \overline{\sigma_2})} \left[\frac{1}{\sqrt{2}} (f_0 - f_1) v_e , \frac{1}{\sqrt{2}} (f_0 + f_1) v_r\right] \; .
\end{split}
\end{equation}

The left module $F$-matrices are
\begin{equation}
    {^\rhd F}_{X X M_{\langle r^2 , r s \rangle , (\sigma_1 , \sigma_2)}}^{M_{\langle r^2 , r s \rangle , (\sigma_1 , \sigma_2)}} =
    \begin{bmatrix}
        \frac{1}{\sqrt{2}} & \frac{1}{\sqrt{2}} \\
        \frac{1}{\sqrt{2}} & - \frac{1}{\sqrt{2}}
    \end{bmatrix}
    \, , \quad {^\rhd F}_{X X M_{\langle r^2 , r s \rangle , (\sigma_1 , \sigma_2)}}^{M_{\langle r^2 , r s \rangle , (\sigma_1 , \overline{\sigma_2})}} =
    \begin{bmatrix}
        \frac{1}{\sqrt{2}} & - \frac{1}{\sqrt{2}} \\
        \frac{1}{\sqrt{2}} & \frac{1}{\sqrt{2}}
    \end{bmatrix}
    \; .
\end{equation}
In the first matrix, the rows are labelled with $c = \mathbbm{1} , \eta \eta'$, and the columns are labelled with $(\mathsf{k} , \mathsf{l}) = (+ , +) , (- , -)$. In the second matrix, the rows are labelled with $c = \eta , \eta'$, and the columns are labelled with $(\mathsf{k} , \mathsf{l}) = (+ , -) , (- , +)$.

\paragraph{\texorpdfstring{$\langle r^2 , s\rangle_*$ case}{<r2,s>* case}} \label{paragraph: r2,s * case}

This module category belongs to the class $\mathrm{NR}_6$, with $\mathfrak{m}=M_{\langle r^2 , s \rangle , \psi}$ and $g_{\mathcal{M}}=\eta\eta'$.

The cosets with respect to $\langle r^2 , s \rangle$ are $\{ e \langle r^2 , s \rangle , r \langle r^2 , s \rangle \}$. The irreducible projective representation of $\langle r^2 , s \rangle$ is 
\begin{equation}
    \rho_{\langle r^2 , s \rangle , \psi} [u_0 , u_1] : \quad e \mapsto
    \begin{bmatrix}
        1 & 0 \\
        0 & 1 
    \end{bmatrix} \, , \quad r^2 \mapsto 
    \begin{bmatrix}
        0 & 1 \\
        1 & 0 
    \end{bmatrix} \, , \quad s \mapsto
    \begin{bmatrix}
        1 & 0 \\
        0 & -1 
    \end{bmatrix} \, , \quad r^2 s \mapsto 
    \begin{bmatrix}
        0 & -1 \\
        1 & 0
    \end{bmatrix} \; .
\end{equation}
Its dual representation is 
\begin{equation}
    \left(\rho_{\langle r^2 , s \rangle , \psi}\right)^* [u_0^* , u_1^*] : \quad e \mapsto
    \begin{bmatrix}
        1 & 0 \\
        0 & 1 
    \end{bmatrix} \, , \quad r^2 \mapsto 
    \begin{bmatrix}
        0 & 1 \\
        1 & 0 
    \end{bmatrix} \, , \quad s \mapsto
    \begin{bmatrix}
        1 & 0 \\
        0 & -1 
    \end{bmatrix} \, , \quad r^2 s \mapsto 
    \begin{bmatrix}
        0 & -1 \\
        1 & 0
    \end{bmatrix} \; .
\end{equation}
Their tensor product is a linear representation.
\begin{equation}
    \rho_{\langle r^2 , s \rangle , \psi} \otimes \left(\rho_{\langle r^2 , s \rangle , \psi}\right)^* [u_{0 0} , u_{0 1} , u_{1 0} , u_{1 1}] : \quad r^2 \mapsto
    \begin{bmatrix}
        0 & 0 & 0 & 1 \\
        0 & 0 & 1 & 0 \\
        0 & 1 & 0 & 0 \\
        1 & 0 & 0 & 0 
    \end{bmatrix} \, , \quad s \mapsto
    \begin{bmatrix}
        1 & 0 & 0 & 0 \\
        0 & -1 & 0 & 0 \\
        0 & 0 & -1 & 0 \\
        0 & 0 & 0 & 1 
    \end{bmatrix} \; .
\end{equation}
The tensor product induces the simple object in the module category.
\begin{equation}
    M_{\langle r^2 ,s \rangle , \psi} [v_{e , 0 0} , v_{e , 0 1} , v_{e , 1 0} , v_{e , 1 1} , v_{r , 0 0} , v_{r , 0 1} , v_{r , 1 0} , v_{r , 1 1}] : \quad r \mapsto 
    \begin{bmatrix}
        \mathrm{O} & P_1 \\
        I & \mathrm{O}
    \end{bmatrix} \, , \quad s \mapsto
    \begin{bmatrix}
        P_2 & \mathrm{O} \\
        \mathrm{O} & P_3
    \end{bmatrix} \; ,
\end{equation}
with 
\begin{equation}\label{auxP}
    P_1 :=
    \begin{bmatrix}
        0 & 0 & 0 & 1 \\
        0 & 0 & 1 & 0 \\
        0 & 1 & 0 & 0 \\
        1 & 0 & 0 & 0
    \end{bmatrix} \, , \quad P_2 :=
    \begin{bmatrix}
        1 & 0 & 0 & 0 \\
        0 & -1 & 0 & 0 \\
        0 & 0 & -1 & 0 \\
        0 & 0 & 0 & 1 
    \end{bmatrix} \, , \quad P_3 :=
    \begin{bmatrix}
        0 & 0 & 0 & 1 \\
        0 & 0 & -1 & 0 \\
        0 & -1 & 0 & 0 \\
        1 & 0 & 0 & 0 
    \end{bmatrix} \; ,
\end{equation}
which is also the underlying representation of the algebra object. The invertible objects act as in \eqref{eq:invertibleaction}; they fix $M_{\langle r^2,s\rangle,\psi}$, with $\Lambda_{\eta'}=1$ and $\Lambda_{\eta}=\Lambda_{\eta\eta'}=\rho_{\langle r^2,s\rangle,\psi}(r^2)$, which exchanges $u_0$ and $u_1$. The object $X$ acts as
\begin{equation}
\begin{split}
    & X [f_0 , f_1] \rhd M_{\langle r^2 , s \rangle , \psi} [v_{e , 0 0} , v_{e , 0 1} , v_{e , 1 0} , v_{e , 1 1} , v_{r , 0 0} , v_{r , 0 1} , v_{r , 1 0} , v_{r , 1 1}] \\
    & \quad = M_{\langle r^2 , s \rangle , \psi}^\uparrow [f_0 v_{e , 0 0} , f_0 v_{e , 0 1} , - f_0 v_{e , 1 0} , - f_0 v_{e , 1 1} , f_1 v_{r , 0 0} , f_1 v_{r , 0 1} , - f_1 v_{r , 1 0} , - f_1 v_{r , 1 1}] \\
    & \qquad \oplus M_{\langle r^2 , s \rangle , \psi}^\downarrow [f_1 v_{e , 10} , f_1 v_{e , 1 1} , - f_1 v_{e , 0 0} , -f_1 v_{e , 0 1} , - f_0 v_{r , 1 0} , - f_0 v_{r , 1 1} , f_0 v_{r , 0 0} , f_0 v_{r , 0 1}] \; .
\end{split}
\end{equation}

The left module $F$-matrix is
\begin{equation}
    {^\rhd F}_{X X M_{\langle r^2 , s \rangle , \psi}}^{M_{\langle r^2 , s \rangle , \psi}} = 
    \begin{bmatrix}
        \frac{1}{\sqrt{2}} & 0 & 0 & - \frac{1}{\sqrt{2}} \\
        0 & \frac{1}{\sqrt{2}} & \frac{1}{\sqrt{2}} & 0 \\
        \frac{1}{\sqrt{2}} & 0 & 0 & \frac{1}{\sqrt{2}} \\
        0 & - \frac{1}{\sqrt{2}} & \frac{1}{\sqrt{2}} & 0 
    \end{bmatrix} \; .
\end{equation}
The rows are labelled with $c = \mathbbm{1} , \eta , \eta' , \eta \eta'$ and the columns are labelled with $(\mathsf{k} , \mathsf{l}) = (\uparrow , \uparrow) , (\uparrow , \downarrow) , (\downarrow , \uparrow) , (\downarrow , \downarrow)$.

\paragraph{\texorpdfstring{$\langle r^2 , r s \rangle_*$ case}{<r2,rs>* case}} \label{paragraph: r2,rs * case}

This module category belongs to the class $\mathrm{NR}_6$, with $\mathfrak{m}=M_{\langle r^2 , r s \rangle , \psi}$ and $g_{\mathcal{M}}=\eta'$.

The cosets with respect to $\langle r^2 , r s \rangle$ are $\{e \langle r^2 , r s \rangle , r \langle r^2 , r s \rangle\}$. The irreducible projective representation of $\langle r^2 , r s \rangle$ is
\begin{equation}
    \rho_{\langle r^2 , r s \rangle , \psi} [u_0 , u_1] : \quad e \mapsto
    \begin{bmatrix}
        1 & 0 \\
        0 & 1 
    \end{bmatrix} \, , \quad r^2 \mapsto 
    \begin{bmatrix}
        0 & 1 \\
        1 & 0
    \end{bmatrix} \, , \quad r s \mapsto
    \begin{bmatrix}
        1 & 0 \\
        0 & -1 
    \end{bmatrix} \, , \quad r^3 s \mapsto
    \begin{bmatrix}
        0 & -1 \\
        1 & 0
    \end{bmatrix} \; .
\end{equation}
Its dual representation is
\begin{equation}
    \left(\rho_{\langle r^2 , r s \rangle , \psi} \right)^* [u_0^* , u_1^*] : \quad e \mapsto
    \begin{bmatrix}
        1 & 0 \\
        0 & 1 
    \end{bmatrix} \, , \quad r^2 \mapsto
    \begin{bmatrix}
        0 & 1 \\
        1 & 0
    \end{bmatrix} \, , \quad r s \mapsto 
    \begin{bmatrix}
        1 & 0 \\
        0 & -1 
    \end{bmatrix} \, , \quad r^3 s \mapsto
    \begin{bmatrix}
        0 & -1 \\
        1 & 0
    \end{bmatrix} \; .
\end{equation}
Their tensor product is a linear representation.
\begin{equation}
    \rho_{\langle r^2 , r s \rangle , \psi} \otimes \left(\rho_{\langle r^2 , r s \rangle , \psi}\right)^* [u_{0 0} , u_{0 1} , u_{1 0} , u_{1 1}] : \quad r^2 \mapsto
    \begin{bmatrix}
        0 & 0 & 0 & 1 \\
        0 & 0 & 1 & 0 \\
        0 & 1 & 0 & 0 \\
        1 & 0 & 0 & 0
    \end{bmatrix} \, , \quad r s \mapsto
    \begin{bmatrix}
        1 & 0 & 0 & 0 \\
        0 & -1 & 0 & 0 \\
        0 & 0 & -1 & 0 \\
        0 & 0 & 0 & 1
    \end{bmatrix} \; .
\end{equation}
The tensor product induces the simple object in the module category.
\begin{equation}
    M_{\langle r^2 , r s \rangle , \psi} [v_{e , 0 0} , v_{e , 0 1} , v_{e , 1 0} , v_{e , 1 1} , v_{r , 0 0} , v_{r , 0 1} , v_{r , 1 0} , v_{r , 1 1}] : \quad r \mapsto 
    \begin{bmatrix}
        \mathrm{O} & P_1 \\
        I & \mathrm{O}
    \end{bmatrix} \, , \quad s \mapsto
    \begin{bmatrix}
        \mathrm{O} & P_3 \\
        P_3 & \mathrm{O}
    \end{bmatrix} \; ,
\end{equation}
with $P_1$ and $P_3$ defined in \eqref{auxP}, which is also the underlying representation of the algebra object. The invertible objects act as in \eqref{eq:invertibleaction}; they fix $M_{\langle r^2,rs\rangle,\psi}$, with $\Lambda_{\eta\eta'}=1$ and $\Lambda_{\eta}=\Lambda_{\eta'}=\rho_{\langle r^2,rs\rangle,\psi}(r^2)$, which exchanges $u_0$ and $u_1$. The object $X$ acts as
\begin{equation}
\begin{split}
    & X [f_0 , f_1] \rhd M_{\langle r^2 , r s \rangle , \psi} [v_{e , 0 0} , v_{e , 0 1} , v_{e , 1 0} , v_{e , 1 1} , v_{r , 0 0} , v_{r , 0 1} , v_{r , 1 0} , v_{r , 1 1}] \\
    & \quad = M_{\langle r^2 , r s \rangle , \psi}^\uparrow \left[
    \begin{aligned}
        & \frac{1}{\sqrt{2}} (f_0 + f_1) v_{e , 0 0} , \frac{1}{\sqrt{2}} (f_0 + f_1) v_{e , 0 1} , \frac{1}{\sqrt{2}} (- f_0 - f_1) v_{e , 1 0} , \frac{1}{\sqrt{2}} (- f_0 - f_1) v_{e , 1 1} , \\
        & \frac{1}{\sqrt{2}} (- f_0 + f_1) v_{r , 0 0} , \frac{1}{\sqrt{2}} (- f_0 + f_1) v_{r , 0 1} , \frac{1}{\sqrt{2}} (f_0 - f_1) v_{r , 1 0} , \frac{1}{\sqrt{2}} (f_0 - f_1) v_{r , 1 1}
    \end{aligned}
    \right] \\
    & \qquad \oplus M_{\langle r^2 , r s \rangle , \psi}^\downarrow \left[
    \begin{aligned}
        & \frac{1}{\sqrt{2}} (f_0 - f_1) v_{e , 1 0} , \frac{1}{\sqrt{2}} (f_0 - f_1) v_{e , 1 1} , \frac{1}{\sqrt{2}} (- f_0 + f_1) v_{e , 0 0} , \frac{1}{\sqrt{2}} (- f_0 + f_1) v_{e , 0 1} , \\
        & \frac{1}{\sqrt{2}} (f_0 + f_1) v_{r , 1 0} , \frac{1}{\sqrt{2}} (f_0 + f_1) v_{r , 1 1} , \frac{1}{\sqrt{2}} (- f_0 - f_1) v_{r , 0 0} , \frac{1}{\sqrt{2}} (- f_0 - f_1) v_{r , 0 1}
    \end{aligned}
    \right] \; .
\end{split}
\end{equation}

The left module $F$-matrix is 
\begin{equation}
    {^\rhd F}_{X X M_{\langle r^2 , r s \rangle , \psi}}^{M_{\langle r^2 , r s \rangle , \psi}} =
    \begin{bmatrix}
        \frac{1}{\sqrt{2}} & 0 & 0 & - \frac{1}{\sqrt{2}} \\
        0 & - \frac{1}{\sqrt{2}} & - \frac{1}{\sqrt{2}} & 0 \\
        0 & - \frac{1}{\sqrt{2}} & \frac{1}{\sqrt{2}} & 0 \\
        \frac{1}{\sqrt{2}} & 0 & 0 & \frac{1}{\sqrt{2}}
    \end{bmatrix} \; .
\end{equation}
The rows are labelled with $c = \mathbbm{1} , \eta , \eta' , \eta \eta'$ and the columns are labelled with $(\mathsf{k} , \mathsf{l}) = (\uparrow , \uparrow) , (\uparrow , \downarrow) , (\downarrow , \uparrow) , (\downarrow , \downarrow)$.

\paragraph{\texorpdfstring{$D_{8 , *}$ case}{D8,* case}} \label{paragraph: D8* case}

This module category belongs to the class $\mathrm{NR}_4$, with $\mathfrak{m}_\sigma=M_{D_8 , \psi , \sigma}$ and $g_{\mathcal{M}}=\eta$.

There is only one coset, i.e. $e D_8$. We define $\omega = \exp (\pi \mathrm{i} /4)$, the two irreducible projective representations of $D_8$ are 
\begin{equation}
\begin{split}
    \rho_{D_8 , \psi , \sigma} [u_0 , u_1] : \quad & e \mapsto
    \begin{bmatrix}
        1 & 0 \\
        0 & 1 
    \end{bmatrix} \, , \quad r \mapsto (-1)^\sigma
    \begin{bmatrix}
        \omega & 0 \\
        0 & \omega^{-1}
    \end{bmatrix} \, , \quad r^2 \mapsto 
    \begin{bmatrix}
        \mathrm{i} & 0 \\
        0 & - \mathrm{i} 
    \end{bmatrix}\, , \quad r^3 \mapsto (-1)^\sigma
    \begin{bmatrix}
        \omega^3 & 0 \\
        0 & \omega^{-3} \\
    \end{bmatrix} \, , \\
    & s \mapsto
    \begin{bmatrix}
        0 & 1 \\
        1 & 0
    \end{bmatrix} \, , \quad r s \mapsto (-1)^\sigma 
    \begin{bmatrix}
        0 & \omega \\
        \omega^{-1} & 0 
    \end{bmatrix} \, , \quad r^2 s \mapsto 
    \begin{bmatrix}
        0 & \mathrm{i} \\
        - \mathrm{i} & 0
    \end{bmatrix} \, , \quad r^3 s \mapsto (-1)^\sigma
    \begin{bmatrix}
        0 & \omega^3 \\
        \omega^{-3} & 0 
    \end{bmatrix} \; .
\end{split}
\end{equation}
We use $\rho_{D_8 , \psi , 0}$ to construct the algebra object $A(D_8 , \psi)$ and simple objects in $\mathrm{Rep} (D_8)_{A(D_8 , \psi)}$, whose dual representation is
\begin{equation}
\begin{split}
    \left(\rho_{D_8 , \psi , 0}\right)^* [u_0^* , u_1^*] : \quad & e \mapsto
    \begin{bmatrix}
        1 & 0 \\
        0 & 1 
    \end{bmatrix} \, , \quad r \mapsto 
    \begin{bmatrix}
        \omega^{-1} & 0 \\
        0 & \omega
    \end{bmatrix} \, , \quad r^2 \mapsto 
    \begin{bmatrix}
        - \mathrm{i} & 0 \\
        0 & \mathrm{i} 
    \end{bmatrix}\, , \quad r^3 \mapsto 
    \begin{bmatrix}
        \omega^{-3} & 0 \\
        0 & \omega^3 \\
    \end{bmatrix} \, , \\
    & s \mapsto
    \begin{bmatrix}
        0 & 1 \\
        1 & 0
    \end{bmatrix} \, , \quad r s \mapsto 
    \begin{bmatrix}
        0 & \omega^{-1} \\
        \omega & 0 
    \end{bmatrix} \, , \quad r^2 s \mapsto 
    \begin{bmatrix}
        0 & - \mathrm{i} \\
        \mathrm{i} & 0
    \end{bmatrix} \, , \quad r^3 s \mapsto 
    \begin{bmatrix}
        0 & \omega^{-3} \\
        \omega^3 & 0 
    \end{bmatrix} \; .
\end{split}
\end{equation}
The two simple objects in the module category are
\begin{equation}
    M_{D_8 , \psi , \sigma} [v_{0 0} , v_{0 1} , v_{1 0} , v_{1 1}] : \quad r \mapsto (-1)^\sigma
    \begin{bmatrix}
        1 & 0 & 0 & 0 \\
        0 & \mathrm{i} & 0 & 0 \\
        0 & 0 & - \mathrm{i} & 0 \\
        0 & 0 & 0 & 1 
    \end{bmatrix} \, , \quad s \mapsto
    \begin{bmatrix}
        0 & 0 & 0 & 1 \\
        0 & 0 & 1 & 0 \\
        0 & 1 & 0 & 0 \\
        1 & 0 & 0 & 0
    \end{bmatrix} \; .
\end{equation}
The object $M_{D_8 , \psi , 0}$ is the underlying representation of the algebra object. The invertible objects act as in \eqref{eq:invertibleaction}. Here there is a single coset, $t=e$. The object $\eta$ fixes $M_{D_8,\psi,\sigma}$, while $\eta'$ and $\eta\eta'$ map it to $M_{D_8,\psi,\overline{\sigma}}$, with $\Lambda_{\eta'}=1$ and $\Lambda_{\eta}=\Lambda_{\eta\eta'}=\mathrm{diag}(1,-1)$. The object $X$ acts as
\begin{equation}
\begin{split}
    & X [f_0 , f_1] \rhd M_{D_8 , \psi , \sigma} [v_{0 0} , v_{0 1} , v_{1 0} , v_{1 1}] \\
    & \quad = M_{D_8 , \psi , \sigma} \left[\frac{1}{\sqrt{2}} (f_0 - \mathrm{i} f_1) v_{1 0} , \frac{1}{\sqrt{2}} (f_0 - \mathrm{i} f_1) v_{1 1} , \frac{1}{\sqrt{2}} (f_0 + \mathrm{i} f_1) v_{0 0} , \frac{1}{\sqrt{2}} (f_0 + \mathrm{i} f_1) v_{0 1}\right] \\
    & \qquad \oplus M_{D_8 , \psi , \overline{\sigma}} \left[\frac{1}{\sqrt{2}} (f_0 + \mathrm{i} f_1) v_{1 0} , \frac{1}{\sqrt{2}} (f_0 + \mathrm{i} f_1) v_{1 1} , \frac{1}{\sqrt{2}} (f_0 - \mathrm{i} f_1) v_{0 0} , \frac{1}{\sqrt{2}} (f_0 - \mathrm{i} f_1) v_{0 1}\right] \; .
\end{split}
\end{equation}

The left module $F$-symbols are
\begin{equation}
    {^\rhd F}_{X X M_{D_8 , \psi , \sigma}}^{M_{D_8 , \psi , \sigma}} = \quad
    \begin{bmatrix}
        \frac{1}{\sqrt{2}} & \frac{1}{\sqrt{2}} \\
        \frac{\mathrm{i}}{\sqrt{2}} & - \frac{\mathrm{i}}{\sqrt{2}}
    \end{bmatrix} \, , \quad {^\rhd F}_{X X M_{D_8 , \psi , \sigma}}^{M_{D_8 , \psi , \overline{\sigma}}} = 
    \begin{bmatrix}
        \frac{1}{\sqrt{2}} & \frac{1}{\sqrt{2}} \\
        \frac{\mathrm{i}}{\sqrt{2}} & - \frac{\mathrm{i}}{\sqrt{2}}
    \end{bmatrix} \; .
\end{equation}
In the first matrix, the rows are labelled with $c = \mathbbm{1} , \eta$, and the columns are labelled with $(\mathsf{k} , \mathsf{l}) = (+ , +) , (- , -)$. In the second matrix, the rows are labelled with $c = \eta' , \eta \eta'$, and the columns are labelled with $(\mathsf{k} , \mathsf{l}) = (+ , -) , (- , +)$.

\subsection{The regular module category}
\label{subsubsec: D8 case}

For $(H,\psi)=(D_8,1)$, the algebra object is $A=\mathbbm{1}$ and $\mathcal{M}=\mathcal{C}$ is the regular module category, with simple objects $\mathbbm{1},\eta,\eta',\eta\eta',X$ acted upon by the fusion rules \eqref{eq:RepD8fusion}. It belongs to the class $\mathrm{NR}_1$. The left module $F$-symbols are the $F$-symbols of $\mathcal{C}$, ${^\rhd F}_{a b \mathfrak{m}}^{\mathfrak{n}}=F^{ab\mathfrak{m}}_{\mathfrak{n}}$. From \eqref{eq:RepD8Fsymbols}, the matrices entering the projectors are
\begin{equation}
    \left({^\rhd F}_{X X X}^{X}\right)_{c}^{\mathfrak{o}} = \frac12\,\chi_a(c,\mathfrak{o}) \, , \quad c,\mathfrak{o}\in G \; ; \qquad
    \left({^\rhd F}_{X X g}^{h}\right)_{c}^{X} = \delta_{c,hg^{-1}} \, , \quad g,h\in G \; ,
\end{equation}
where the columns are labelled by the intermediate object $\mathfrak{o}$, which determines the two fusion channels. The resulting projectors are computed in App.~\ref{app:TYandcTL} and are given in \eqref{eq:NR1-P-a} and \eqref{eq:NR1-P-b}.

\section{Notation for the Jacobi theta-functions}
\label{app:theta}

We review the notation of the Jacobi theta-functions used in our paper. In particular, we have the expression of the theta-functions in terms of infinite series,
\begin{align}
    \theta_1(u|\tau) &= -\mathrm{i}\sum_{k \in \mathbb{Z}} (-1)^k q^{(k+\frac{1}{2})^2} e^{\mathrm{i} (2k+1) u} \, , \\
    \theta_2(u|\tau) &= \sum_{k \in \mathbb{Z}} q^{(k+\frac{1}{2})^2} e^{\mathrm{i} (2k+1) u} \, , \\
    \theta_3(u|\tau) &= \sum_{k \in \mathbb{Z}} q^{k^2} e^{2 \mathrm{i} k u} \, , \\
    \theta_4(u|\tau) &= \sum_{k \in \mathbb{Z}}(-1)^k q^{k^2} e^{2 \mathrm{i} k u} \, ,
\end{align}
where $\tau \in \mathbb{C}, \, \mathrm{Im} \,\tau > 0$ and the elliptic nome $q := e^{\mathrm{i} \pi \tau}$.

The quasi-periodicity of the theta-functions is given as
\begin{equation}
\begin{split}
    & \theta_1(u + \pi |\tau) = - \theta_1(u|\tau) \, , \quad \theta_2(u + \pi |\tau) = - \theta_2(u|\tau) \, , \\ 
    & \theta_3 (u + \pi |\tau) = \theta_3(u|\tau) \, , \quad \theta_4(u + \pi |\tau) = \theta_4(u|\tau) \, ; \\
    & \theta_1(u + \pi \tau |\tau) = - q^{-1} e^{-2 \mathrm{i} u} \theta_1(u|\tau) \, , \quad \theta_2(u + \pi \tau |\tau) = q^{-1} e^{-2 \mathrm{i} u} \theta_2(u|\tau) \, , \\ 
    & \theta_3 (u + \pi \tau |\tau) = q^{-1} e^{-2 \mathrm{i} u} \theta_3(u|\tau) \, , \quad \theta_4(u + \pi \tau |\tau) = - q^{-1} e^{-2 \mathrm{i} u} \theta_4(u|\tau) \, .
\end{split}
\end{equation}

The half-period shifts and reflections
\begin{equation}
    \theta_1\big(u+\tfrac{\pi}{2}\big|\tau\big)=\theta_2(u|\tau) \, , \quad \theta_3\big(u+\tfrac{\pi}{2}\big|\tau\big)=\theta_4(u|\tau) \, , \quad \theta_2\big(\tfrac{\pi}{2}-u\big|\tau\big)=\theta_1(u|\tau) \, , \quad \theta_4\big(\tfrac{\pi}{2}-u\big|\tau\big)=\theta_3(u|\tau) \; ,
\label{eq:thetashifts}
\end{equation}
follow from the series. In the main text and in App.~\ref{app:KMmodel}, we also use the Jacobi identity
\begin{equation}
    \theta_3(0|\tau)^2\theta_4(u|\tau)^2-\theta_4(0|\tau)^2\theta_3(u|\tau)^2=\theta_2(0|\tau)^2\theta_1(u|\tau)^2 \; ,
\label{eq:Jacobiidentity}
\end{equation}
the Landen-type identities \eqref{eq:Landen}, which relate theta-functions of modular parameters $\tau$ and $2\tau$, and
\begin{equation}
\begin{split}
    & \theta_3(u|\tau)\,\theta_4(u|\tau)=\theta_4(0|2\tau)\,\theta_4(2u|2\tau) \; , \\
    & \theta_1(v|2\tau)\theta_4(u|2\tau)+\theta_4(v|2\tau)\theta_1(u|2\tau)=\theta_1\big(\tfrac{u+v}{2}\big|\tau\big)\,\theta_2\big(\tfrac{v-u}{2}\big|\tau\big) \; .
\end{split}
\label{eq:thetaproducts}
\end{equation}
For other useful elliptic function identities, we refer the readers to \cite{Kharchev_2015}.

\section{\texorpdfstring{Coupled Temperley--Lieb relations for $\mathrm{TY}(G,\chi,+1)$ categories}{Coupled Temperley-Lieb relations for TY(G,chi,+1) categories}}
\label{app:TYandcTL}

The simple objects $a_1,a_2,\dots,a_{|G|}\in G$ and $X$ of $\mathrm{TY}(G,\chi,+1)$ satisfy the fusion rules
\begin{equation}
    a_m \otimes a_n = a_m a_n \, , \quad a_m \otimes X = X \otimes a_m = X \, , \quad X \otimes X = \bigoplus_{n=1}^{|G|} a_n \, .
\end{equation}
The $F$-symbols of the $\mathrm{TY}(G,\chi,+1)$ category are
\begin{equation}
    \big( F^{aXb}_X \big)_{XX} = \chi (a,b) \, , \quad \big( F^{XaX}_b \big)_{XX} = \chi (a,b) \, , \quad \big( F^{XXX}_X \big)_{ab} = \frac{1}{\sqrt{|G|}} \chi (a,b)^{-1} \, ,
\label{eq:TYFsymbols}
\end{equation}
where $(F^{abc}_d)_{xy}$ denotes the recoupling \eqref{leftmoduleFsymbol} for $\mathcal{M}=\mathcal{C}$, i.e.\ $(F^{abc}_d)_{xy}=\big({^\rhd F}_{abc}^{d}\big)_{x}^{y}$, with $x$ and $y$ the intermediate channels of $a\otimes b$ and $b\otimes c$, respectively. With the inverse convention, $\chi$ is replaced by $\chi^{-1}$ in all the formulas below, which amounts to the reflection of the chain discussed in Sec.~\ref{subsec:TYprojectors}. Every other admissible $F$-symbol equals 1, e.g.
\begin{equation}
    \big( F^{aXX}_b \big)_{X,a^{-1}b} = 1 \, ,
\end{equation}
with $a,b \in G$.

\paragraph{Projectors for $\mathcal{M}=\mathcal{C}$.} For the regular module category, ${^\rhd F}_{ab\mathfrak{m}}^{\mathfrak{n}}=F^{ab\mathfrak{m}}_{\mathfrak{n}}$, and the link labels alternate between $X$ and elements of $G$, as in Sec.~\ref{subsec:NR1}. With the conventions of Sec.~\ref{sec:buildingmodels}, the projector $P^{(g)}_j$ acts on the sites $j,j+1$ and changes only the link label $\mathfrak{m}_{j+\frac12}$. If $\mathfrak{m}_{j+\frac12}=X$, the outer labels $x=\mathfrak{m}_{j-\frac12}$ and $y=\mathfrak{m}_{j+\frac32}$ are elements of $G$, and
\begin{equation}
    P^{(g)}_j\,|x\,X\,y\rangle=\delta_{xy^{-1},g}\,|x\,X\,y\rangle \; .
\end{equation}
If $\mathfrak{m}_{j+\frac12}\in G$, both outer labels are equal to $X$, and
\begin{equation}
    P^{(g)}_j=|X\,\widetilde{g}\,X\rangle\langle X\,\widetilde{g}\,X| \, , \qquad |\widetilde{g}\rangle=\frac{1}{\sqrt{|G|}}\sum_{a\in G}\chi(a,g)\,|a\rangle \; .
\end{equation}
For $\mathrm{Rep}(D_8)$, these reduce to \eqref{eq:NR1-P-a} and \eqref{eq:NR1-P-b}. Since $\mathcal{C}$ is a particular module category, these projectors satisfy \eqref{eq:TYprojectorrelations} by the general argument below.

\paragraph{General module categories.} For an arbitrary $\mathcal{M}$ in the unitary setting of Sec.~\ref{sec:buildingmodels}, fix the outer module labels $\mathfrak{m},\mathfrak{n}$ of three consecutive sites and put $N=|G|$. The two recoupled bases are
\begin{equation}
\begin{aligned}
|g,\mathsf{t}\rangle
&=\sum_{\substack{\mathfrak{a},\mathfrak{b}\\
\mathsf{k}_1,\mathsf{k}_2,\mathsf{k}_3,\mathsf{q}}}
\overline{
\left({}^\rhd F_{gX\mathfrak{n}}^{\mathfrak{m}}\right)
_{X,1,\mathsf{t}}^{\mathfrak{b},\mathsf{k}_3,\mathsf{q}}
\left({}^\rhd F_{XX\mathfrak{b}}^{\mathfrak{m}}\right)
_{g,1,\mathsf{q}}^{\mathfrak{a},\mathsf{k}_2,\mathsf{k}_1}}\\
&\qquad\times
|\mathfrak{m}X\mathfrak{a},\mathsf{k}_1\rangle
|\mathfrak{a}X\mathfrak{b},\mathsf{k}_2\rangle
|\mathfrak{b}X\mathfrak{n},\mathsf{k}_3\rangle,\\
|h,\mathsf{u}\rangle'
&=\sum_{\substack{\mathfrak{a},\mathfrak{b}\\
\mathsf{k}_1,\mathsf{k}_2,\mathsf{k}_3,\mathsf{r}}}
\overline{
\left({}^\rhd F_{Xh\mathfrak{n}}^{\mathfrak{m}}\right)
_{X,1,\mathsf{u}}^{\mathfrak{a},\mathsf{r},\mathsf{k}_1}
\left({}^\rhd F_{XX\mathfrak{n}}^{\mathfrak{a}}\right)
_{h,1,\mathsf{r}}^{\mathfrak{b},\mathsf{k}_3,\mathsf{k}_2}}\\
&\qquad\times
|\mathfrak{m}X\mathfrak{a},\mathsf{k}_1\rangle
|\mathfrak{a}X\mathfrak{b},\mathsf{k}_2\rangle
|\mathfrak{b}X\mathfrak{n},\mathsf{k}_3\rangle.
\end{aligned}
\end{equation}
Here $g,h\in G$ and $\mathsf{t},\mathsf{u}=1,\ldots,N_{X\mathfrak{n}}^{\mathfrak{m}}$; all internal labels and multiplicities are summed over admissible values. These bases fuse the first two and the last two $X$'s first, respectively. The module pentagon in components reads
\begin{equation}
\begin{aligned}
&\sum_{\mathsf{q}}
\left({}^\rhd F_{gX\mathfrak{n}}^{\mathfrak{m}}\right)
_{X,1,\mathsf{t}}^{\mathfrak{b},\mathsf{k}_3,\mathsf{q}}
\left({}^\rhd F_{XX\mathfrak{b}}^{\mathfrak{m}}\right)
_{g,1,\mathsf{q}}^{\mathfrak{a},\mathsf{k}_2,\mathsf{k}_1}\\
&=\sum_{\ell\in G,\mathsf{r}}
(F^{XXX}_X)_{g\ell}
\left({}^\rhd F_{X\ell\mathfrak{n}}^{\mathfrak{m}}\right)
_{X,1,\mathsf{t}}^{\mathfrak{a},\mathsf{r},\mathsf{k}_1}
\left({}^\rhd F_{XX\mathfrak{n}}^{\mathfrak{a}}\right)
_{\ell,1,\mathsf{r}}^{\mathfrak{b},\mathsf{k}_3,\mathsf{k}_2}.
\end{aligned}
\end{equation}
Substituting this into the overlap and using unitarity gives
\begin{equation}
\begin{aligned}
\langle g,\mathsf{t}|h,\mathsf{u}\rangle'
&=\sum_{\substack{\ell\in G,\mathfrak{a}\\
\mathsf{k}_1,\mathsf{r},\mathsf{s}}}
(F^{XXX}_X)_{g\ell}
\left({}^\rhd F_{X\ell\mathfrak{n}}^{\mathfrak{m}}\right)
_{X,1,\mathsf{t}}^{\mathfrak{a},\mathsf{r},\mathsf{k}_1}
\overline{\left({}^\rhd F_{Xh\mathfrak{n}}^{\mathfrak{m}}\right)
_{X,1,\mathsf{u}}^{\mathfrak{a},\mathsf{s},\mathsf{k}_1}}\\
&\quad\times
\underbrace{\sum_{\mathfrak{b},\mathsf{k}_2,\mathsf{k}_3}
\left({}^\rhd F_{XX\mathfrak{n}}^{\mathfrak{a}}\right)
_{\ell,1,\mathsf{r}}^{\mathfrak{b},\mathsf{k}_3,\mathsf{k}_2}
\overline{\left({}^\rhd F_{XX\mathfrak{n}}^{\mathfrak{a}}\right)
_{h,1,\mathsf{s}}^{\mathfrak{b},\mathsf{k}_3,\mathsf{k}_2}}}
_{\delta_{\ell,h}\delta_{\mathsf{r},\mathsf{s}}}\\
&=(F^{XXX}_X)_{gh}
\underbrace{\sum_{\mathfrak{a},\mathsf{k}_1,\mathsf{r}}
\left({}^\rhd F_{Xh\mathfrak{n}}^{\mathfrak{m}}\right)
_{X,1,\mathsf{t}}^{\mathfrak{a},\mathsf{r},\mathsf{k}_1}
\overline{\left({}^\rhd F_{Xh\mathfrak{n}}^{\mathfrak{m}}\right)
_{X,1,\mathsf{u}}^{\mathfrak{a},\mathsf{r},\mathsf{k}_1}}}
_{\delta_{\mathsf{t},\mathsf{u}}}\\
&=\frac{\chi(g,h)^{-1}}{\sqrt{N}}\delta_{\mathsf{t},\mathsf{u}}.
\end{aligned}
\end{equation}
The projectors of Sec.~\ref{sec:buildingmodels} are therefore
\begin{equation}
P_j^{(g)}=\sum_{\mathsf{t}}|g,\mathsf{t}\rangle\langle g,\mathsf{t}|,
\qquad
P_{j+1}^{(h)}=\sum_{\mathsf{u}}|h,\mathsf{u}\rangle'\,{}'\!\langle h,\mathsf{u}|.
\end{equation}
Their triple product is
\begin{equation}
\begin{aligned}
NP_j^{(g)}P_{j+1}^{(h)}P_j^{(k)}
&=N\sum_{\mathsf{t},\mathsf{u},\mathsf{v}}
|g,\mathsf{t}\rangle\langle g,\mathsf{t}|h,\mathsf{u}\rangle'\\
&\qquad\times{}'\!\langle h,\mathsf{u}|k,\mathsf{v}\rangle
\langle k,\mathsf{v}|\\
&=\chi(h,g^{-1}k)\sum_{\mathsf{t}}
|g,\mathsf{t}\rangle\langle k,\mathsf{t}|.
\end{aligned}
\end{equation}
On the other hand,
\begin{equation}
\begin{aligned}
&\sum_{l\in G}\chi(h^{-1}l,g^{-1}k)^{-1}
P_{j+1}^{(l)}P_j^{(k)}\\
&=\frac1N\sum_{a,l\in G,\mathsf{t}}
\chi(h^{-1}l,g^{-1}k)^{-1}\chi(l,a^{-1}k)
|a,\mathsf{t}\rangle\langle k,\mathsf{t}|\\
&=\chi(h,g^{-1}k)\sum_{a\in G,\mathsf{t}}
\underbrace{\frac1N\sum_{l\in G}\chi(l,a^{-1}g)}_{\delta_{a,g}}
|a,\mathsf{t}\rangle\langle k,\mathsf{t}|\\
&=\chi(h,g^{-1}k)\sum_{\mathsf{t}}
|g,\mathsf{t}\rangle\langle k,\mathsf{t}|.
\end{aligned}
\end{equation}
Taking adjoints and interchanging $g,k$ gives the other ordering on the right-hand side. For the opposite neighboring pair, the same overlaps give
\begin{equation}
\begin{aligned}
NP_{j+1}^{(g)}P_{j}^{(h)}P_{j+1}^{(k)}
&=\chi(h,g^{-1}k)^{-1}\sum_{\mathsf{t}}|g,\mathsf{t}\rangle'\,{}'\!\langle k,\mathsf{t}|
=\sum_{l\in G}\chi(h^{-1}l,g^{-1}k)\,P_{j}^{(l)}P_{j+1}^{(k)} \; ,
\end{aligned}
\end{equation}
where in the last step we used $|l,\mathsf{t}\rangle=N^{-1/2}\sum_{a\in G}\chi(l,a)\,|a,\mathsf{t}\rangle'$, which follows from the overlap computed above. Thus the exponent of $\chi$ is reversed, as in \eqref{eq:TYprojectorrelations} with $\epsilon=-1$. This proves \eqref{eq:TYprojectorrelations} for arbitrary $\mathcal{M}$.

\section{Relation to the Kashiwara--Miwa model}
\label{app:KMmodel}

In this appendix, we rewrite the Yang--Baxter equation of the fully anisotropic Ashkin--Teller model of Sec.~\ref{subsec:NR1} as a star-triangle relation, and relate it to the Kashiwara--Miwa~(KM) model~\cite{Kashiwara:1986tu}.

\paragraph{Edge weights of the Ashkin--Teller model.} In each sector of the $\mathrm{NR}_1$ chain, the $G$-valued links play the role of the spins, $x\in G=\mathbb{Z}_2\times\mathbb{Z}_2$. By \eqref{eq:NR1-epsilon-a}--\eqref{eq:NR1-P-b}, the $\check{R}$-matrix $\check{R}_j(u)=\sum_g f_g(u)\,e^{(g)}_j$ acts in two ways. If the link $j+\frac12$ carries a $G$-valued label, $\check{R}_j(u)$ acts on this spin only; if it carries the label $X$, $\check{R}_j(u)$ is diagonal and depends on the two neighboring spins. In both cases, the matrix elements depend only on the relative label $h=x^{-1}y$,
\begin{equation}
    \langle x|\check{R}_j(u)|y\rangle = W^{\check{R}}_V(u,x^{-1}y) \, , \qquad
    \langle x\,y|\check{R}_j(u)|x\,y\rangle = W^{\check{R}}_H(u,x^{-1}y) \, ,
\end{equation}
with
\begin{equation}
    W^{\check{R}}_H(u,h)=2f_h(u) \, , \qquad W^{\check{R}}_V(u,h)=\frac12\sum_{g\in G}\chi_a(h,g)\,f_g(u) \; .
\label{eq:ATweightsR}
\end{equation}
It is convenient to perform three changes of variables, each of which is implemented by a unitary transformation of the Hilbert space and therefore preserves the Yang--Baxter equation: (i) the relabelling $x\mapsto\varpi(x)$ of all spins by the automorphism $\varpi\in\mathrm{Aut}(G,\chi_a)$ exchanging $\eta$ and $\eta'$; (ii) the staggered relabelling $x_\ell\mapsto x_\ell\,\eta^{\ell}$ of the $\ell$-th spin, which shifts the relative label of every horizontal edge by $\eta$ and leaves the vertical weights invariant (on a periodic chain, this requires $L/2$ even, and otherwise introduces a twist, which does not affect the local star-triangle relation); (iii) the diagonal gauge transformation $|x\rangle\mapsto\chi_a(x,\eta)|x\rangle$, which multiplies the vertical weights by $\chi_a(h,\eta)$ and leaves the diagonal horizontal weights invariant. The resulting weights,
\begin{equation}
    W_H(u,x,xh)=W^{\check{R}}_H\big(u,\varpi(h)\,\eta'\big) \, , \qquad
    W_V(u,x,xh)=\chi_a(h,\eta)\,W^{\check{R}}_V\big(u,\varpi(h)\big) \, ,
\end{equation}
are given explicitly by the table below, while $W_V$ follows from the crossing relation \eqref{eq:atcrossing}:
\begin{equation}
\begin{array}{c|cccc}
h& (0,0) & (1,0) &(0,1)&(1,1) \\ \hline
W_H (u,x,xh)&b(u)+c(u)&a(u)+d(u)&c(u)-b(u)&a(u)-d(u)
\end{array}
\label{eq:at}
\end{equation}
and satisfy the crossing relation
\begin{equation}
2W_V(u,x,y)=W_H(\pi - \mu -u ,x,y) \, .
\label{eq:atcrossing}
\end{equation}
The Yang--Baxter equation of the $\check{R}$-matrix then takes the form of the star-triangle relation
\begin{equation}
    \sum_{w \in G} W_V(u-v, x, w) W_H(u,y , w) W_V(v, z, w) = W_H(v, x, y) W_V (u,x , z ) W_H(u-v, y , z ) \, , \qquad x,y,z\in G \; .
\label{eq:ATstr}
\end{equation}
We have also verified \eqref{eq:atcrossing} and \eqref{eq:ATstr} numerically for generic values of $u$, $v$, $\mu$ and $\tau$.

\paragraph{The Kashiwara--Miwa model.} The $N=4$ KM model~\cite{Kashiwara:1986tu} has spins $x\in\{0,1,2,3\}$ and horizontal Boltzmann weight
\begin{equation}
    \widetilde{W}_H (u,x,y) = g(u) \mathcal{R}_{|x-y|} (u) \mathcal{T}_{x+y+1} (u) \, ,
\end{equation}
with
\begin{equation}
\begin{aligned}
\mathcal{R}_n(u)&=\prod_{j=1}^{n}
 \frac{\theta_1((2j-1)\lambda-u/2|\tau)}{\theta_1((2j-1)\lambda+u/2|\tau)} \, ,\\
\mathcal{T}_n(u)&=\prod_{j=1}^{n}
 \frac{\theta_4((2j-1)\lambda-u/2|\tau)}{\theta_4((2j-1)\lambda+u/2|\tau)}\, ,\\
g(u) & =\prod_{j=1}^{2}
 \theta_1((2j-1)\lambda+u/2|\tau)\theta_4((2j-1)\lambda+u/2|\tau)\, ,
\end{aligned}
\label{eq:kmproducts}
\end{equation}
where $\lambda = \frac{\pi}{2N} = \frac{\pi}{8}$. Up to the $u$-dependent normalisation $g(u)$, these are the Kashiwara--Miwa weights in the form given in~\cite[Sec.~4.1]{Kels:2017vbc}, with $rN=4$, $\zeta=-1$, $\nu=0$, the spectral parameter $\theta=-2u$, and their modular parameter $\tau/N$ identified with our $\tau$. The vertical Boltzmann weight is
\begin{equation}
    \widetilde{W}_V (u,x,y) = \widetilde{W}_H \big( \tfrac{\pi}{4}-u,x,y \big) \, ,
\end{equation}
and the weights satisfy the star-triangle relation
\begin{equation}
    \sum_{w \in \{0,1,2,3 \} } \widetilde{W}_V(u-v, x, w) \widetilde{W}_H(u, y , w) \widetilde{W}_V(v, z, w) = 2 \widetilde{W}_H(v, x, y) \widetilde{W}_V (u, x , z ) \widetilde{W}_H(u-v, y , z ) \, .
\end{equation}

\paragraph{Equivalence at $\mu=\frac{3\pi}{4}$.} For $\mu=\frac{3\pi}{4}$, so that $\pi-\mu-u=\frac{\pi}{4}-u$, the two sets of Boltzmann weights are related by
\begin{equation}
    \widetilde{W}_H (u,x,y) = \rho(u)\, W_H (u,\phi(x) , \phi(y)) \, , \qquad \widetilde{W}_V (u,x,y) = 2\rho(u)\, W_V (u,\phi(x) , \phi(y)) \, ,
\label{eq:KMATrelation}
\end{equation}
where the map $\phi: \, \mathbb{Z}_4 \to \mathbb{Z}_2 \times \mathbb{Z}_2$ is
\begin{equation}
    \phi (0) = (0,0) \, , \quad \phi (1) = (1,1) \, , \quad \phi (2) = (0,1) \, ,  \quad \phi (3) = (1,0) \, ,
\end{equation}
and the scalar factor is
\begin{equation}
    \rho(u)=\theta_4 (0|2\tau)\,\theta_1 (\mu|2\tau)\,\theta_4 (u|2\tau)\,\theta_4 (u+\mu|2\tau) \, , \qquad \rho\big(\tfrac{\pi}{4}-u\big)=\rho(u) \, .
\label{eq:KMrho}
\end{equation}
The factor $\rho(u)$ accounts for the normalisation $c(u)=1$ of the weights \eqref{eq:ellipticweights}, and is most easily obtained from the entry $x=y=0$, for which $W_H(u,(0,0),(0,0))=b(u)+c(u)$. Using the identity
\begin{equation}
    \theta_1(\mu|2\tau)\theta_4(u|2\tau)+\theta_4(\mu|2\tau)\theta_1(u|2\tau)=\theta_1\big(\tfrac{u+\mu}{2}\big|\tau\big)\,\theta_2\big(\tfrac{\mu-u}{2}\big|\tau\big) \, ,
\end{equation}
together with \eqref{eq:thetashifts}, \eqref{eq:thetaproducts} and $\mu=\frac{3\pi}{4}=6\lambda$, one finds $\widetilde{W}_H(u,0,0)=\rho(u)\big(b(u)+c(u)\big)$ with \eqref{eq:KMrho}; the remaining entries follow from similar manipulations, and we have also confirmed \eqref{eq:KMATrelation} numerically for all $x,y$. The second relation in \eqref{eq:KMATrelation} follows from the first one together with the crossing relation \eqref{eq:atcrossing} and the symmetry $\rho(u)=\rho(\frac{\pi}{4}-u)$. Since the overall factors on the two sides of the star-triangle relation are $4\rho(u-v)\rho(u)\rho(v)$ in both cases, \eqref{eq:KMATrelation} maps the star-triangle relation \eqref{eq:ATstr} of the fully anisotropic Ashkin--Teller model to that of the KM model, explaining the factor $2$ in the latter.

This establishes an explicit equivalence between the fully anisotropic Ashkin--Teller model (the integrable Ashkin--Teller model associated with the eight-vertex model) at $\mu = \tfrac{3\pi}{4}$ and the $N=4$ KM model. That the Boltzmann weights of the $N=4$ KM model are of Ashkin--Teller form was observed in the classification of four-state spin models of~\cite{AnglesdAuriac:2002}; here we identify the two integrable families, including the spectral parameters, the map $\phi$ and the normalisation $\rho(u)$.

\bibliography{refs}
\bibliographystyle{ytphys}

\end{document}